\documentclass[twocolumn,epjc3]{svjour3}
\RequirePackage[T1]{fontenc}
\smartqed  					
\RequirePackage{graphicx}
\RequirePackage{mathptmx}      			
\RequirePackage[numbers,sort&compress]{natbib}
\RequirePackage[colorlinks,citecolor=blue,urlcolor=blue,linkcolor=blue]{hyperref}
\journalname{Eur. Phys. J. C}
\usepackage{enumerate}
\usepackage{multirow}
\newcommand{\pythia}    {\textsc{Pythia8}}
\newcommand{\herwig}    {\textsc{Herwig7}}
\newcommand{\sherpa}	{\textsc{Sherpa}}
\newcommand{\rivet}     {\textsc{Rivet}}
\newcommand{\monash}    {\textsc{MONASH} tune}
\newcommand{\vb}        {\textsc{VB26} tune}
\newcommand{\prof}      {\textsc{Professor2}}
\newcommand{\pt}        {$p_{T}$}
\newcommand{\CHI}       {$\chi^{2}/\mathrm{NDF}$}
\begin{document}
\title{Systematic Optimization of the Lund String Fragmentation Function in \textsc{Pythia8} using LHC 
data}

\author{Soumyadip Barman\thanksref{e1}
        \and
        Manas Maity\thanksref{e2} 
}

\thankstext{e1}{e-mail: soumyadip.barman@cern.ch}
\thankstext{e2}{e-mail: manas.maity@visva-bharati.ac.in}

\institute{Department of Physics, Visva Bharati University, Santiniketan, India	      
}

\date{Received: date / Accepted: date}
\maketitle
\begin{abstract}
	Phenomenological models are indispensable for a complete description of the production of quarks and gluons and their 
	evolution into hadrons. {\pythia}, a widely used Monte Carlo event generator, uses Lund String Fragmentation function to 
	describe a part of the evolution of a parton to hadrons. A large set of observables, studied using proton-proton collisions 
	at the Large Hadron Collider, is used to optimize the fragmentation function and validate the outcome.
\end{abstract}
\section{Introduction}\label{sec:intro}
High-energy hadron collisions provide an ideal laboratory for studying Quantum Chromodynamics (QCD), the theory of the 
strong interaction, over a wide range of energies. Quarks and gluons, collectively known as partons, produced in high 
energy collisions, evolve into stable hadrons which share the initial parton's 
energy-momentum. As the energy scale of the process decreases, the strong coupling $\alpha_{s}$ increases and  perturbative 
calculations become increasingly unreliable. Hence, a combination of analytical calculations for the perturbative regime 
and phenomenological models for the non-perturbative regime are used to fully describe the dynamics of such events.

Perturbative calculation of leading (LO), or higher order (NLO, ...) matrix elements (ME), followed by parton shower (PS) 
describe the production of high energy partons including initial (ISR) and final (FSR) state radiations. Over the years, 
significant progress has been made in the perturbative part by including higher order effects 
in ME calculations, developments in PS and matching schemes 
~\cite{Hoeche:2024alaric, FerrarioRavasio:2023hpa, Schumann:2007mg, Nagy:2007ty, Nagy:2015hwa, Bewick:2021nhc, Lee:2023mvs, 
Fischer:2016vfv, Hoang:2018zrp, Holguin:2020joq, Frixione:2023vui, Forshaw:2025col, Frixione:2002ik, Nason:2004rx, 
Frixione:2007vw, Alioli:2010xd}.

Several different approaches exist for the non-perturbative part, i.e., fragmentation, hadronization, underlying event (UE), 
multi-parton interaction (MPI), beam remnant, etc. Different Monte Carlo event generators (MCEG), 
{\pythia}~\cite{Sjostrand:2006za, jo:1410, bier:2203}, 
{\herwig}~\cite{Bellm:1512, Bellm:1912, Bewixk:2312}, 
{\sherpa}~\cite{Glei:0811, both:1905, both:2410}, etc., have implemented different models of non-perturbative QCD that will 
follow the perturbative part of the process. MCEGs are extensively used by both theorists and experimentalists.

A mutually beneficial, bi-directional relationship exists between the experiments and the MCEGs. Simulated outcomes of 
different interactions are crucial to understand data from experiments, formulate analysis strategies, and estimate 
uncertainties on measurements. On the other hand, the MCEGs have a large number of adjustable parameters and measurements 
by the experiments are used to improve the models and optimize the parameters. The optimization is a continuous process - 
the parameters are updated as new measurements become available. A particular set of values of the parameters is called a 
`tune' of the generator. New tunes of an MCEG are obtained by its authors, as well as the user community, particularly 
the large experiments.

The origin of \textsc{Pythia} can be traced back to Lund in the late 1970s and in the nearly five decades of its existence 
it has continuously increased its coverage. Currently it is one of the most widely used MCEGs in particle physics, 
particularly for colliding beam physics~\cite{Bierlich:2026syi}. {\pythia} has been developed keeping the computing requirement 
of LHC in mind. This versatile, general purpose MCEG uses Lund String Fragmentation function as part of its model for 
the non-perturbative QCD and is extensively used for analysis of LHC data and related phenomenological studies. 
In turn, the results obtained by the LHC experiments, particularly from pp collisions at various centre of mass energies, 
have been used to optimize {\pythia}. Currently {\monash}~\cite{Skands:2014pea} is its most widely used tune and is 
derived using the results 
from SPS, Tevatron and Run~1 of LHC. Many tunes derived recently by the LHC experiments use the {\monash} as the starting point. 
We note that the CMS~\cite{CMS:2015wcf, CMS:2019csb, CMS:2022awf} and ATLAS~\cite{ATL-PHYS-PUB-2014-021, ATL-PHYS-PUB-2016-017, ATL-PHYS-PUB-2012-003, ATLAS:2014alx} 
experiments have their own tunes which typically use only a subset of the results to improve only certain aspects of {\pythia}.

Generally, {\monash} and other recent tunes of {\pythia} provide good descriptions of a broad range of observables, although in 
some cases modeling of low-energy QCD contributes significantly to the theoretical uncertainty. Hence, the increasing precision 
and diversity of LHC measurements, particularly those sensitive to charged-particle production, jet properties, and event shape 
variables, motivate further refinement of the QCD models and optimization of the relevant parameters. 
This paper reports an extensive survey of relevant results from Run 2 of the LHC and using those to improve the 
fragmentation-hadronization part of {\pythia}.  

The paper is organized as follows. 
The theoretical framework of QCD is described in Section~\ref{sec:theomodel}. 
A brief description of {\pythia} and the Lund string fragmentation model implemented in {\pythia} is presented 
in Section~\ref{sec:py8-frag}. 
An overview of existing {\pythia} tunes is provided in Section~\ref{sec:ext-tune}. 
Section~\ref{sec:framework} describes the framework used for this optimization including availability of experimental data. 
The tuning procedure is presented in Section~\ref{sec:tuning}, 
while the validation of the resulting tune is described in Section~\ref{sec:valid-tune}. 
Section~\ref{sec:unc} presents the uncertainty estimation procedure and the construction of eigentunes. The results of 
the tuning are presented in Section~\ref{sec:results}, 
and a summary is provided in Section~\ref{sec:summary}.
\section{Theoretical framework of QCD in pp collisions}\label{sec:theomodel}
The hard scattering part in a pp collision may be described by a convolution of the analytically derived MEs with the parton 
distribution functions (PDF). The outgoing partons subsequently undergo PS evolution, which models the emission of additional 
partons including ISR and FSR. The shower effectively resums the dominant soft and collinear logarithms to all orders in 
perturbation theory and provides a description of QCD radiation. Through successive branching, the PS generates a 
multi-parton final state and evolves from the hard-scattering scale down to a cutoff scale of $\sim$1 GeV, below 
which perturbative calculations are no longer valid.

This is followed by the modelling of the underlying event (UE), which consists of multiple parton interactions (MPI) and 
beam remnants. These contributions account for additional soft and semi-hard activity in the event that is not directly 
related to the primary hard scattering. The transformation of colored partons generated in the PS to color-neutral hadrons 
is described by the non-perturbative hadronization models. 

The complete process, from hard-scattering to hadronization, is implemented in several MC event generators, such as 
{\pythia}, {\herwig}, and {\sherpa}. The MCEGs differ primarily in their PS and fragmentation scheme. {\pythia} employs 
transverse-momentum ({\pt}) ordered showering~\cite{jo:1140} and Lund String Model for hadronization, {\herwig} uses 
angular-ordered showering~\cite{banfi:1088}, and cluster model for the hadronization and {\sherpa} is based on the 
Catani-Seymour dipole factorization~\cite{kr:1027} formalism. In this work, we use {\pythia} due to its wide usage 
across different aspects of hadron collisions and its well-established performance in describing a broad range of 
experimental observables.
\section{The Lund String Fragmentation in {\pythia}}\label{sec:py8-frag}
In {\pythia}, the simulation of pp collisions starts with the calculation of leading order $2 \rightarrow 2$ MEs for the 
parton-parton hard-scattering processes. Its {\pt}-ordered PS scheme is based on the DGLAP evolution formalism, which describes 
the probability for a parton $a$ to branch into two daughter partons $b$ and $c$:
\begin{equation}
	d\mathcal{P}_{a} = \frac{dp_{\perp}^{2}}{p_{\perp}^{2}} \sum_{b,c} \frac{\alpha_{s}(p_{\perp}^{2})}{2\pi}\, 
					P_{a\rightarrow bc}(z)\, dz  \label{eqn:DGLAP}
\end{equation}
where $P_{a\rightarrow bc}(z)$ denotes the DGLAP splitting kernel, $p_{\perp}^{2}$ represents the evolution scale of the branching, 
$z$ is the momentum fraction carried by one of the daughter partons, and $\alpha_{s}$ is the strong coupling. 

MPI in {\pythia} is simulated per event, and the probability of additional scatterings depends on the impact-parameter~\cite{Bashir:2025eut}. MPI is {\pt}-ordered and allows interleaved evolution along with ISR and FSR.

The final step in the transformation of colored partons to colorless hadrons is described by the Lund string fragmentation 
model in {\pythia}. The Lund string fragmentation model describes the fragmentation of the partonic state into a set of 
on-shell hadrons. It is based on the lattice QCD simulations, represents the interaction between colour-charged quarks as a 
colour flux tube, behaving like a relativistic string. Lattice QCD calculations support the idea that the potential energy 
between a quark and an antiquark increases linearly, which prevents quarks from existing as free particles. The string 
tension in the Lund string model is related to the fragmentation parameters but is not explicitly tunable as a single 
parameter. As quarks move apart in high-energy collisions, the string stretches and accumulates energy until it reaches a 
critical threshold, making it energetically favourable to create new quark-antiquark pairs (or diquark pairs) from the 
vacuum. This process of string breaking leads to the formation of hadrons, which inherit fractions of the initial energy 
and momentum from the string. This process repeats recursively, producing a cascade of hadrons until the available energy 
is exhausted. The key feature of the Lund fragmentation function is, it describes how energy and momentum are distributed 
among the produced hadrons.

The Lund model ensures that the fragmentation process yields identical results regardless of the direction from which the 
string is fragmented. This property leads to the Lund symmetric fragmentation function, which describes the probability 
that a hadron carries a fraction $z$ of the available longitudinal momentum:
\begin{equation}
f(z) \propto \frac{z^{(a_i-a_j)}(1-z)^{a_j}}{z} \exp\left(-\frac{b m_{\perp}^{2}}{z}\right)	\label{eqn:LundFunction}
\end{equation}
where $z$ denotes the momentum fraction carried by the produced hadron, $m_{\perp}$ is the transverse mass of the hadron, 
and $a_i$, $a_j$, and $b$ are phenomenological parameters governing the fragmentation process. The factor $(1-z)^{a}$ 
controls the sharing of longitudinal momentum among the produced hadrons, while the exponential term suppresses the 
production of hadrons with large transverse masses.

Hadrons are formed at the end of fragmentation - hadronization process. Finally, the unstable hadrons decay yielding the 
stable particles observed by the detector. 
\section{An overview of of the current status of {\pythia}}\label{sec:ext-tune}
Over the years, several tunes have been developed for {\pythia}~\cite{Corke:2010yf}, using the results from LEP, Tevatron, 
and the LHC. Early tunes of {\pythia} were primarily constrained using measurements of charged-particle multiplicities, 
event shape variables, fragmentation functions, and UE observables. The availability of high-precision measurements from 
the LHC over a broad kinematic range enabled the development of more sophisticated tunes that simultaneously constrained PS, 
MPI, color reconnection, and hadronization models.

The {\monash} is developed using the measurements from the Large Electron Positron (LEP) collider and early measurements 
by LHC experiments and represented a significant improvement over the previous tunes. The tuning strategy combined results 
from  $e^{+}e^{-}$ fragmentation data, charged-particle multiplicities, $p_T$ spectra of particles, and UE 
measurements with particular emphasis on the Lund string fragmentation model~\cite{Andersson:1983jt, Andersson:1983ia, Bowler:1981sb, Andersson:1997xwk}. 
With optimized values of the parameters, such as \verb|StringZ:aLund| and \verb|StringZ:bLund|, the {\monash} is able to provide a consistent 
description of a wide variety of observables, and became the default tune of {\pythia} for many experimental 
as well as phenomenological studies.

Expectedly, the development of {\pythia} continued as new results became available from the LHC experiments, particularly 
those from Run 2. The CMS Collaboration introduced the CP series of tunes, including the widely used CP5 tune 
~\cite{CMS:2019csb}. These were developed using the CMS measurements of UE, MB interactions, and top-quark production. 
The CP5 tune uses the \textsc{NNPDF}~\cite{Ball:2012, Ball:2013, car:1311} at NNLO and uses a consistent treatment of 
PDFs and the strong coupling constant across the hard scattering, PS, and MPI components. The tune improves the 
description of jet multiplicities, top-quark kinematics, and UE observables compared to earlier tunes and is currently 
one of the standard tunes used in CMS analyses.

The ATLAS collaboration developed a series of tunes based on measurements of MB, UE, and jet observables. The A14 
tune~\cite{ATL-PHYS-PUB-2014-021} is one of the most extensively used ATLAS tunes for {\pythia}. It provides an improved 
description of soft-QCD and UE related observables and continues to play an important role in precision measurements and 
searches for new physics.

Currently {\pythia} offers \textsc{VINCIA}~\cite{Giele:2007di, Brooks:2020upa} as 
an alternative shower model in which a color-connected parton pair acts as an antenna and generates the radiation rather 
than an individual parton. This may serve as a useful framework for estimating model uncertainties.
\section{The tuning framework}\label{sec:framework}
The objective of this study is to optimize the Lund Fragmentation model, a crucial component of {\pythia} and hence 
improve its description of the non-perturbative regime of QCD. 
\subsection{The scope}\label{sec:scope}
The following seven parameters in {\pythia}, which control the fragmentation part, have been chosen for optimization - 
\verb|StringZ:aLund|, \verb|StringZ:bLund|, \verb|StringPT:sigma|, \verb|StringFlav:aExtraDiquark|, 
\verb|StringFlav:aExtraSQuark|, \verb|StringFlav:rFactC| and \verb|StringFlav:rFactB|. 
Table~\ref{tab:tunedparams} has a brief description of each parameter, its default 
value and predefined ranges in the {\monash}. Among these, \verb|StringZ:aLund|, \verb|StringZ:bLund| and \verb|StringPT:sigma| affect the sharing of 
energy-momentum among the particles and hence, particle multiplicity in a jet. Particularly, the parameters 
\verb|StringZ:aLund| and \verb|StringZ:bLund| control the shape of the Lund fragmentation function 
(Eqn. \ref{eqn:LundFunction}). A higher value of \verb|StringZ:aLund| leads to softer fragmentation, resulting 
in a larger number of lower-momentum hadrons, whereas \verb|StringZ:bLund| controls the abundance of hadrons with 
large transverse-mass. \verb|StringZ:aLund| and \verb|StringZ:bLund| are the two most important parameters for 
the model of hadron production based on Lund Fragmentation Function. 
Production of di-quarks and hence, the abundance of baryons is controlled by \verb|StringFlav:aExtraDiquark|. 
\verb|StringFlav:aExtraSQuark|, \verb|StringFlav:rFactC| and \verb|StringFlav:rFactB| which affect the relative abundance 
of strange, charm and bottom hadrons, respectively. Their impact on inclusive charged-particle observables is 
generally weaker but these play an important role for obtaining a consistent description of the data. 

\verb|StringZ:aLund| and \verb|StringZ:bLund| are the two most important parameters for the Lund Fragmentation Function 
based model of hadron production implemented in {\pythia}. The optimization scheme takes that into account as is 
mentioned later in the paper.
\begin{table*}[!h]
\centering
\begin{tabular}{l|p{7cm}|p{1.1cm}|p{1.2cm}|p{2cm}}
\hline\hline
\textbf{Parameter name}  		& \textbf{Description}  & \textbf{Default Value in Monash} & \textbf{Range in Monash} & \textbf{Range for tuning} \\
\hline\hline
\verb|StringZ:aLund| 			& Controls the longitudinal momentum distribution of produced hadrons. & 0.68	& 0.0 -- 2.0	& 0.2 -- 1.2	\\
\hline
\verb|StringZ:bLund| 			& Controls the suppression of hadrons with large transverse masses. & 0.98	& 0.2 -- 2.0	& 0.6 -- 1.6 	\\
\hline
\hline
\hline
\verb|StringPT:sigma|			& Width of the $p_{T}$ distribution generated during string breaking. & 0.335  	& 0.0 -- 1.0  	& 0.1675 -- 0.5025	\\
\hline\hline
\verb|StringFlav:aExtraDiquark|	& Additional suppression or enhancement factor for diquark production during string fragmentation - affects baryon production. & 0.97	& 0.0 -- 2.0	& 0.485 – 1.455		\\
\verb|StringFlav:aExtraSQuark| 	& Additional suppression or enhancement factor for strange-quark production during string fragmentation. & 0.0		& -1.0 -- 2.0	& -0.5 -- 0.5		\\
\verb|StringFlav:rFactC| 		& Modification factor controlling charm-hadron production in fragmentation. & 1.32	& 0.0 -- 2.0  	& 0.66 – 1.98		\\
\verb|StringFlav:rFactB|		& Modification factor controlling bottom-hadron production in fragmentation. & 0.855	& 0.0 -- 2.0  	& 0.4275 – 1.2825		\\
\hline\hline
\end{tabular}
\caption{Parameters controlling Lund string fragmentation in {\pythia} to be optimized in this study -- parameter name, brief descriptions, 
		default values, predefined ranges in the {\monash} and range for tuning.}
\label{tab:tunedparams}
\end{table*}

Now, we can not directly observe the evolution of a 
parton into a jet of hadrons. Experimentally we can only observe the stable hadrons and the decay products of the 
unstable hadrons. The combined effects of PS, fragmentation and decay are embedded in the particle identity, sharing of 
energy-momentum among the particles in a jet, relative abundance of different types of hadrons, jet sub-structure, 
etc. Hence, we need to choose suitable observables which are sensitive to these processes. We note that due to high 
luminosity, pile up is a serious problem at the LHC and although a lot of progress has been made in removing its 
effect at the jet level, it is still not sufficient at the particle level, particularly for the neutral particles. 
Hence, observables related to charged particles may be more suitable for our purpose.
\subsection{Data availability}\label{sec:rivet-tool}
Experimental results from ATLAS and CMS are used to optimize the Lund Fragmentation Model. Typically the LHC experiments 
provide distributions of the observables after removing the effects of the detector. The Durham High Energy Physics 
Database, \textsc{HEPDATA}~\cite{buc:06} is an open-access repository for published data from particle physics experiments.
The {\rivet}~\cite{buc:2013} toolkit facilitates analysis of simulated collision events and comparison with the 
published experimental results. Currently it includes more than 2000 analysis routines. For this study we have used 
the {\rivet} (v4.1.2) framework for accessing a large number of results from CMS and ATLAS for optimizing the 
parameters of the Lund fragmentation function used in {\pythia} as well as validating the optimized parameter set.

{\prof}~\cite{buc:2010} (v2.5.6), a parametrization based tuning software, is used for this study. It provides a 
systematic and computationally efficient framework for tuning multiple parameters of an MC event generator 
and is extensively used by experimental collaborations including ATLAS and CMS. The workflow consists 
of the following steps -- parameter sampling, event generation, parametrization, and optimization.

In the first step, a set of points in the parameter space of the generator is sampled. These points are typically chosen 
using random or space-filling methods (e.g., Latin hypercube sampling) to ensure a good coverage of the multi-dimensional 
parameter space. 
The parameter ranges are chosen depending on physics motivation, sensitivity of the 
observable to the parameter and pre-defined range of the parameter, or depending on best possible existing tunes.
For each sampled parameter point, MC events are generated 
and passed to the {\rivet} which mimics the analyses performed by the experiments and produces histograms which may be 
compared with the experimental results.

In the next step, the generator response for each bin ($b$) of an observable used for the tuning is described by a polynomial 
function: 
\begin{equation}
MC^{(b)}(p) \approx f^{(b)}(p) 
		= \alpha_0^{(b)} + \sum_i \beta_i^{(b)}\, p'_i + 
		  \sum_{i \le j} \gamma_{ij}^{(b)}\, p'_i\, p'_j \label{eqn:tune-res}
\end{equation}
where, $MC^{(b)}(p)$ denotes the response of the MC generator for the bin $b$, $f^{(b)}(p)$ models the MC response for 
that bin as a function of the parameter vector $p$, and $\alpha$, $\beta$ and $\gamma$ are the coefficients. The shifted 
parameter vector is defined as $p' = p - p_{0}$, where $p_{0}$ denotes the nominal parameter values. This approximation 
of the response serves as a fast surrogate model, enabling the prediction of the observable for arbitrary parameter 
values without the need to generate MC events. 

Once this interpolation is done, a goodness of fit function is defined, usually in terms of a {\CHI} that quantifies 
the agreement between the parameterized MC predictions and the experimental data. This function incorporates 
experimental uncertainties and, optionally, weights for different observables. A $\chi^{2}$ minimization with respect to 
a reference dataset is done to obtain the optimal (`tuned') values of the parameters of the MC generator, as described 
in Eq.~\ref{eqn:chi2}.
\begin{equation}
\chi^2(p) = \sum_{\mathcal{O}} \omega_{\mathcal{O}} \sum_{b \in \mathcal{O}} \frac{\left( f^{(b)}(p) - R_b \right)^2}{\Delta_b^2} \label{eqn:chi2}
\end{equation}
where $R_b$ is the reference value for bin $b$, $\Delta_b$ is the total uncertainty in that bin, and 
$\omega_{\mathcal{O}}$ is the statistical weight assigned to each observable.

In the final step, numerical minimization techniques are employed to find the parameter set that minimizes the 
$\chi^2$. Since the evaluation of the parameterized model is computationally inexpensive, the optimization can be 
performed efficiently even in high-dimensional parameter spaces. 
\section{Optimization of Lund Fragmentation Function}\label{sec:tuning}
For the optimization procedure we need to identify observables which are sensitive to the chosen parameters of the 
model. Also, exploring the entire range of a parameter allowed by {\pythia} will be computationally expensive and 
not useful. Hence, it is important to choose judiciously, for each parameter, the range to be explored for the study. 
The choice of observables and the parameter ranges are inter-related.

\begin{figure*}[!h]
\centering
\includegraphics[width=0.4\textwidth, page=1]{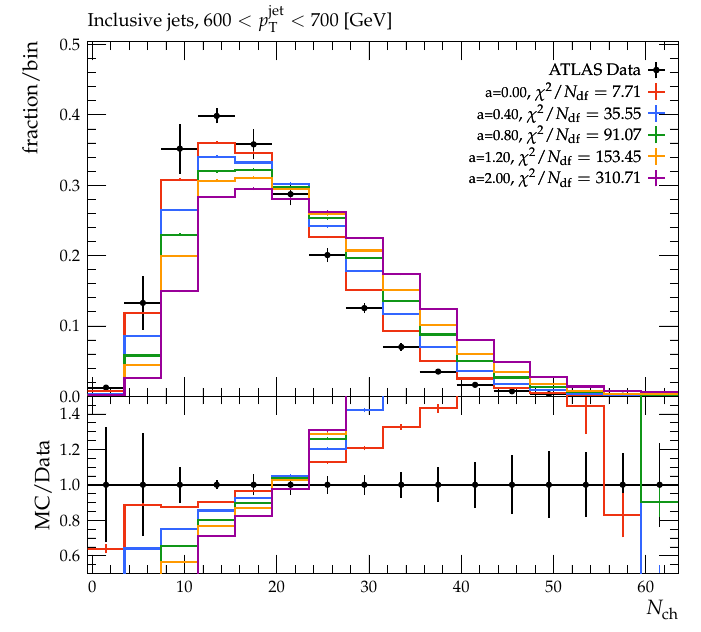}
\includegraphics[width=0.4\textwidth, page=1]{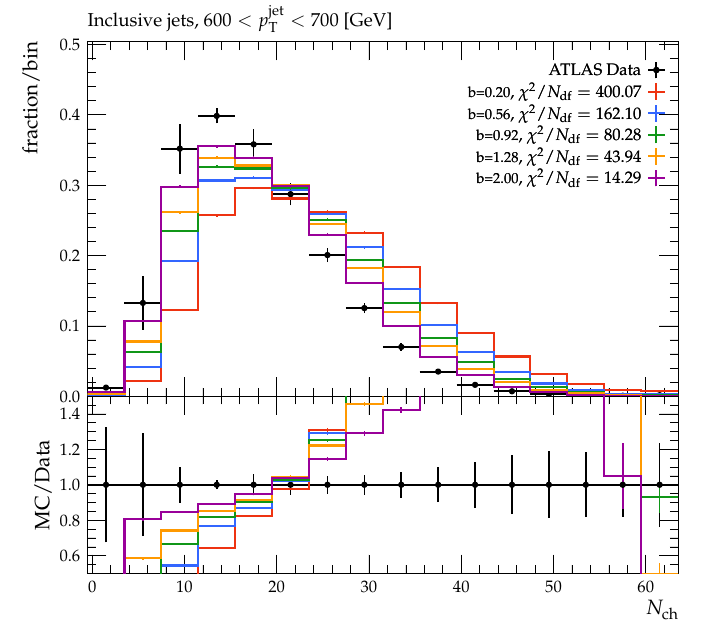}
\caption{Charged-particle multiplicity ($N_{\mathrm{ch}}$) for inclusive jets with 
	$600 < p_{\mathrm{T}}^{\mathrm{jet}} < 700$ GeV are shown in data and compared 
	with the predictions obtained with the scanned values of \texttt{StringZ:aLund} 
	along with the {\CHI} values for each parameter point (left). The same is also shown 
	for the \texttt{StringZ:bLund} (right).} 
\label{fig:abLund}
\end{figure*}

From the large number of analyses available through the {\rivet} framework, a number of observables sensitive to 
different aspects of QCD, such as PS evolution, hadronization, and UE activity are chosen. These observables 
include charged particle multiplicity, $p_{T}$ of particles, event shape variables, energy-energy correlators, 
and jet-related quantities. The complete list of analyses considered for this study, for optimization of the model 
as well its subsequent validation, is provided in Table~\ref{tab:rivet_analyses}.
\begin{table*}[!h]
\centering
\footnotesize
\begin{tabular}{l|p{12cm}}
\hline\hline\noalign{\smallskip}
        \textbf{Rivet ID} & \textbf{Measurement} \\
\noalign{\smallskip}\hline\hline\noalign{\smallskip}
\multicolumn{2}{l}{\textit{Sensitivity, optimization and validation studies: HardQCD events}} \\
\noalign{\smallskip}\hline\noalign{\smallskip}
\texttt{ATLAS\_2018\_I1711114} & $g \to b\bar{b}$~\cite{ATLAS:2018zhf} \\
\texttt{ATLAS\_2019\_I1772062} & Soft-drop observables~\cite{ATLAS:2019mgf} \\
\texttt{ATLAS\_2019\_I1740909} & Jet fragmentation using charged particles~\cite{ATLAS:2019rqw} \\
\texttt{ATLAS\_2019\_I1724098} & Jet substructure~\cite{ATLAS:2019kwg} \\
\texttt{ATLAS\_2020\_I1790256} & Lund jet plane with charged particles~\cite{ATLAS:2020bbn} \\
\texttt{ATLAS\_2023\_I2625697} & Transverse energy-energy correlations in multijets~\cite{ATLAS:2023tgo} \\
\texttt{CMS\_2018\_I1682495}   & Jet mass in dijet events~\cite{CMS:2018vzn} \\
\texttt{CMS\_2019\_I1719955}   & Azimuthal separation in nearly back-to-back jet topologies in inclusive 2- and 3-jet events~\cite{CMS:2019joc} \\
\texttt{CMS\_2022\_I2170533}   & Jet multiplicity and jet transverse momentum in multijet events~\cite{CMS:2022drg} \\
\texttt{CMS\_2024\_I2760466}   & Energy correlators inside jets and determination of the strong coupling~\cite{CMS:2024mlf} \\
\noalign{\smallskip}\hline\noalign{\smallskip}
\multicolumn{2}{l}{\textit{Validation studies: HardQCD events}} \\
\noalign{\smallskip}\hline\noalign{\smallskip}
\texttt{ATLAS\_2017\_I1637587} & Soft-Drop Jet Mass~\cite{ATLAS:2017zda} \\
\texttt{ATLAS\_2018\_I1634970} & ATLAS Inclusive jet and dijet cross section measurement~\cite{ATLAS:2017ble} \\
\texttt{ATLAS\_2020\_I1808726} & Hadronic event shapes in multijet final states~\cite{ATLAS:2020vup} \\
\texttt{CMS\_2016\_I1459051}   & Measurement of the inclusive jet cross-section~\cite{CMS:2016jip} \\
\texttt{CMS\_2018\_I1643640}   & Azimuthal correlations for inclusive 2-jet, 3-jet, and 4-jet events~\cite{CMS:2017cfb} \\
\texttt{CMS\_2021\_I1972986}   & Measurement and QCD analysis of double-differential inclusive jet cross sections~\cite{CMS:2021yzl} \\
\texttt{CMS\_2021\_I1932460}   & Measurement of double-parton scattering in inclusive production of four jets with low transverse momentum~\cite{CMS:2021lxi} \\
\noalign{\smallskip}\hline\noalign{\smallskip}
\multicolumn{2}{l}{\textit{Validation studies: Minimum bias events}} \\
\noalign{\smallskip}\hline\noalign{\smallskip}
\texttt{ATLAS\_2016\_I1467230} & Track-based minimum bias with low-pT tracks at 13 TeV~\cite{ATLAS:2016zba} \\
\texttt{ATLAS\_2016\_I1419652} & Track-based minimum bias at 13 TeV in ATLAS~\cite{ATLAS:2016zkp} \\
\texttt{CMS\_2018\_I1708620}   & Energy density vs pseudorapidity in proton-proton collisions at $\sqrt{s}=13$~TeV~\cite{CMS:2018lqt} \\
\texttt{CMS\_2018\_I1680318}   & Charged particle distributions in different final states at 13 TeV~\cite{CMS:2018nhd} \\
\texttt{CMS\_2025\_I2924533}   & Distributions of event shape observables for 13 TeV inelastic pp collision~\cite{CMS:2025sws} \\
\noalign{\smallskip}\hline\hline
\end{tabular}
\caption{Measurements used in this study, with their Rivet analysis identifiers.}
\label{tab:rivet_analyses}
\end{table*}
First, eleven equispaced points are chosen spanning the entire range for of a parameter allowed by {\monash} of 
{\pythia} (v8.317). For each point of the parameter, say \verb|StringZ:aLund|, 10 million QCD events 
(\verb!HardQCD!) are generated using {\rivet} keeping all other parameters at their default values and the observables 
corresponding to the published results in Table \ref{tab:rivet_analyses} are evaluated. Figure~\ref{fig:abLund} shows 
comparisons of the distributions obtained from simulation with data for charged particle multiplicity ($N_{ch}$) of 
inclusive jets with $600 < p_{T}^{jet} < 700$ GeV from the \verb!ATLAS_2019_I1740909! analysis. Similar distributions 
obtained for \verb|StringZ:bLund| are also shown. The {\CHI} values are also estimated for each value of the parameter 
is also obtained. This is performed for all the observables of the analyses listed in Table~\ref{tab:rivet_analyses}.

\begin{figure*}[!h]
\centering
\includegraphics[width=0.45\textwidth, page=1]{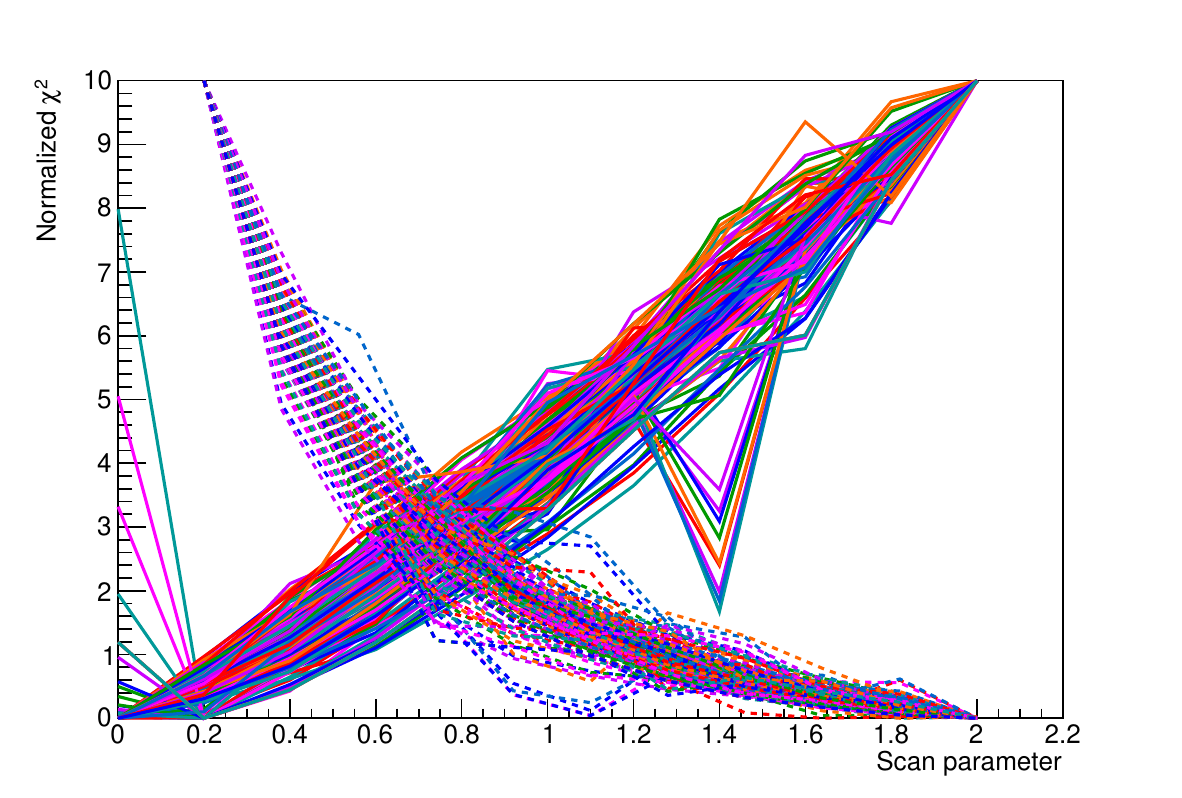}
\includegraphics[width=0.45\textwidth, page=1]{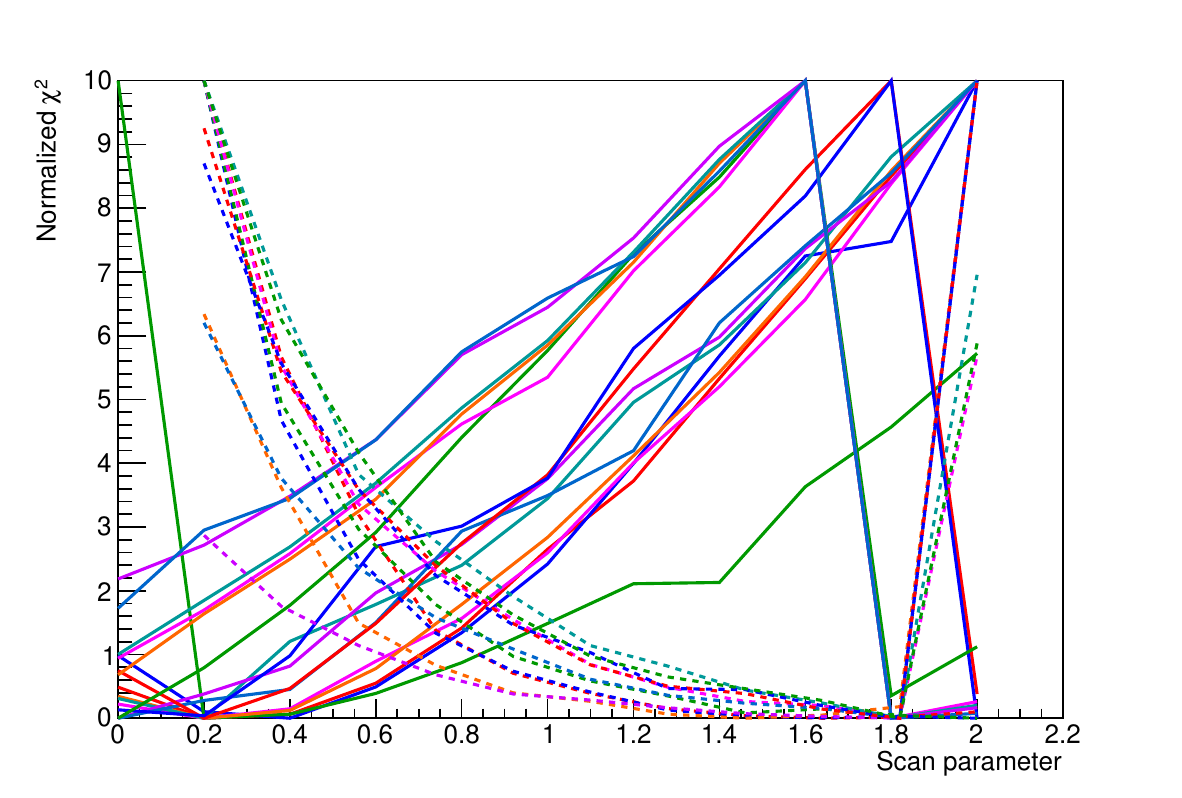}
\caption{The normalized (scale: 1--10) {\CHI} values as a function of the 
	\texttt{StringZ:aLund} and \texttt{StringZ:bLund} parameters for all observables in 
	the \texttt{ATLAS\_2019\_I1740909} (left) and \texttt{CMS\_2024\_I2760466} (right) 
	analyses are shown.}
\label{fig:norm-chi2}
\end{figure*}

The levels of agreement between data and MC are different for different variables. Hence, to facilitate comparison 
between different observables, the {\CHI} values obtained for one variable for different values of a parameter are 
scaled between $0-10$ and plotted against the parameter. Figure \ref{fig:norm-chi2} shows such plots for all the 
variables in the analyses \verb|ATLAS_2019_I1740909| and \verb|CMS_2024_I2760466| for \verb|StringZ:aLund| and 
\verb|StringZ:bLund|. The plots show that data favours a lower value of \verb|StringZ:aLund|, while a higher value 
of \verb|StringZ:bLund| is preferred. Usually the {\CHI} monotonically increases, or decreases with a parameter, 
but there are occasional sharp fluctuations.
The results of the sensitivity studies are used to choose the parameter ranges to be used by {\prof} 
for the optimization. The range for a parameter is chosen such that it covers a $\pm$50\% variation of its default 
value in {\monash}. This ensures that the region favored by data is covered and also the parametrization of the 
response as required by Eqn. \ref{eqn:tune-res} is done properly. The selected ranges considered for the tuning 
are shown in Table~\ref{tab:tunedparams}.

{\prof} then generated 2500 random multi-dimensional points in the 7-dimensional parameter space for the final 
tuning (\verb!prof2-sample!). For each combination of parameters, 20M events were generated to keep the statistical 
uncertainty small. 
The distributions of the observables obtained for each sampled parameter point are used to determine the coefficients 
of the polynomial interpolation function given in Equation \ref{eqn:tune-res}. The quality of the interpolation is 
assessed through residual studies (\verb!prof2-residuals!), which compare the interpolated predictions with the actual 
results. Observables exhibiting large residuals, or fluctuations are excluded to ensure a reliable parametrization and 
hence, optimization. 

\begin{figure*}[!h]
\centering
\includegraphics[width=0.33\textwidth, page=1]{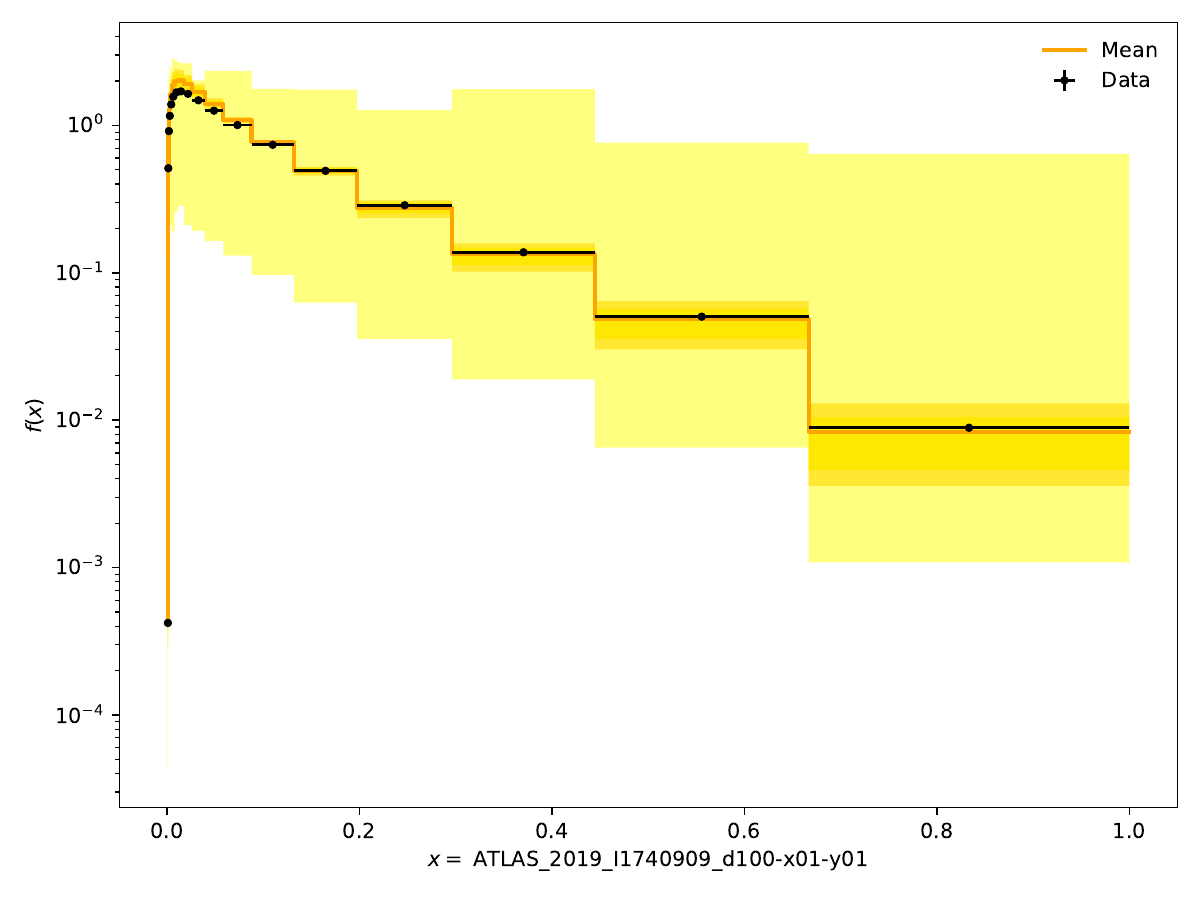}
\includegraphics[width=0.33\textwidth, page=1]{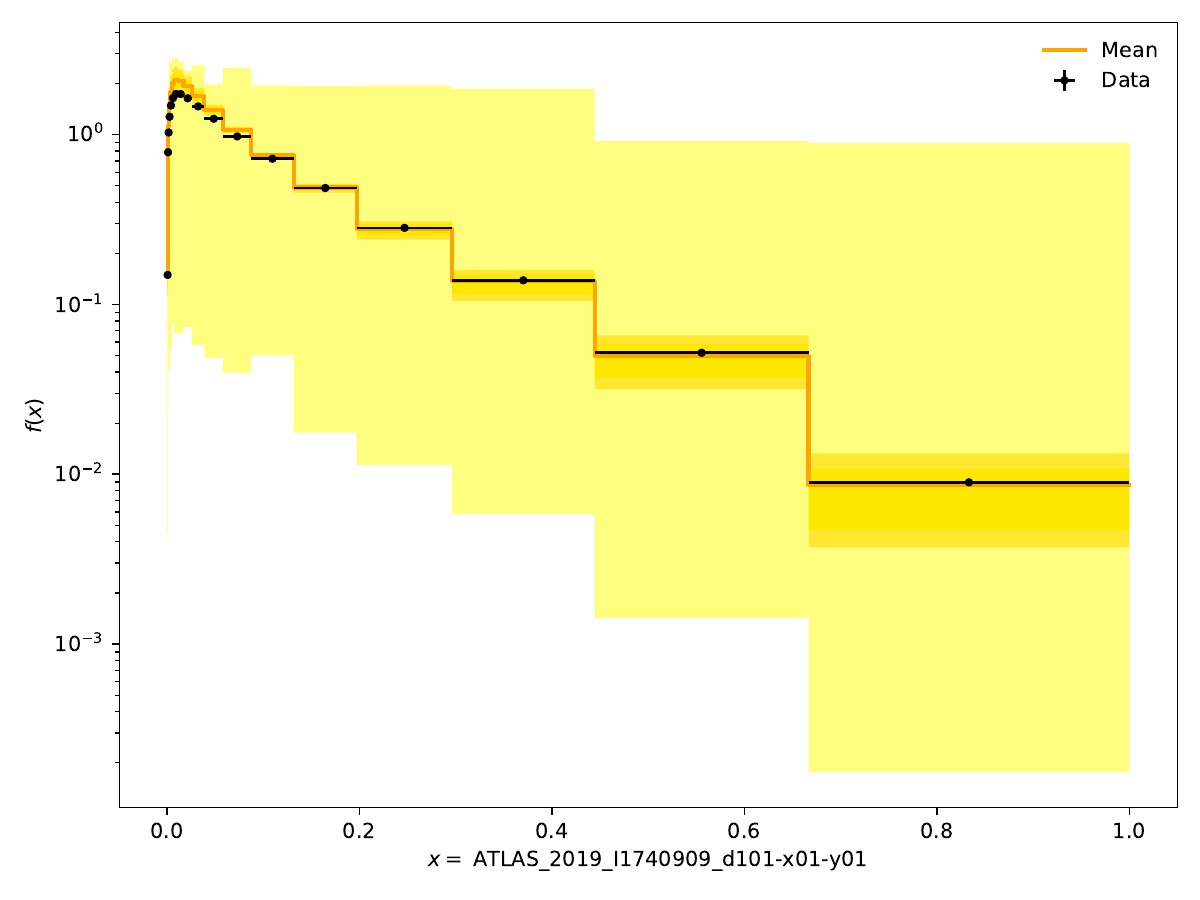}
\includegraphics[width=0.33\textwidth, page=1]{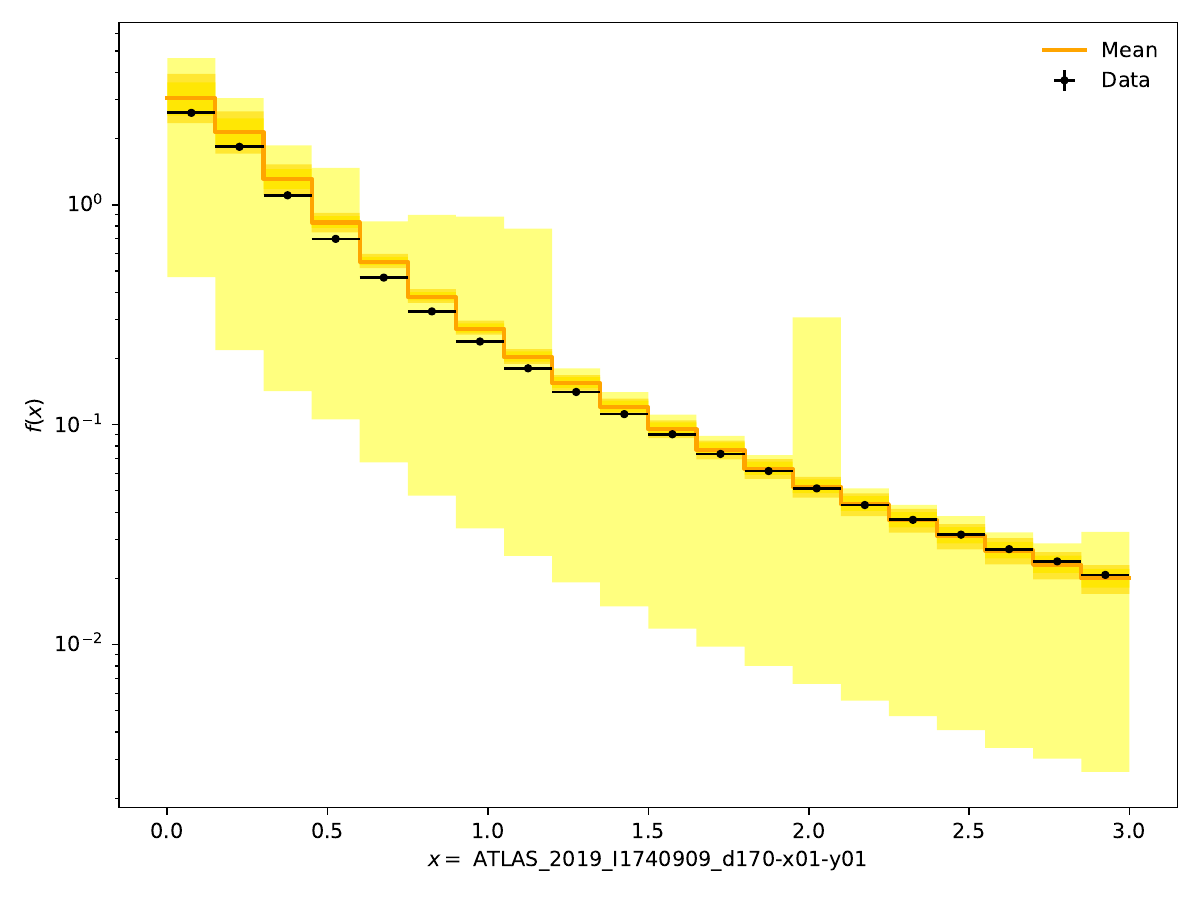}
\includegraphics[width=0.33\textwidth, page=1]{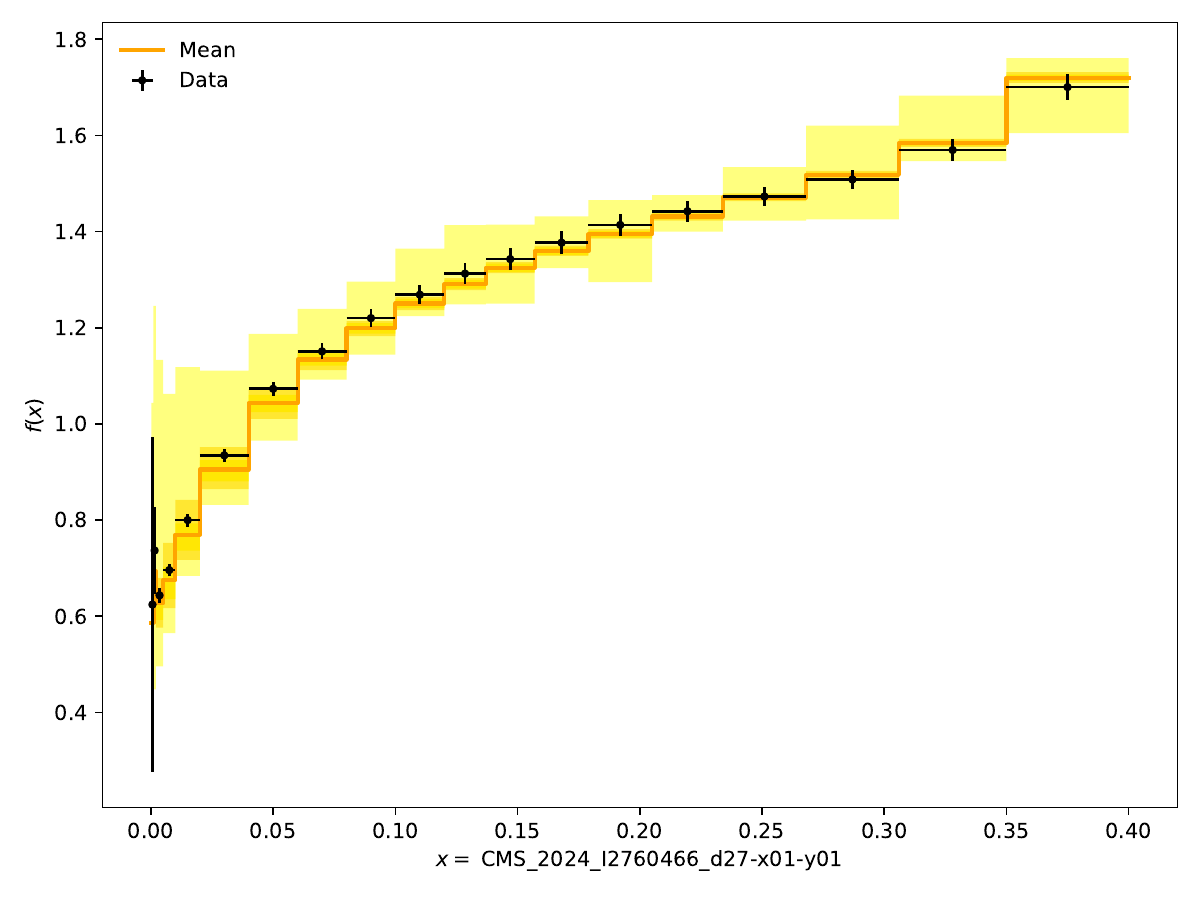}
\includegraphics[width=0.33\textwidth, page=1]{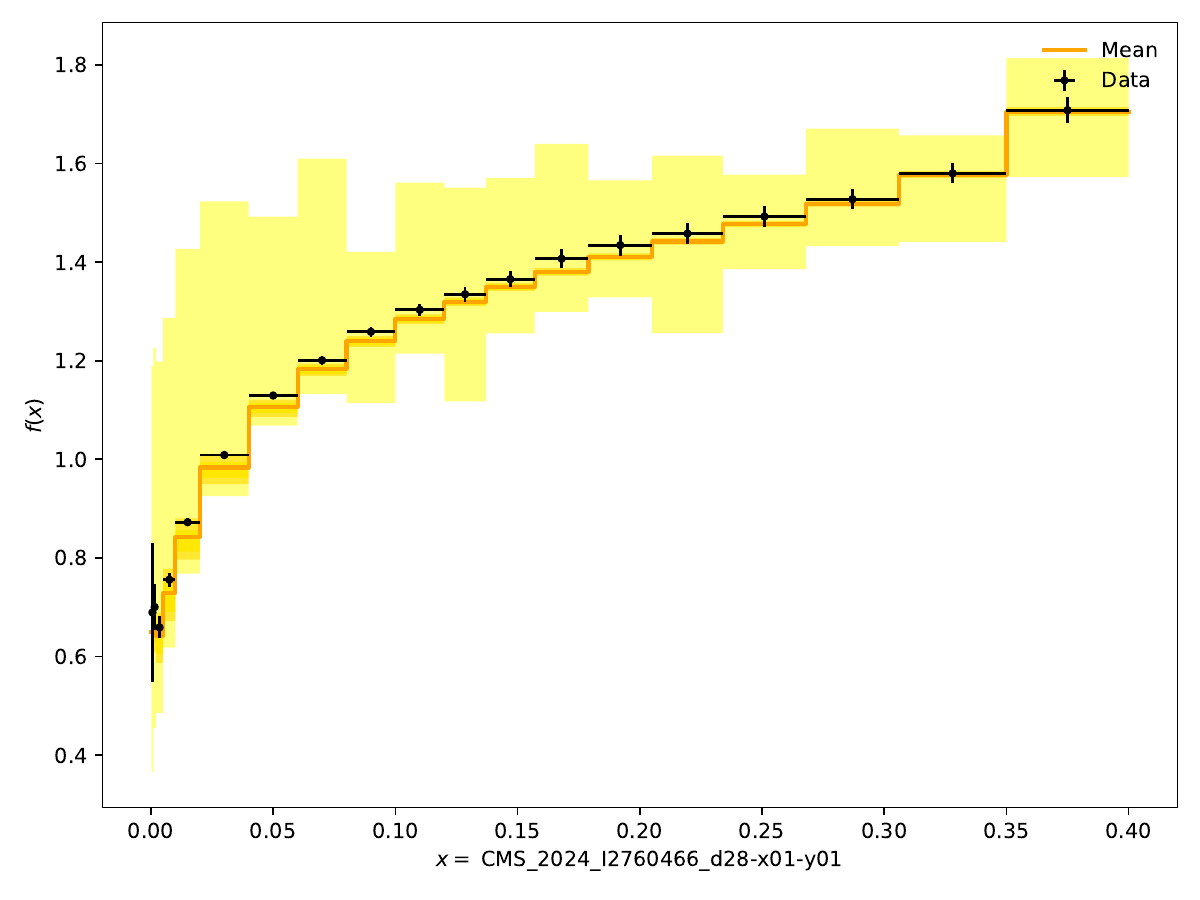}
\includegraphics[width=0.33\textwidth, page=1]{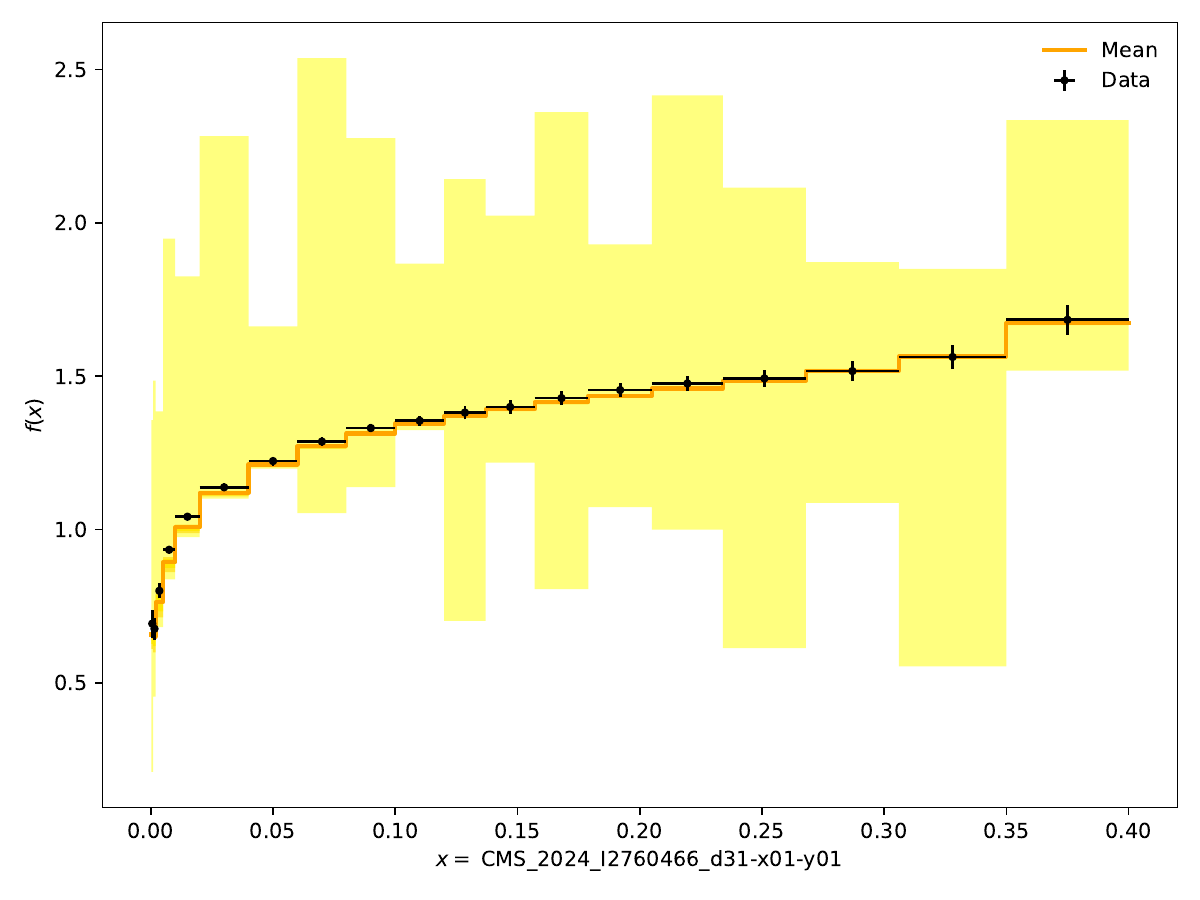}
\caption{Envelope plots illustrating the coverage of the experimental measurements by the 
	sampled parameter space are shown for the observables of the 
	\texttt{ATLAS\_2019\_I1740909} analysis (row 1). The same is also shown for the 
	\texttt{CMS\_2024\_I2760466} analysis (row 2).}
\label{fig:envelope}
\end{figure*}

To further validate the chosen parameter ranges, envelope studies are performed (\verb!prof2-envelopes!). The predictions 
obtained from the sampled parameter points are compared with the experimental measurements to verify that the parameter 
space adequately cover the data. This step helps ensure that the optimal parameter values are contained within the 
sampled region and reduces the risk of extrapolation during the tuning procedure. Figure~\ref{fig:envelope} shows the 
envelopes for the three observables from the analyses \verb!ATLAS_2019_I1740909! and \verb!ATLAS_2019_I1772062!. 

Additionally, the sensitivity of each observable to the generator parameters is evaluated (\verb!prof2-sens!) using 
the interpolated response functions. Observables exhibiting a smooth and well behaved dependence on a given parameter 
is expected to contribute to the optimization process, whereas observables with weak sensitivity may not do so. If an 
observable do not have a well behaved dependence on any of the parameters it will not be suitable. 

The final set of observables used in the tuning are marked by their sensitivity to and well behaved dependence 
on the parameters \texttt{StringZ:aLund} and \texttt{StringZ:bLund}. A selected observable may not be sensitive to 
any of the other five parameters but if it has a dependence, it should not be fluctuating.  
A final interpolation is constructed using the chosen set of observables and the values of the fragmentation 
parameters are optimized by minimizing a global $\chi^{2}$ function (\verb!prof2-tune!). 
The minimization is done simultaneously for all the seven parameters and takes into account correlations 
among themselves and ensures a consistent global description of the data. 

The optimized parameter set for the Lund Fragmentation Function obtained in this work is shown in 
Table~\ref{tab:param-tuned-values} and is named {\vb}. 
\begin{table*}[!h]
\centering
\begin{tabular}{l|c|c|c|c}
\hline
	\textbf{Parameter} 			& \textbf{Monash default} 	& \textbf{VB26 tune}   & \textbf{Eigentune} 	& \textbf{Bootstrap}\\
\hline
\verb|StringZ:aLund|			& 0.68		& 0.292508  & $\pm 0.00428$	& $\pm 0.123790$	\\
\verb|StringZ:bLund|			& 0.98		& 1.391979  & $\pm 0.00637$	& $\pm 0.093927$	\\
\verb|StringPT:sigma|			& 0.335		& 0.365721  & $\pm 0.00103$	& $\pm 0.018296$	\\
\verb|StringFlav:aExtraDiquark|		& 0.97		& 1.270779  & $\pm 0.00492$	& $\pm 0.180239$	\\
\verb|StringFlav:aExtraSQuark|		& 0.0		& -0.382430 & $\pm 0.00508$	& $\pm 0.135996$	\\
\verb|StringFlav:rFactC|		& 1.32		& 1.335117  & $\pm 0.00767$	& $\pm 0.139647$	\\
\verb|StringFlav:rFactB|		& 0.855		& 0.619974  & $\pm 0.00499$	& $\pm 0.107876$	\\
\hline
\end{tabular}
\caption{The values of the tuned parameters obtained from the final optimization procedure together with the uncertainties on 
		them estimated using the Eigentune and Bootstrap techniques. Default values of the parameters in MONASH are given 
		for reference.}
\label{tab:param-tuned-values}
\end{table*}
\section{Validation of the optimized model}\label{sec:valid-tune}
A number of tests are done to validate the {\vb}. An independent set of QCD events is generated using the 
{\vb} and analyzed using the {\rivet} framework towards this end.

\begin{figure*}[!h]
\centering
\includegraphics[width=0.33\textwidth, page=1]{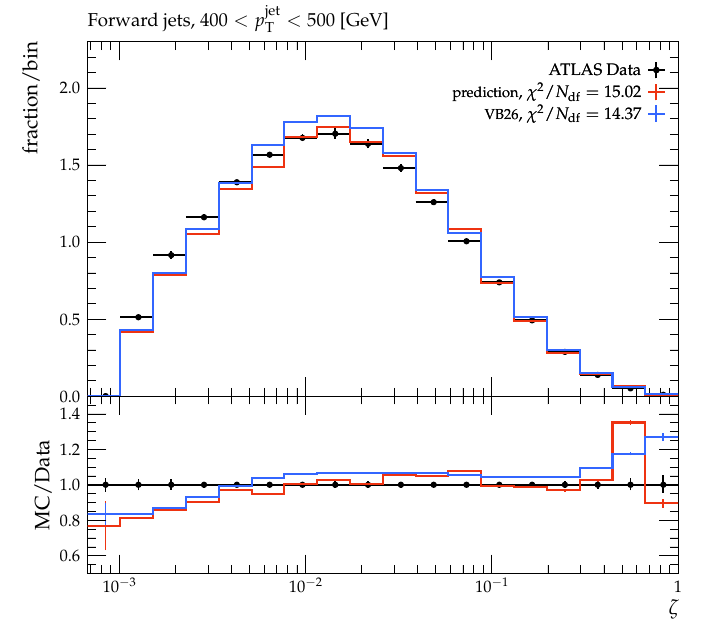}
\includegraphics[width=0.33\textwidth, page=1]{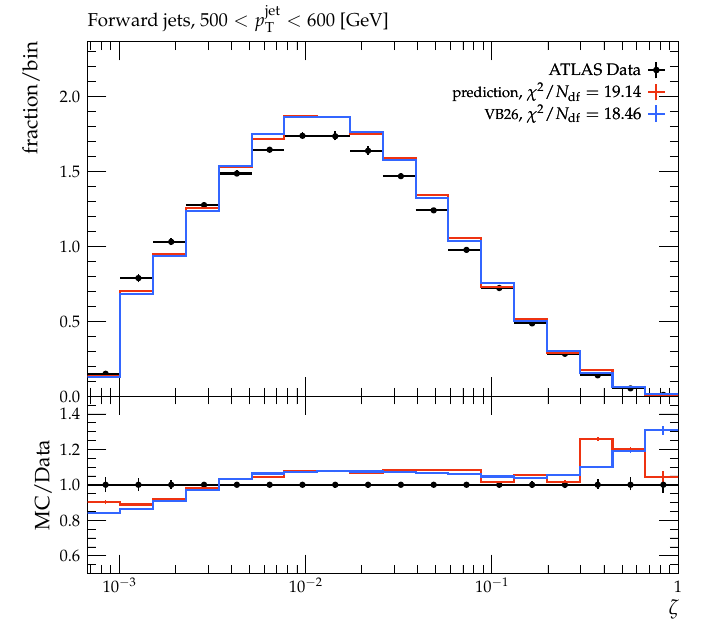}
\includegraphics[width=0.33\textwidth, page=1]{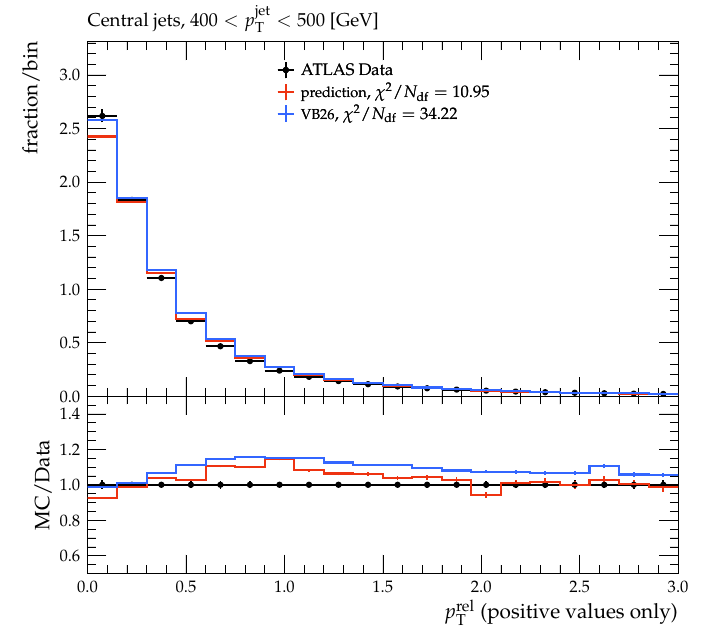}
\includegraphics[width=0.33\textwidth, page=1]{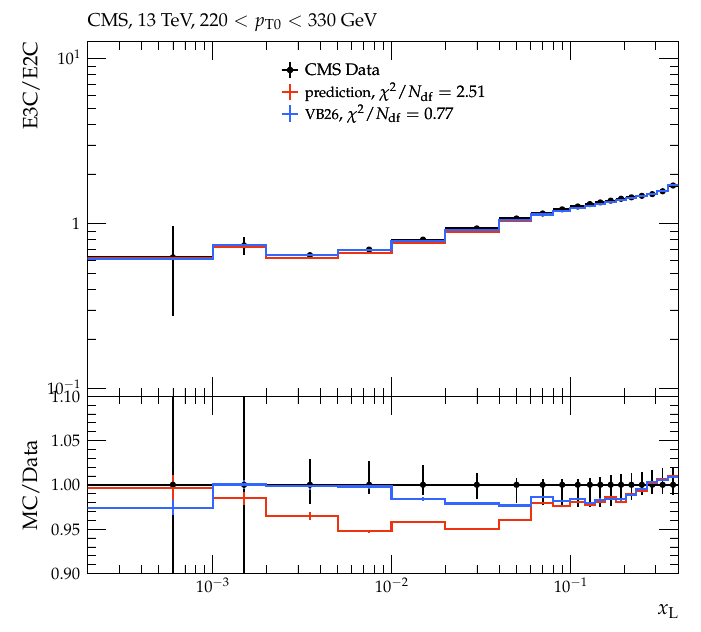}
\includegraphics[width=0.33\textwidth, page=1]{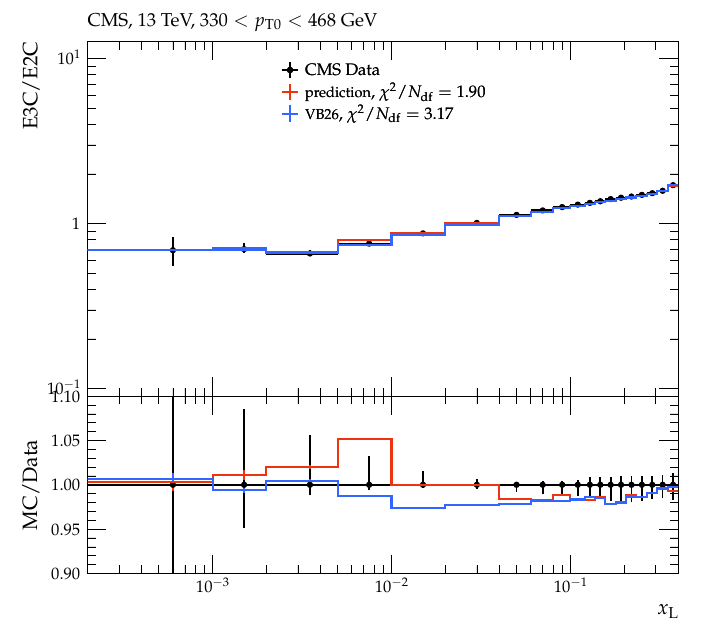}
\includegraphics[width=0.33\textwidth, page=1]{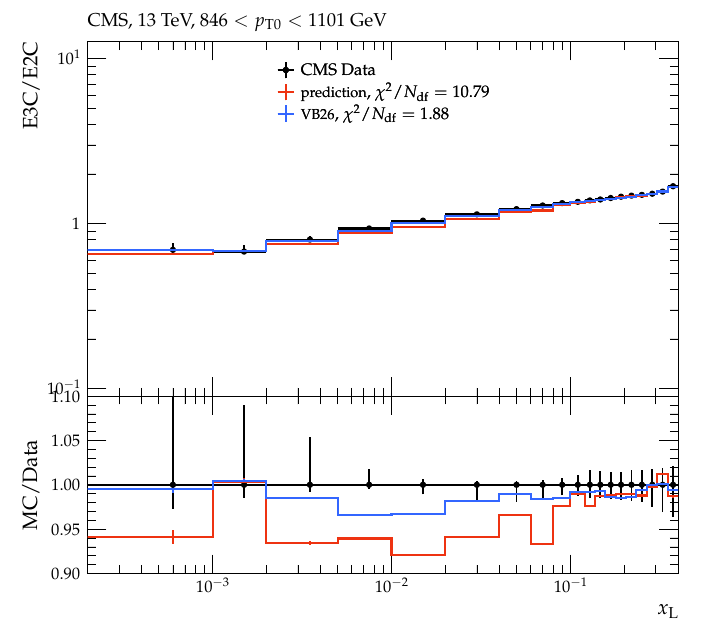}
\caption{The Experimental measurements are compared with the predictions by {\prof} through interpolation and the 
		predictions of the {\vb} tune. along with the {\CHI} values for the selected observables of the 
		\texttt{ATLAS\_2019\_I1740909} analyses (top row). The same for the \texttt{CMS\_2024\_I2760466} 
		are also shown (bottom row).} 
\label{fig:closure}
\end{figure*}

The predictions by the final interpolation done by {\prof} (\verb!prof2-predict!) and the {\vb} for a number of 
observables from \verb!ATLAS_2019_I1740909! and \verb!ATLAS_2019_I1772062! along with the experimental results are 
shown in Figure~\ref{fig:closure} and compared with data. The interpolation and the {\vb} agree quite well. This 
confirms that the parameterized model developed by {\prof} provides an accurate description of the generator 
response throughout the tuned parameter space and the optimization process is correct.

Next, we compare the predictions of \textsc{VB26} and \textsc{MONASH} tunes with data to see if the optimization has improved the Lund 
Fragmentation Model. This includes observables included in the optimization, and also a different set of observables which are from analyses listed in 
Table~\ref{tab:rivet_analyses}. The comparison is done for observables which are directly related to the fragmentation 
part to see if the optimization has improved it. Another important test is to check how the optimization of the 
fragmentation function has affected other aspects of {\pythia}. For this the predictions of \textsc{VB26} and \textsc{MONASH} tunes 
are compared with data for some observables which are not directly related to the fragmentation part. 

\begin{figure*}[!h]
\centering
\includegraphics[width=0.24\textwidth, page=1]{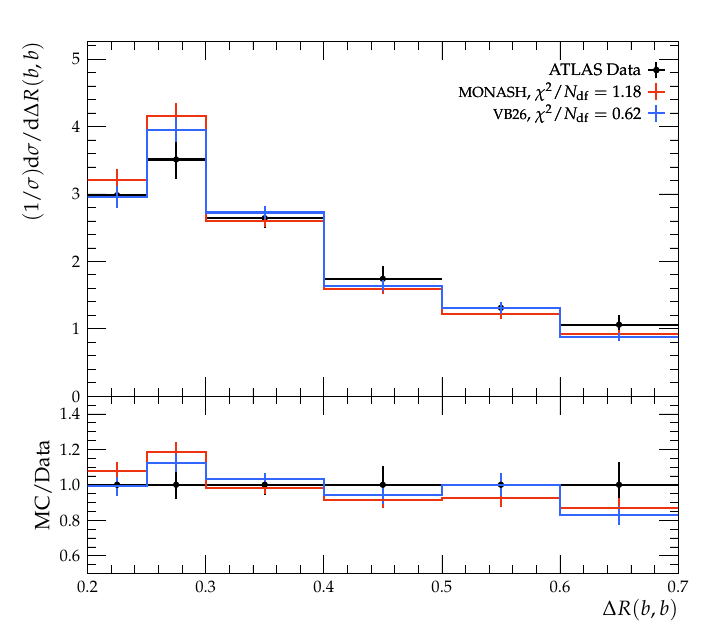}
\includegraphics[width=0.24\textwidth, page=1]{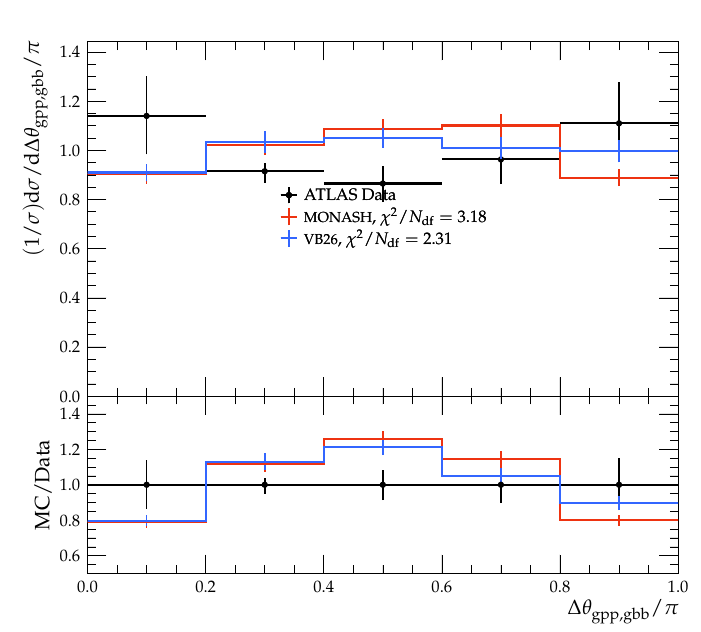}
\includegraphics[width=0.24\textwidth, page=1]{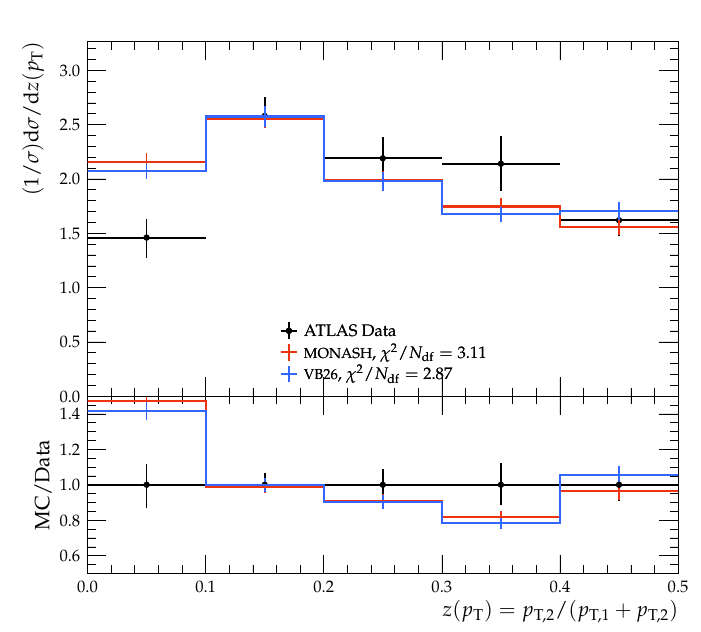}
\includegraphics[width=0.24\textwidth, page=1]{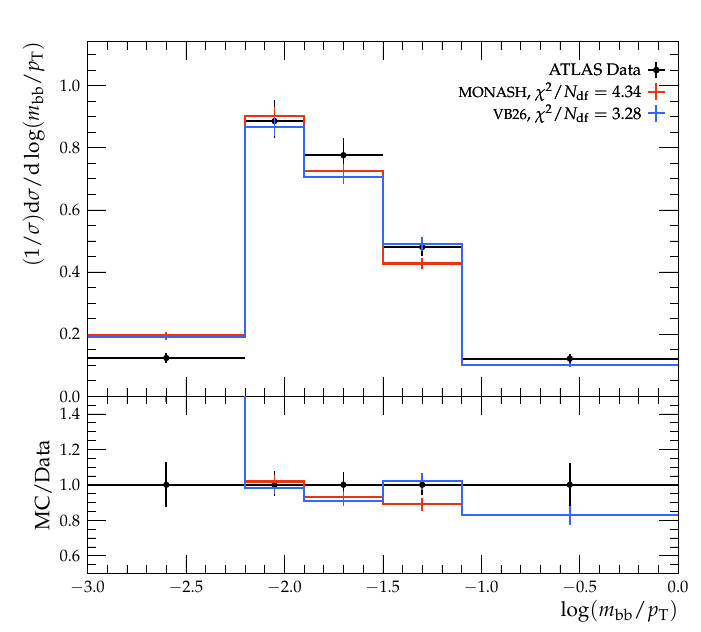}
\caption{Comparison of the experimental data with the predictions of the {\monash} and
        {\vb} are shown along with the {\CHI} values for the selected observables of the
        \texttt{ATLAS\_2018\_I1711114} analyses.}
\label{fig:results-ATLAS_2018_I1711114}
\end{figure*}

A study of gluon splitting to a pair of bottom and anti-bottom quarks
($g$ $\to$ $b\overline{b}$) is done by ATLAS
using pp collisions at $\surd{s} = 13$ TeV~\cite{ATLAS:2018zhf}. The observables studied are -- opening angle between the
b-quarks ($\Delta$R(b,b)), momentum sharing ($z(p_{T})$) and orientation of the gluon splitting relative to the gluon
production plane ($\Delta{\theta}_{ppg.gbb}$). Figure \ref{fig:results-ATLAS_2018_I1711114} shows that VB26 agrees better
than MONASH for all the distributions.

\begin{figure*}[!h]
\centering
\includegraphics[width=0.24\textwidth, page=1]{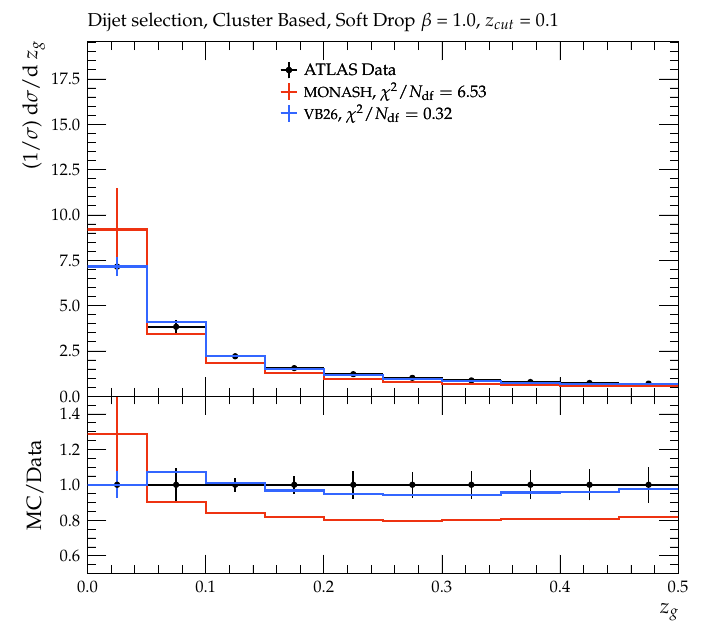}
\includegraphics[width=0.24\textwidth, page=1]{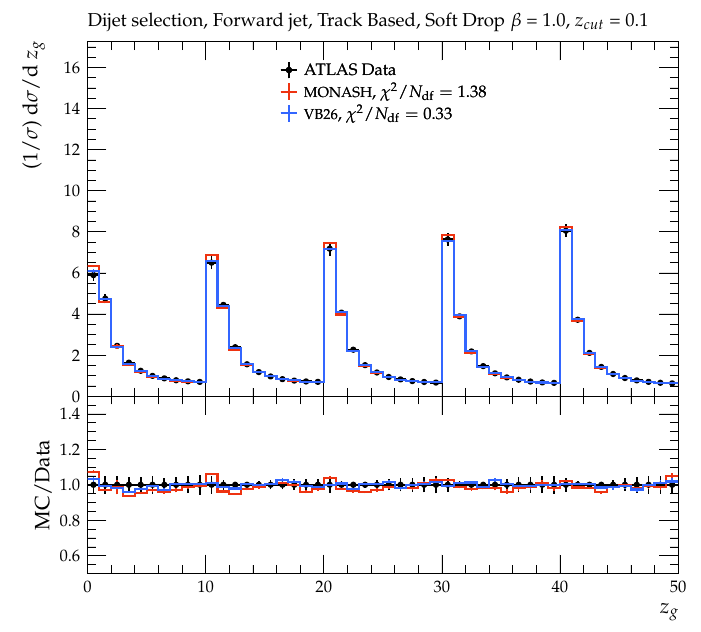}
\includegraphics[width=0.24\textwidth, page=1]{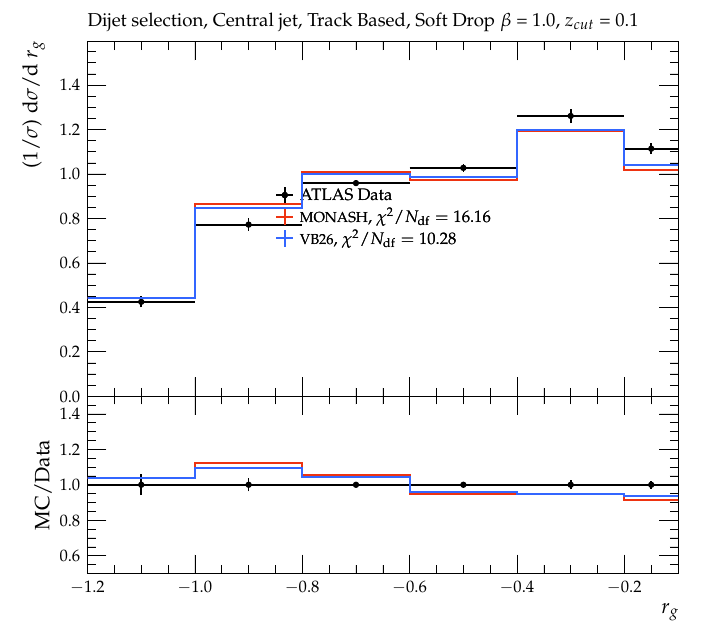}
\includegraphics[width=0.24\textwidth, page=1]{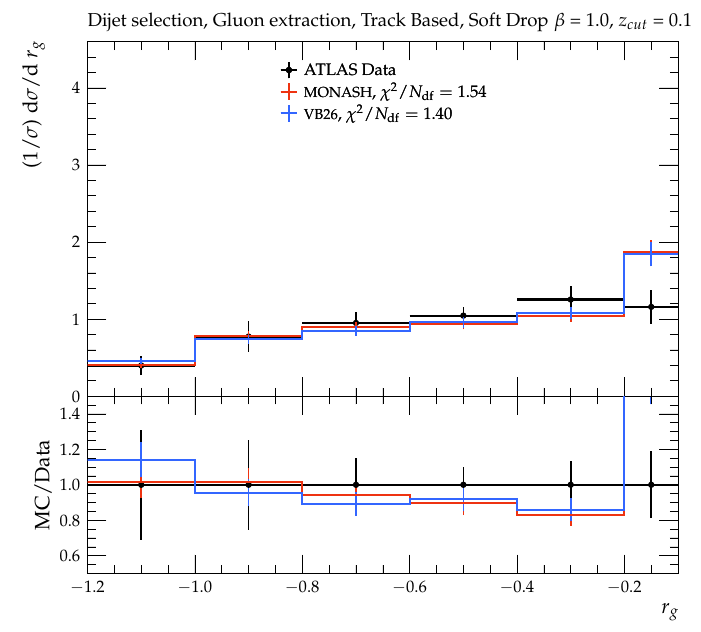}
\caption{Comparison of the experimental data with the predictions of the {\monash} and 
        {\vb} are shown along with the {\CHI} values for the selected observables of the
        \texttt{ATLAS\_2019\_I1772062} analyses.}
\label{fig:results-ATLAS_2019_I1772062}
\end{figure*}

There are several ATLAS studies of jet substructure related quantities using pp collisions at $\surd{s} = 13$ TeV.
One study evaluates jet mass, $z_{g}$, $r_{g}$ for jets groomed with the soft-drop grooming procedure~\cite{ATLAS:2019mgf}.
                The normalized unfolded distributions obtained from data are compared with the predictions of \textsc{VB26} and \textsc{MONASH} as shown
in Figure~\ref{fig:results-ATLAS_2019_I1772062}, together with the corresponding {\CHI} values. For all the observables
VB26 shows better agreement than MONASH.

\begin{figure*}[!h]
\centering
\includegraphics[width=0.24\textwidth, page=1]{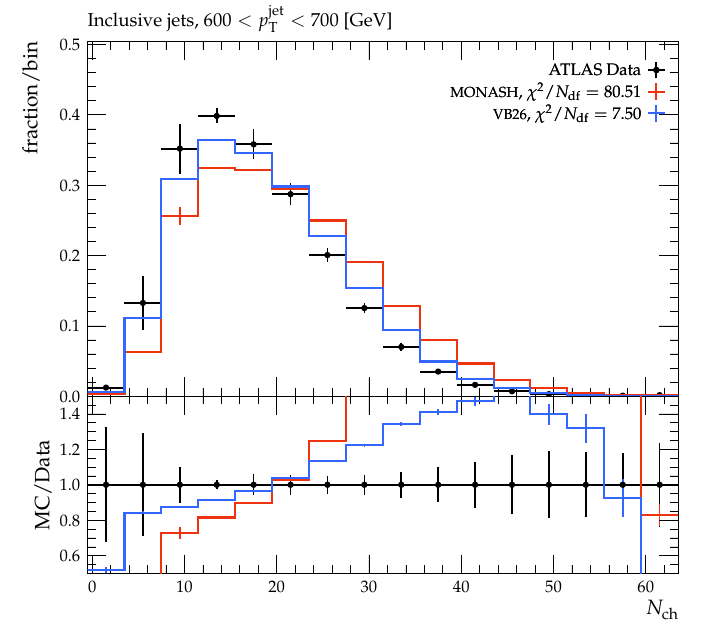}
\includegraphics[width=0.24\textwidth, page=1]{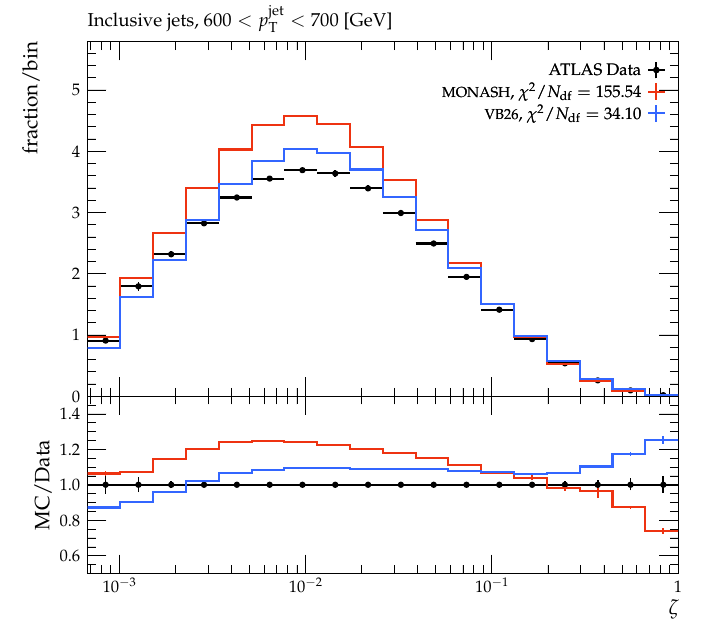}
\includegraphics[width=0.24\textwidth, page=1]{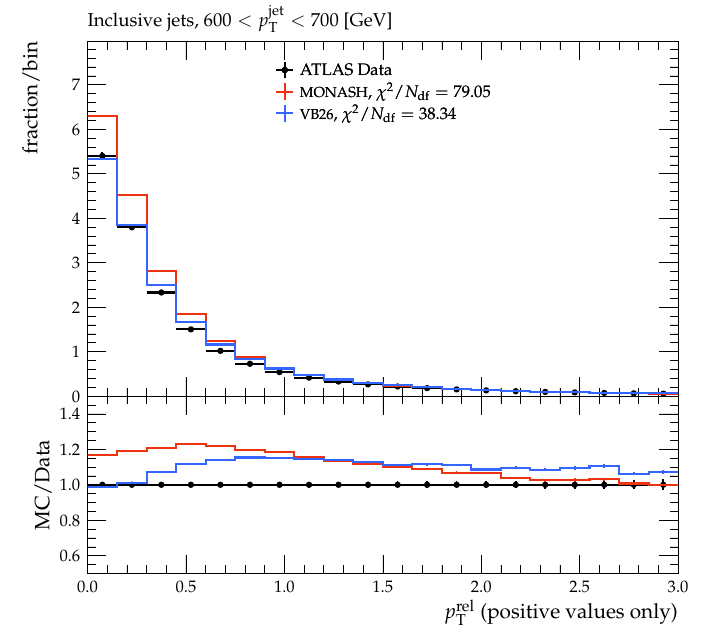}
\includegraphics[width=0.24\textwidth, page=1]{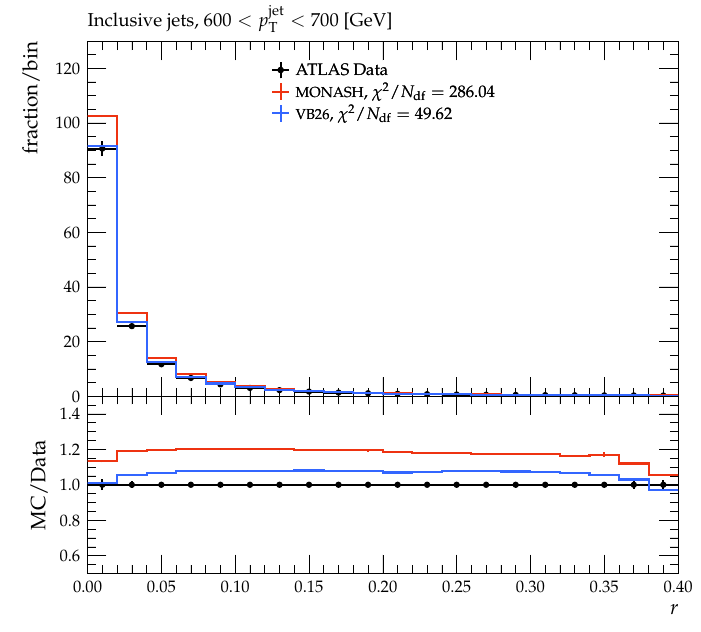}
\includegraphics[width=0.24\textwidth, page=1]{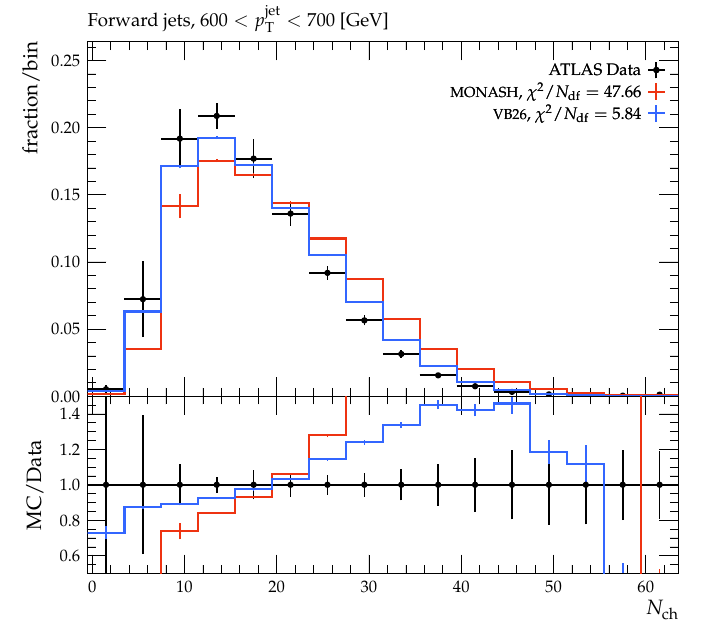}
\includegraphics[width=0.24\textwidth, page=1]{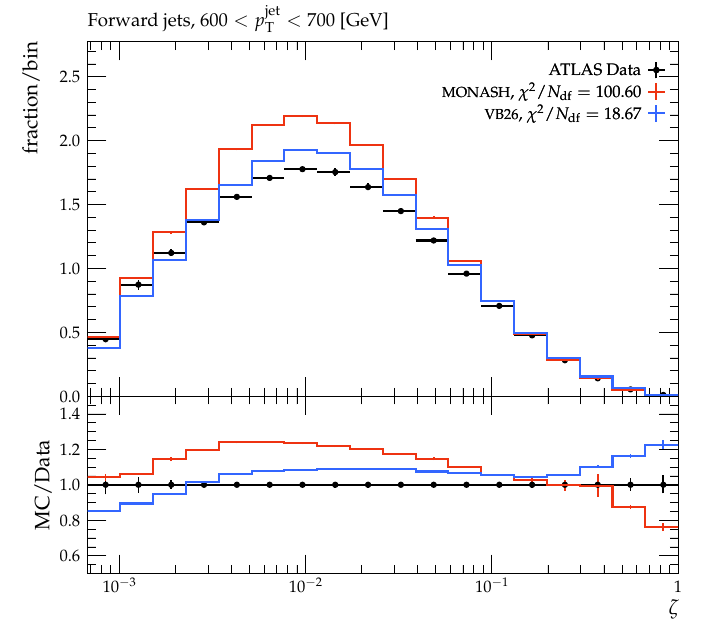}
\includegraphics[width=0.24\textwidth, page=1]{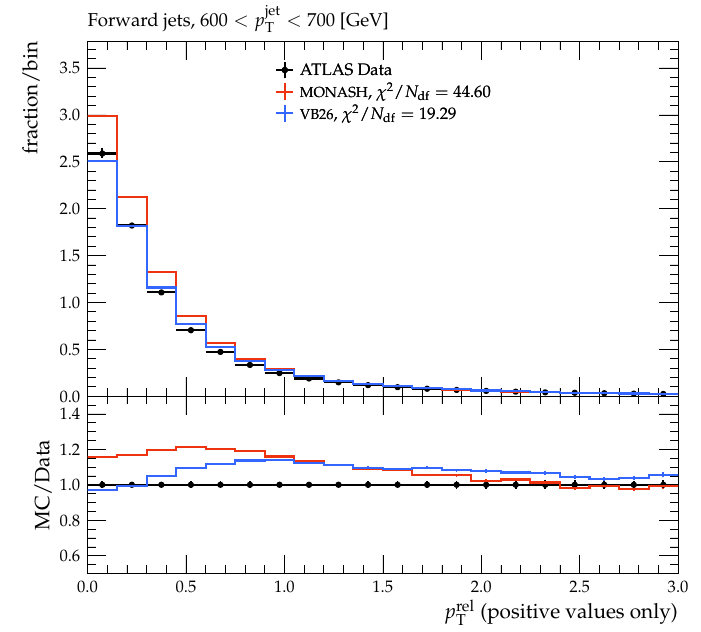}
\includegraphics[width=0.24\textwidth, page=1]{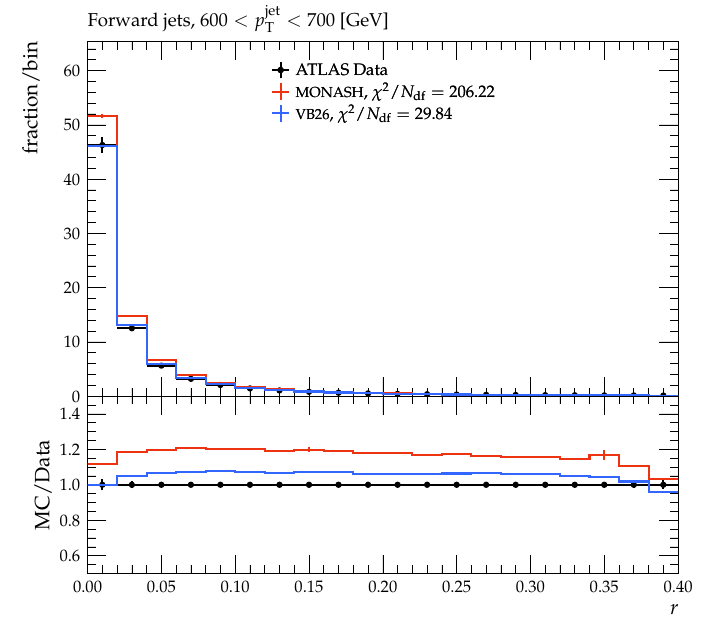}
\includegraphics[width=0.24\textwidth, page=1]{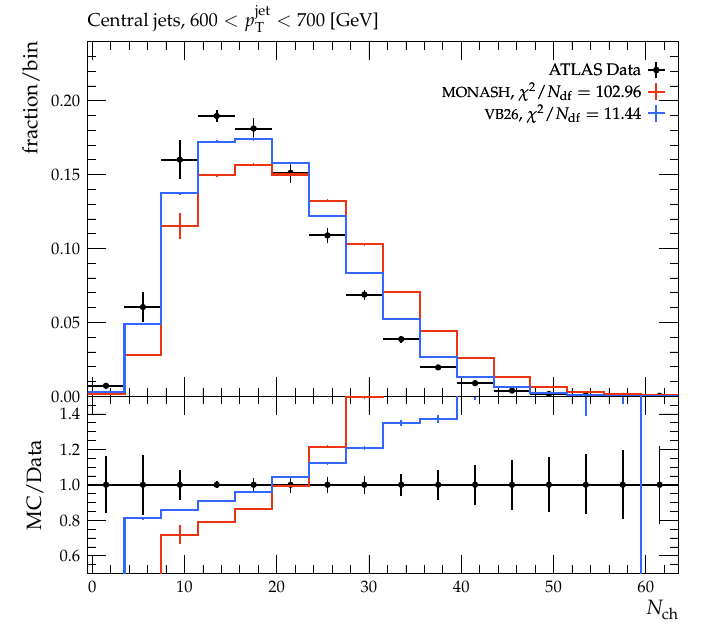}
\includegraphics[width=0.24\textwidth, page=1]{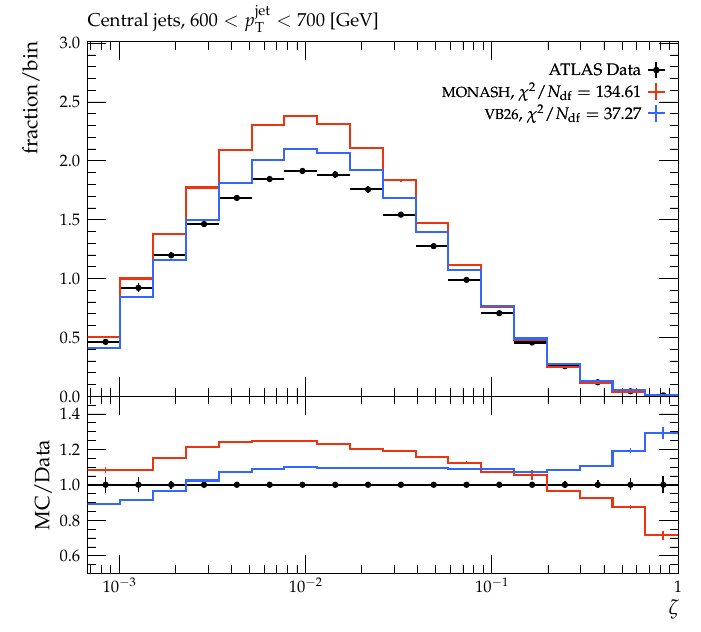}
\includegraphics[width=0.24\textwidth, page=1]{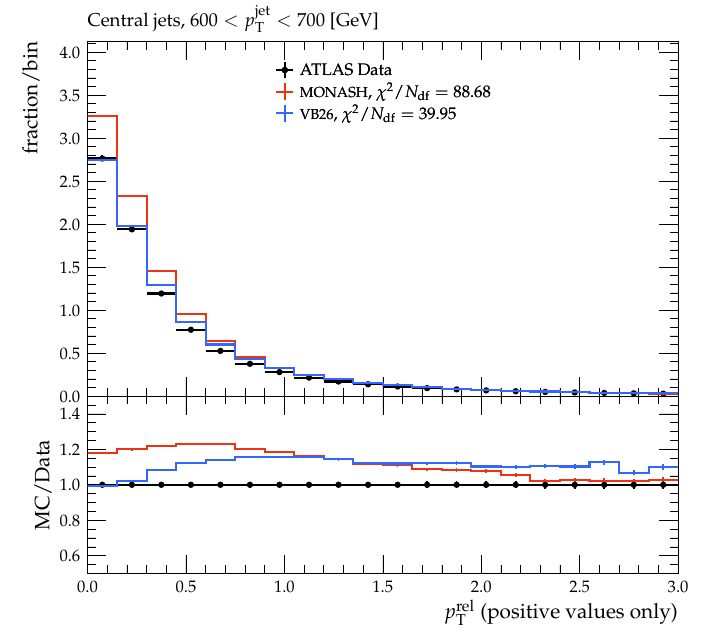}
\includegraphics[width=0.24\textwidth, page=1]{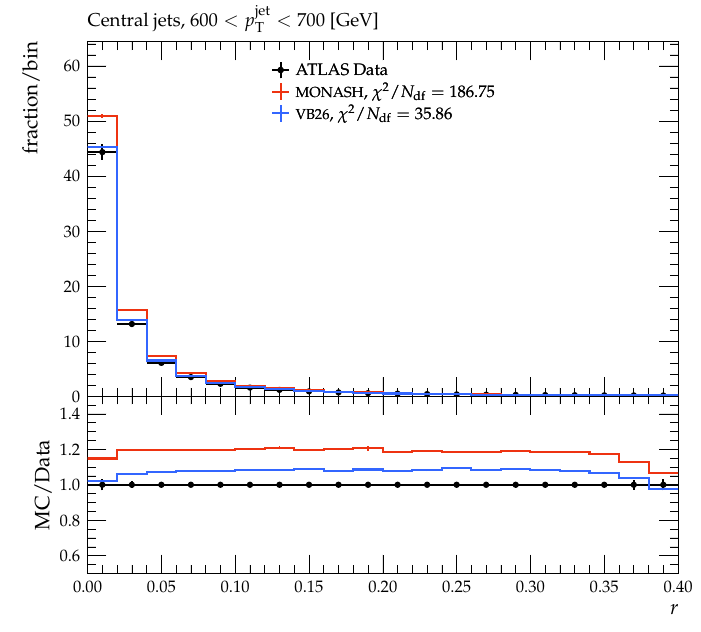}
\caption{Comparison of the experimental data with the predictions of the {\monash} and
        {\vb} are shown along with the {\CHI} values for the selected observables of the
        \texttt{ATLAS\_2019\_I1740909} analyses.}
\label{fig:results-ATLAS_2019_I1740909}
\end{figure*}

ATLAS studied a number variables related to fragmentation -- the fragmentation function ($D_{p}^{h}(z, E)$),
transverse momentum fraction ($\xi$), charged-particle multiplicity ($n_{ch}$), summed fragmentation function
($F(\xi,p_{T}^{jet})$), transverse momentum ($p_{T}^{rel}$), and radial profile ($\rho_{ch}(r, p_{T}^{jet})$)
        of jets using $pp$ collisions at 13 TeV ~\cite{ATLAS:2019rqw} (\texttt{ATLAS\_2019\_I1740909}).
        The observables are constructed using charged-particle tracks with $p_{T} > 500$ MeV and $|\eta| < 2.5$. The
                normalized, unfolded distributions are compared with the predictions of \textsc{MONASH} and \textsc{VB26}, as shown in
        Figure~\ref{fig:results-ATLAS_2019_I1740909}, together with the corresponding {\CHI} values. For all the distributions
        \textsc{VB26} describes the data better than MONASH though there is room for improvement for $n_{ch}$.

\begin{figure*}[!h]
\centering
\includegraphics[width=0.24\textwidth, page=1]{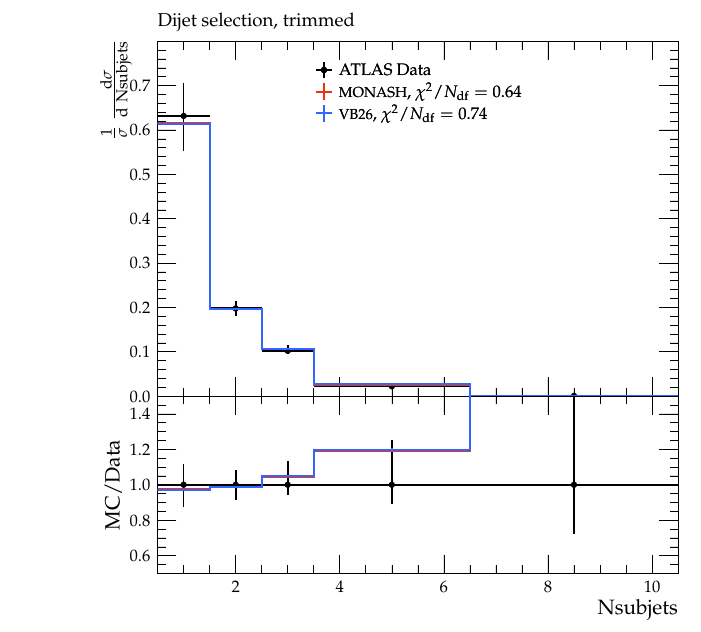}
\includegraphics[width=0.24\textwidth, page=1]{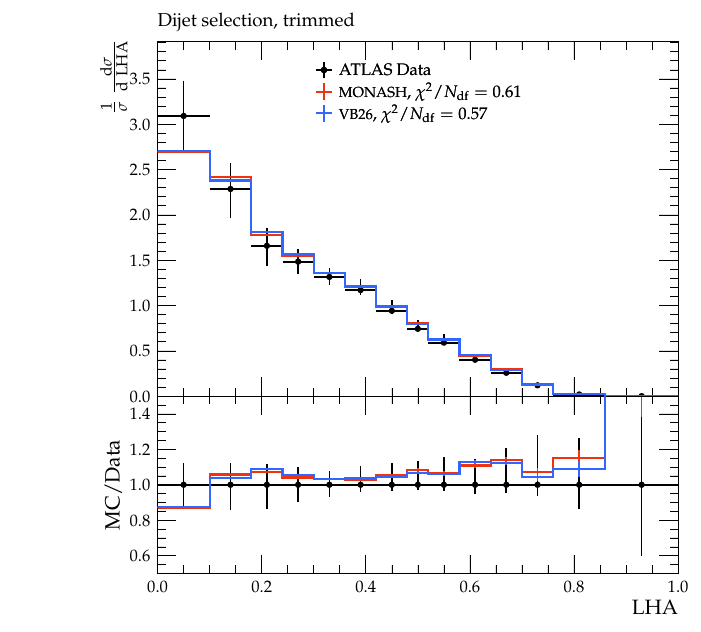}
\includegraphics[width=0.24\textwidth, page=1]{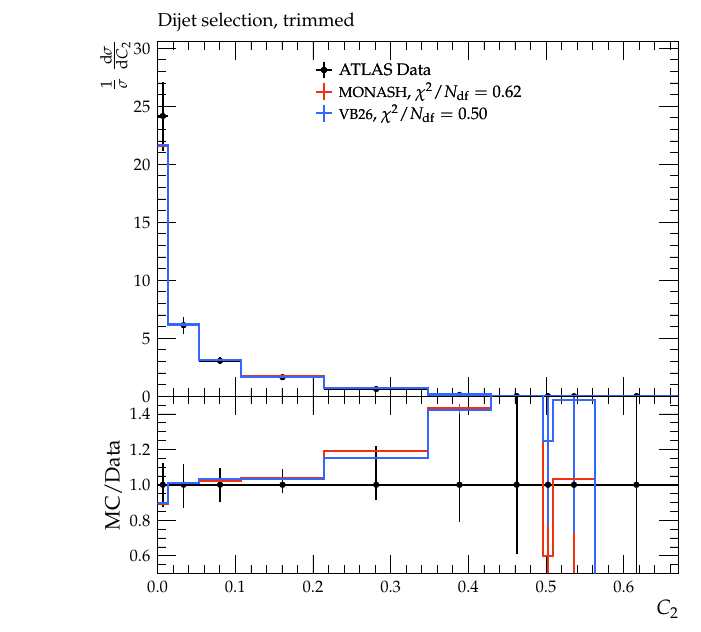}
\includegraphics[width=0.24\textwidth, page=1]{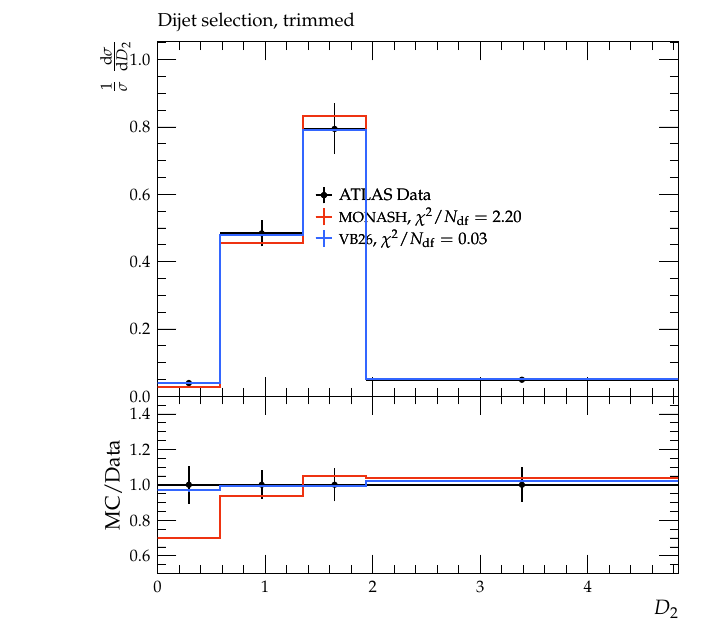}
\includegraphics[width=0.24\textwidth, page=1]{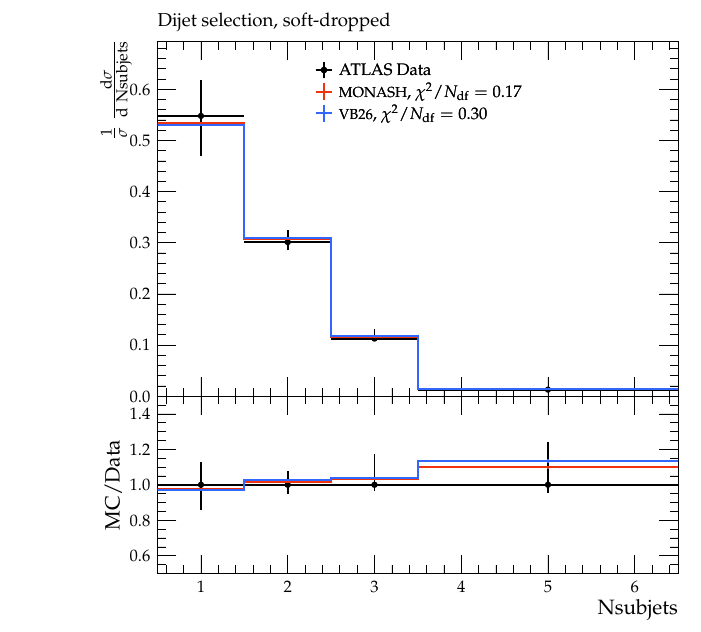}
\includegraphics[width=0.24\textwidth, page=1]{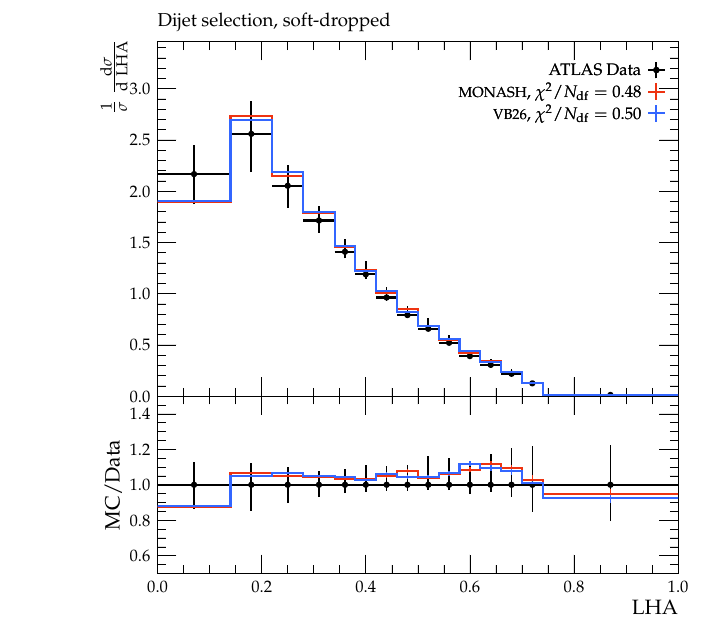}
\includegraphics[width=0.24\textwidth, page=1]{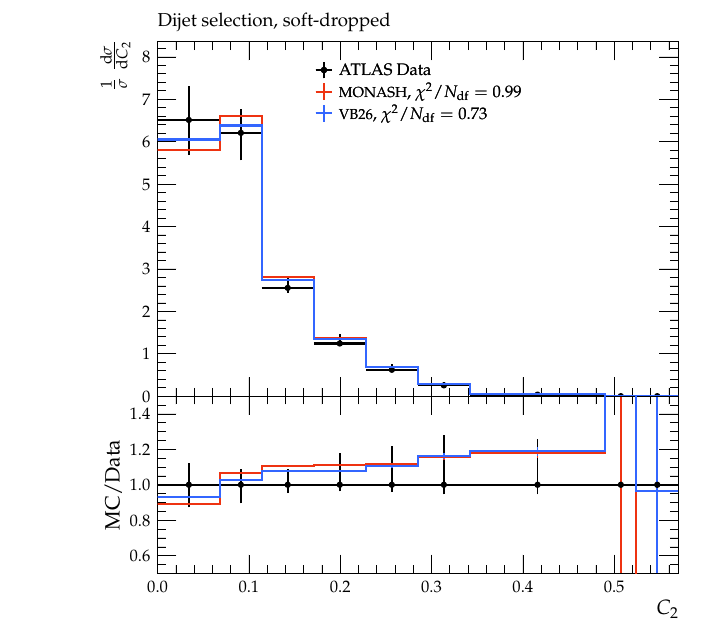}
\includegraphics[width=0.24\textwidth, page=1]{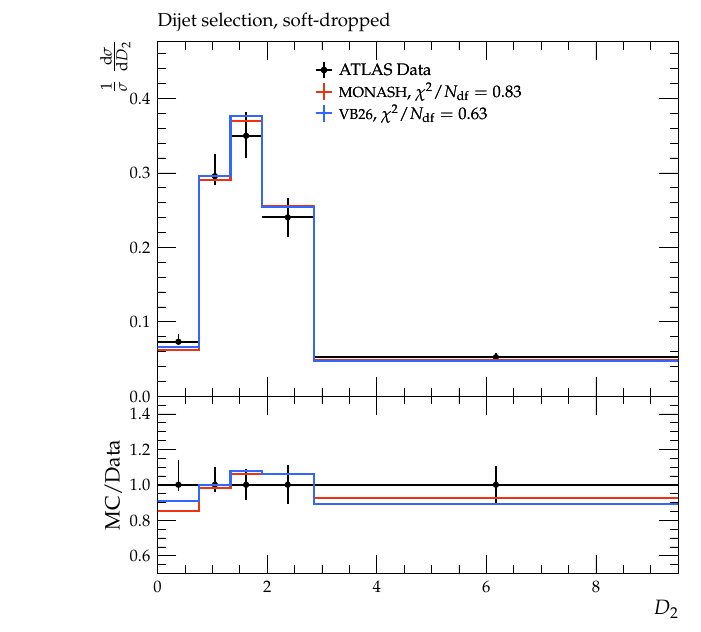}
\caption{Comparison of the experimental data with the predictions of the {\monash} and 
        {\vb} are shown along with the {\CHI} values for the selected observables of the
        \texttt{ATLAS\_2019\_I1724098} analyses.}
\label{fig:results-ATLAS_2019_I1724098}
\end{figure*}

Jet substructure using the soft-drop condition through the measurement of the number of subjets,
generalized angularities ($\lambda_{\beta^{LHA}}^{\kappa}$), energy correlators, and ratios of
$N$-subjettiness~\cite{ATLAS:2019kwg} (\texttt{ATLAS\_2019\_I1724098}) are studied by ATLAS. The normalized observables are compared with the
predictions of the VB26 and MONASH tunes in Figure \ref{fig:results-ATLAS_2019_I1724098}. The improvement is marginal
and for some observables the agreement with MONASH is better.



\begin{figure*}[!h]
\centering
\includegraphics[width=0.24\textwidth, page=1]{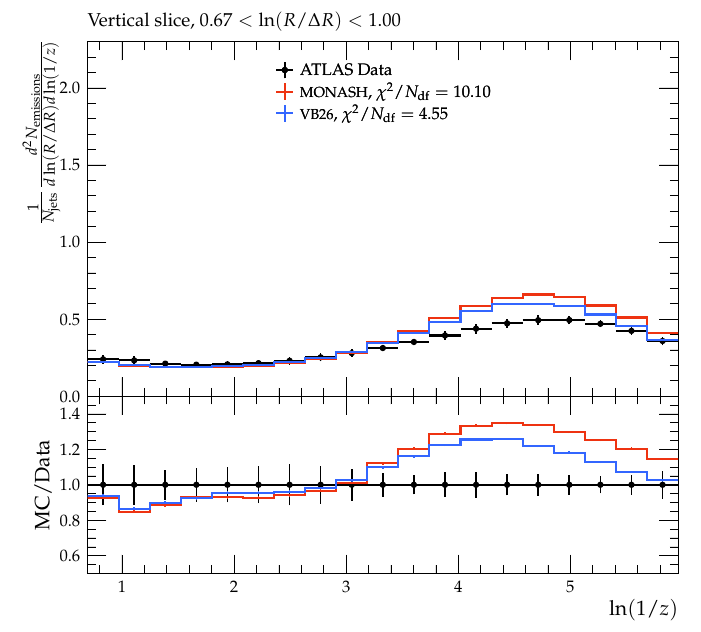}
\includegraphics[width=0.24\textwidth, page=1]{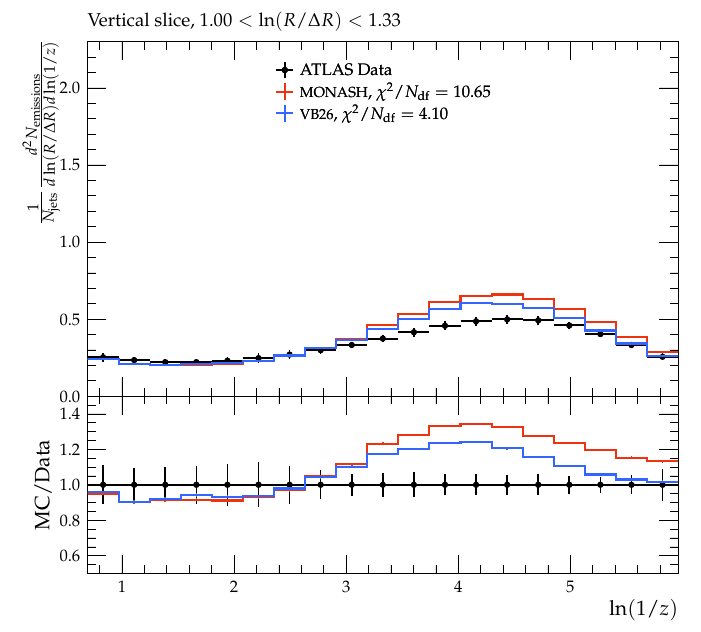}
\includegraphics[width=0.24\textwidth, page=1]{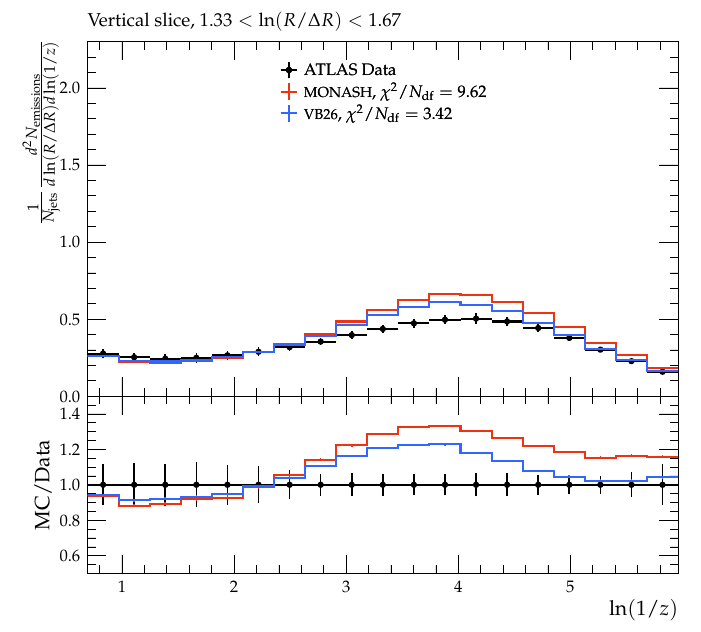}
\includegraphics[width=0.24\textwidth, page=1]{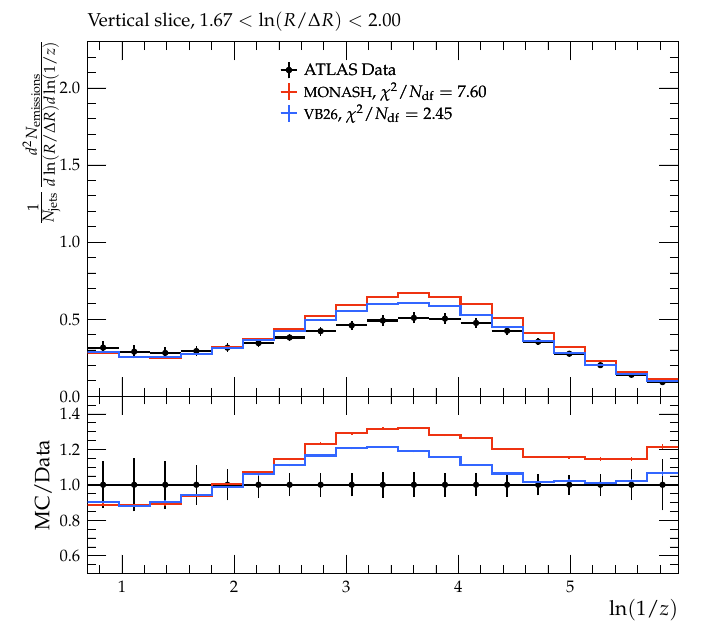}
\includegraphics[width=0.24\textwidth, page=1]{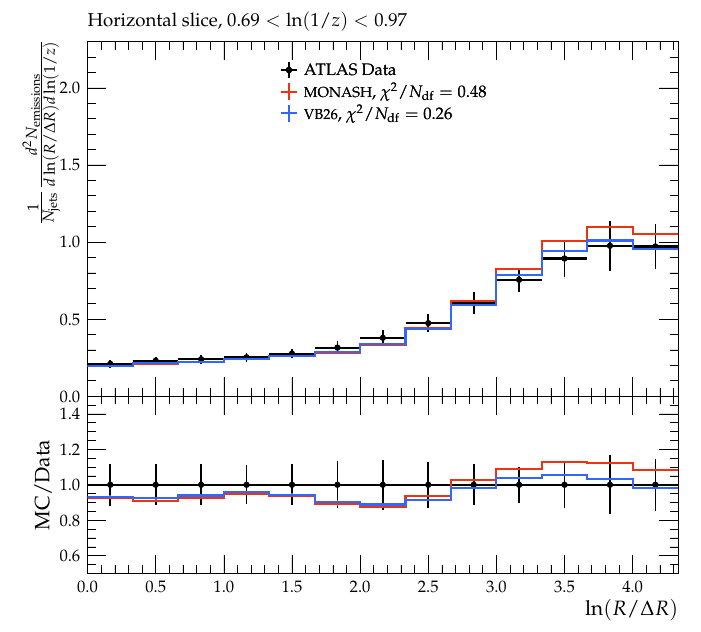}
\includegraphics[width=0.24\textwidth, page=1]{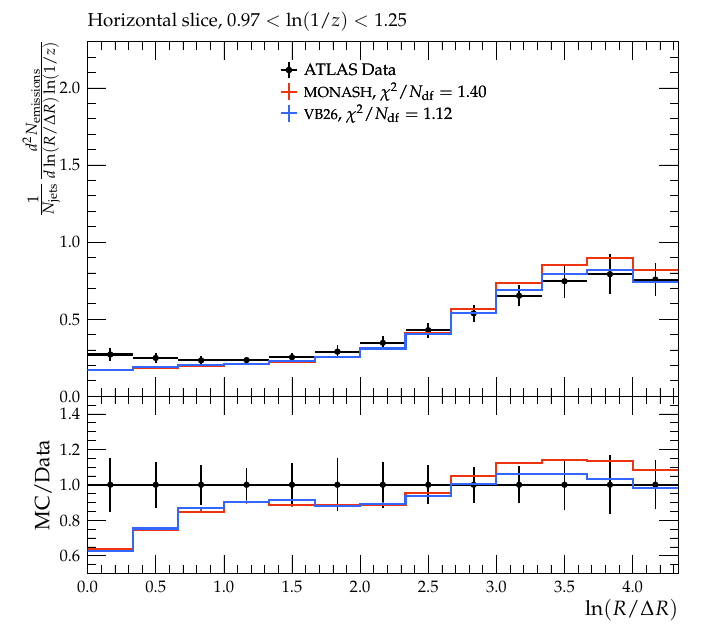}
\includegraphics[width=0.24\textwidth, page=1]{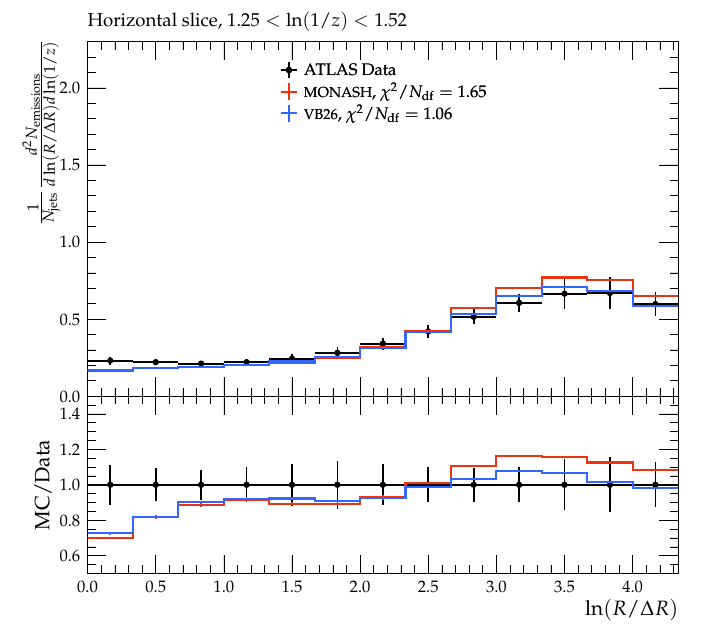}
\includegraphics[width=0.24\textwidth, page=1]{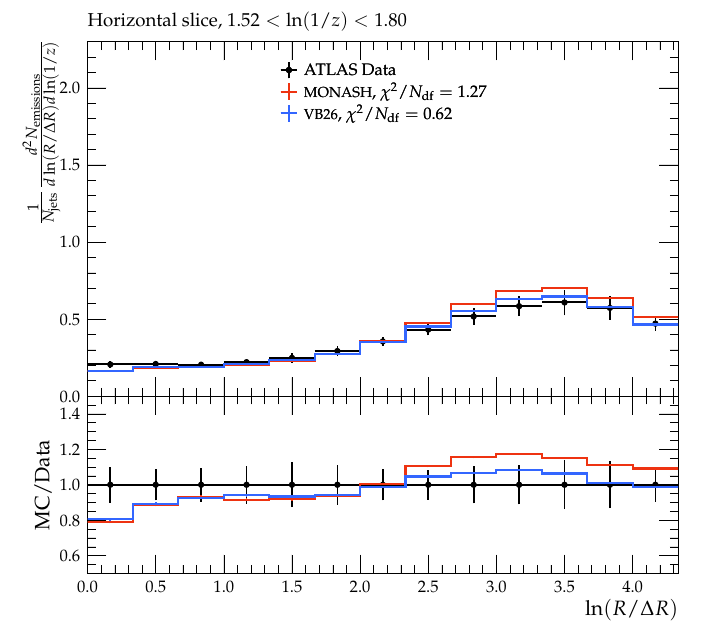}
\caption{Comparison of the experimental data with the predictions of the {\monash} and 
	{\vb} are shown along with the {\CHI} values for the selected observables of the 
	\texttt{ATLAS\_2020\_I1790256} analyses.}
\label{fig:results-ATLAS_2020_I1790256}
\end{figure*}

Another ATLAS study evaluates the Lund plane observables $ln(\frac{1}{z})$ and $\frac{ln(R)}{\Delta{R}}$ 
~\cite{ATLAS:2020bbn} \texttt{ATLAS\_2020\_I1790256}. The observables are constructed using tracks with $p_{T}$ $>$ 500 
MeV associated with the primary vertex with the largest sum of track $p_{T}^{2}$ in the event. Again, {\vb} shows better 
agreement and improves the shapes of the distributions all the distributions as seen in 
Figure \ref{fig:results-ATLAS_2020_I1790256}. 

\begin{figure*}[!h]
\centering
\includegraphics[width=0.33\textwidth, page=1]{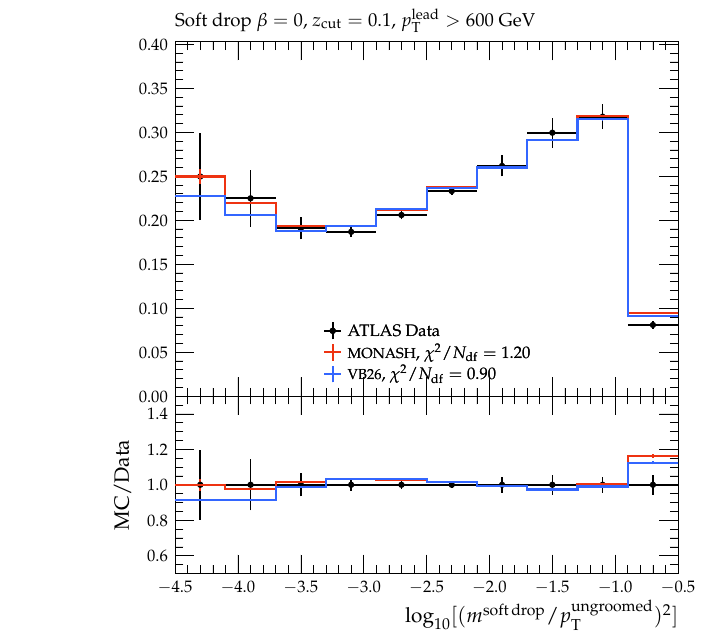}
\includegraphics[width=0.33\textwidth, page=1]{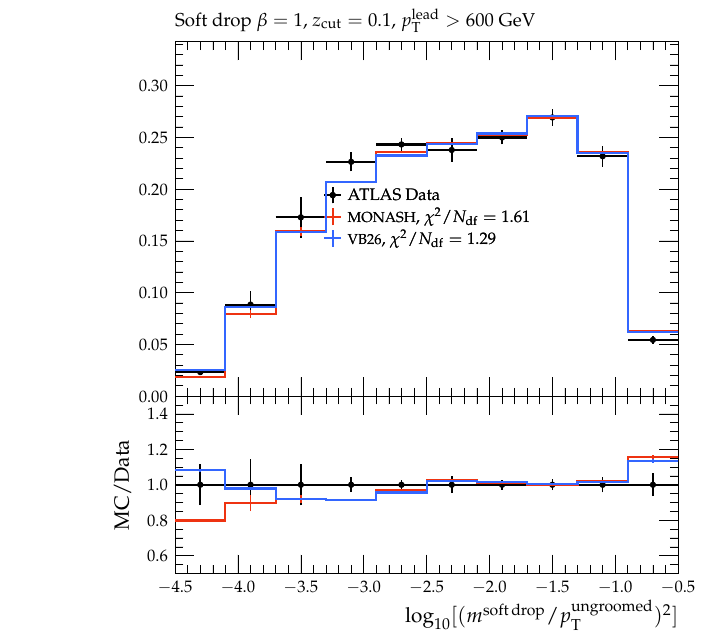}
\includegraphics[width=0.33\textwidth, page=1]{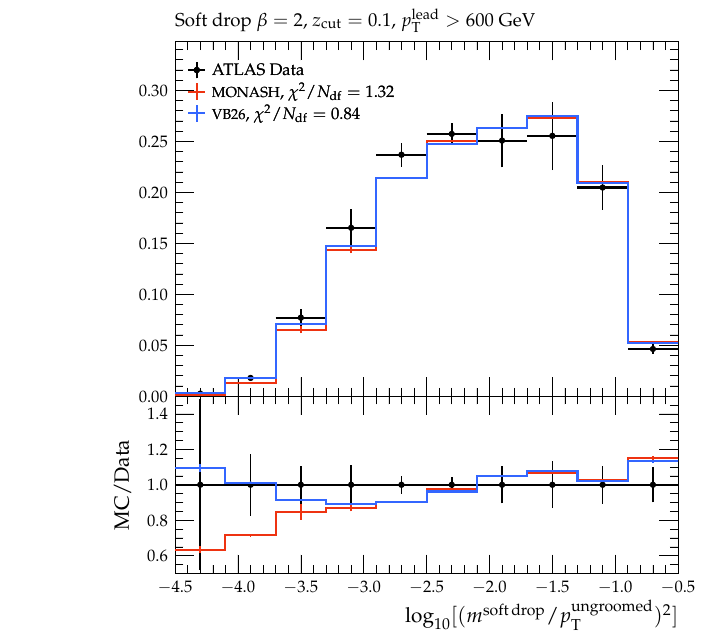}
\includegraphics[width=0.33\textwidth, page=1]{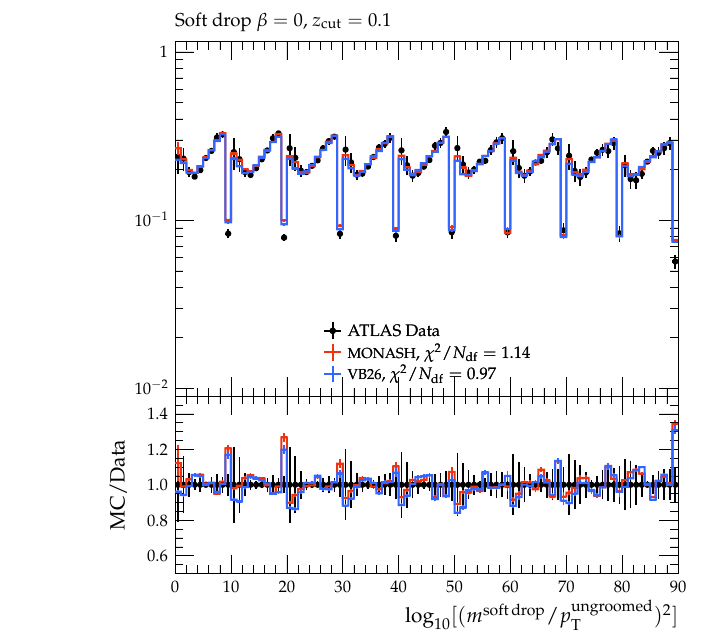}
\includegraphics[width=0.33\textwidth, page=1]{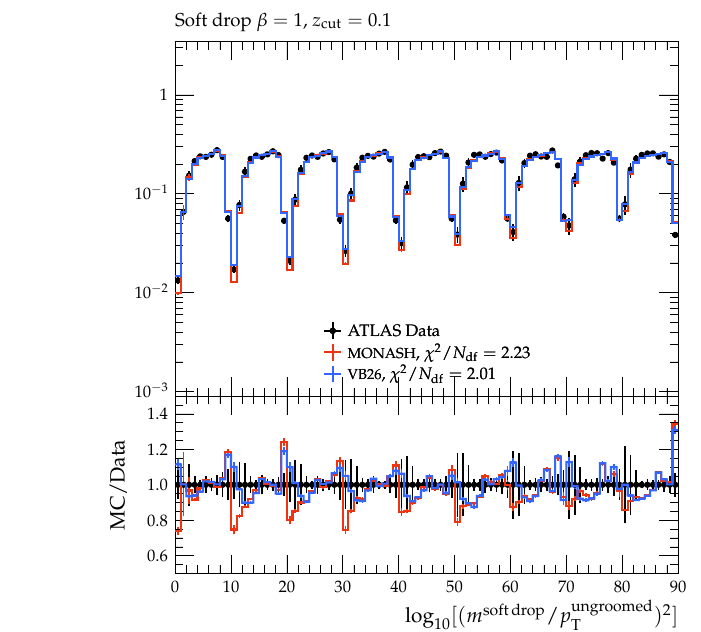}
\includegraphics[width=0.33\textwidth, page=1]{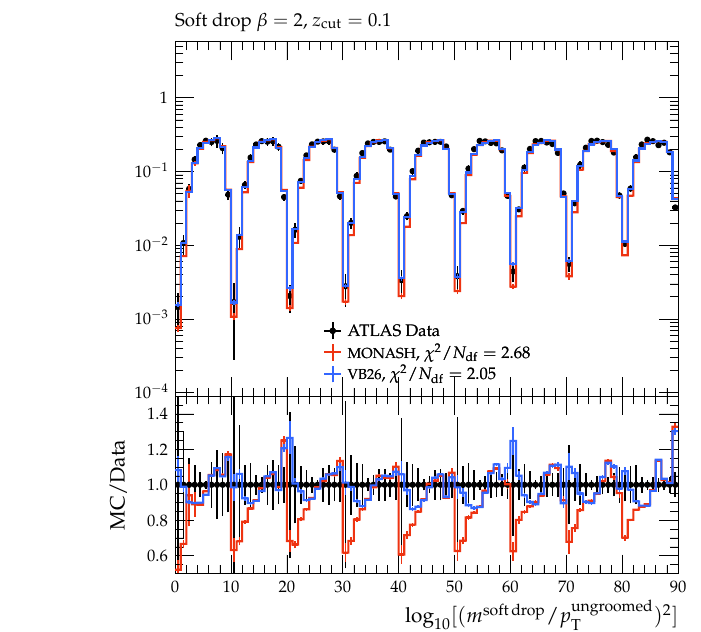}
\caption{Comparison of the experimental data with the predictions of the {\monash} and
        {\vb} are shown along with the {\CHI} values for the selected observables of the
        \texttt{ATLAS\_2017\_I1637587} analyses.}
\label{fig:results-ATLAS_2017_I1637587}
\end{figure*}

ATLAS also studied the normalized differential cross-section as a function of $log_{10}\rho^{2}$, where $\rho$ is the 
ratio of the soft-drop mass to the ungroomed jet transverse momentum in the dijet event~\cite{ATLAS:2017zda}. Again, for all the distributions 
VB26 describes the data better, as shown in Figure~\ref{fig:results-ATLAS_2017_I1637587}.

\begin{figure*}[!h]
\centering
\includegraphics[width=0.24\textwidth, page=1]{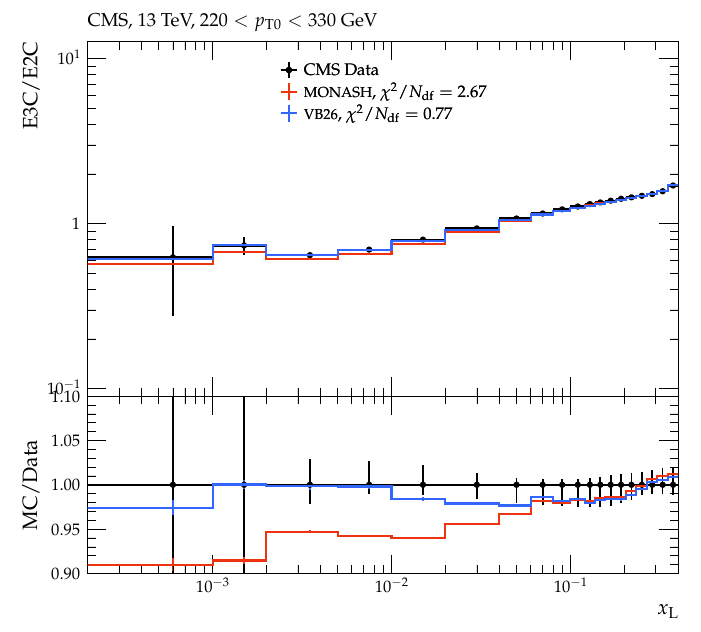}
\includegraphics[width=0.24\textwidth, page=1]{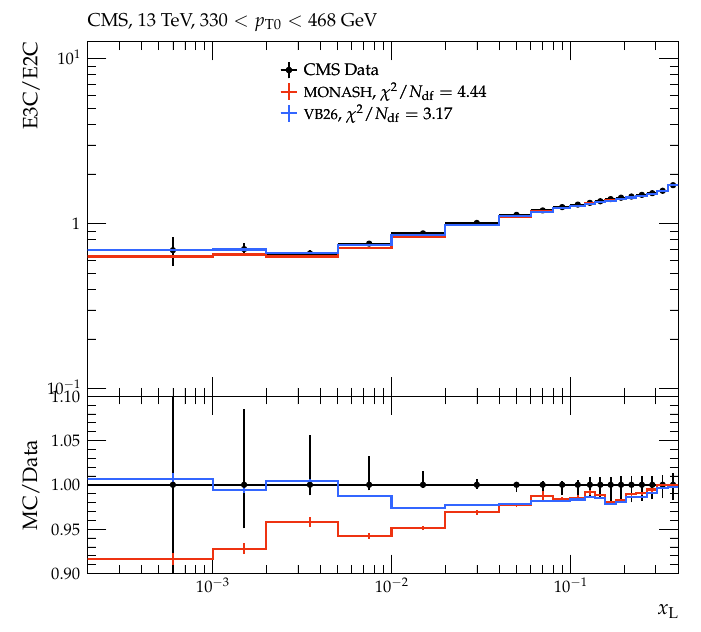}
\includegraphics[width=0.24\textwidth, page=1]{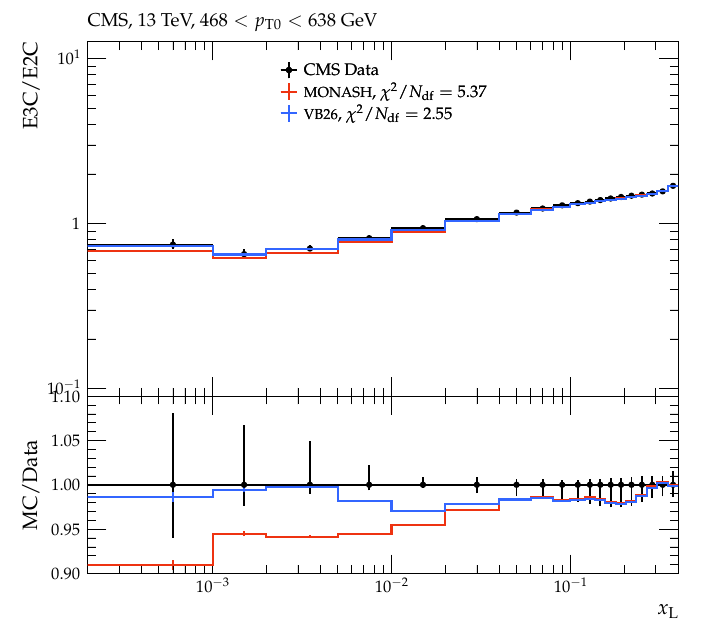}
\includegraphics[width=0.24\textwidth, page=1]{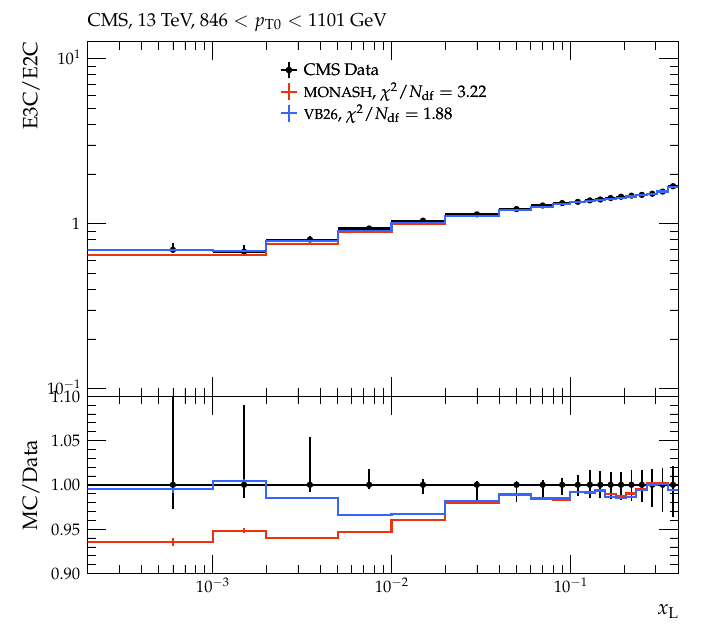}
\caption{Comparison of the experimental data with the predictions of the {\monash} and
        {\vb} are shown along with the {\CHI} values for the selected observables of the
        \texttt{CMS\_2024\_I2760466} analyses.}
\label{fig:results-CMS_2024_I2760466}
\end{figure*}

\begin{figure*}[!h]
\centering
\includegraphics[width=0.24\textwidth, page=1]{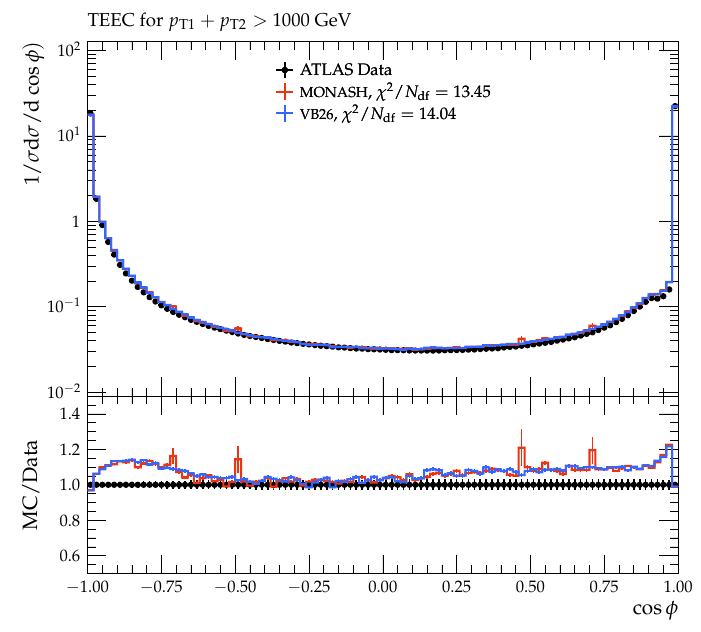}
\includegraphics[width=0.24\textwidth, page=1]{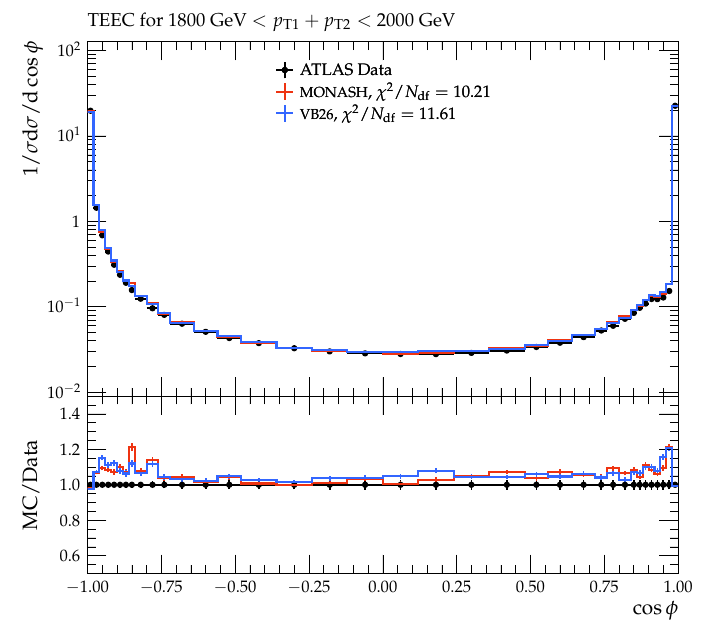}
\includegraphics[width=0.24\textwidth, page=1]{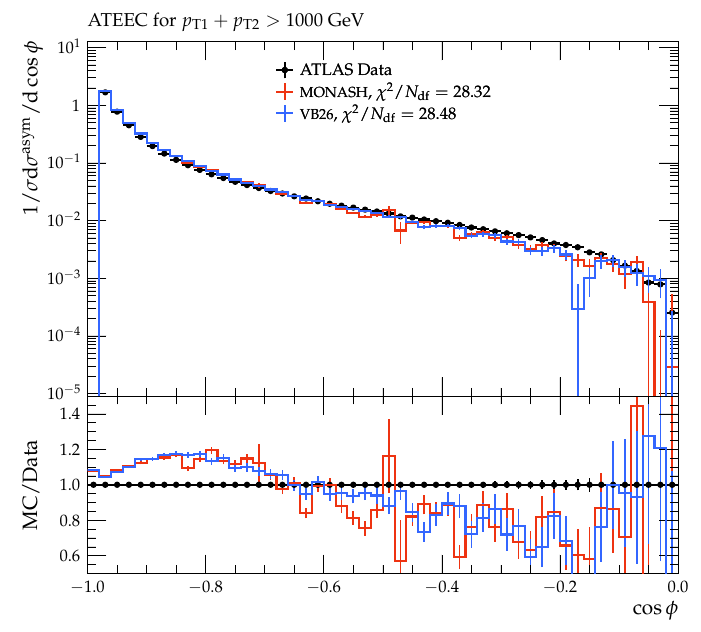}
\includegraphics[width=0.24\textwidth, page=1]{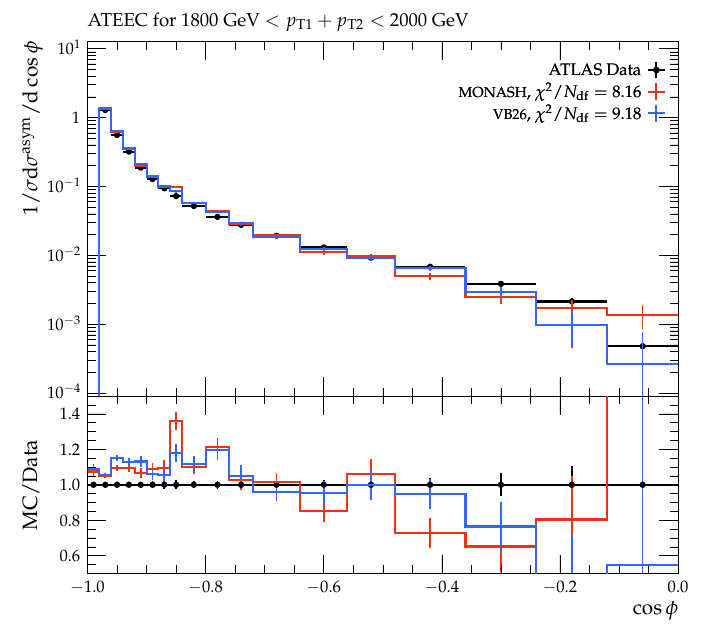}
\caption{Comparison of the experimental data with the predictions of the {\monash} and
        {\vb} are shown along with the {\CHI} values for the selected observables of the
        \texttt{ATLAS\_2023\_I2625697} analyses.}
\label{fig:results-ATLAS_2023_I2625697}
\end{figure*}

CMS studied the 2-point (E2C) and 3-point (3EC) energy-energy correlators inside jets and the ratio of them~\cite{CMS:2024mlf}. For all the distributions {\vb} describes the data better, as shown in  Figure~\ref{fig:results-CMS_2024_I2760466}. ATLAS also performed the transverse energy-energy correlators measurement inside jets in multijet events~\cite{ATLAS:2023tgo}. A similar trend is observed in Figure~\ref{fig:results-ATLAS_2023_I2625697}.

\begin{figure*}[!h]
\centering
\includegraphics[width=0.24\textwidth, page=1]{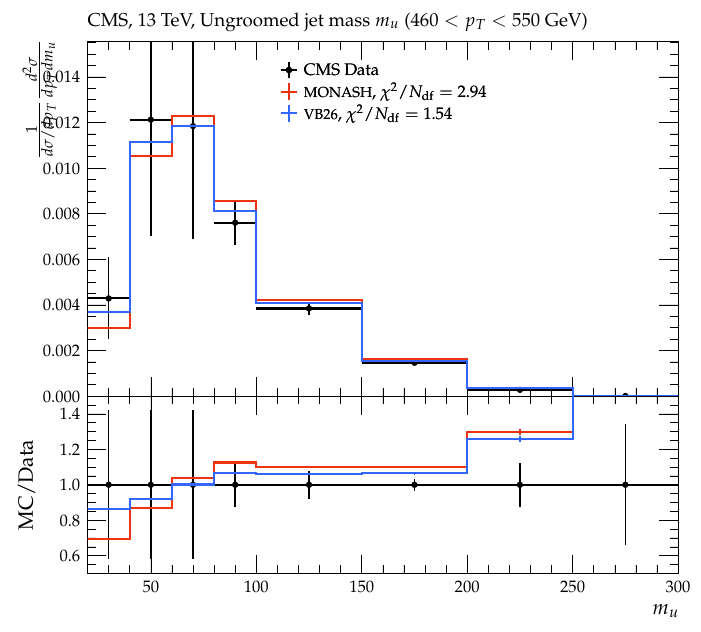}
\includegraphics[width=0.24\textwidth, page=1]{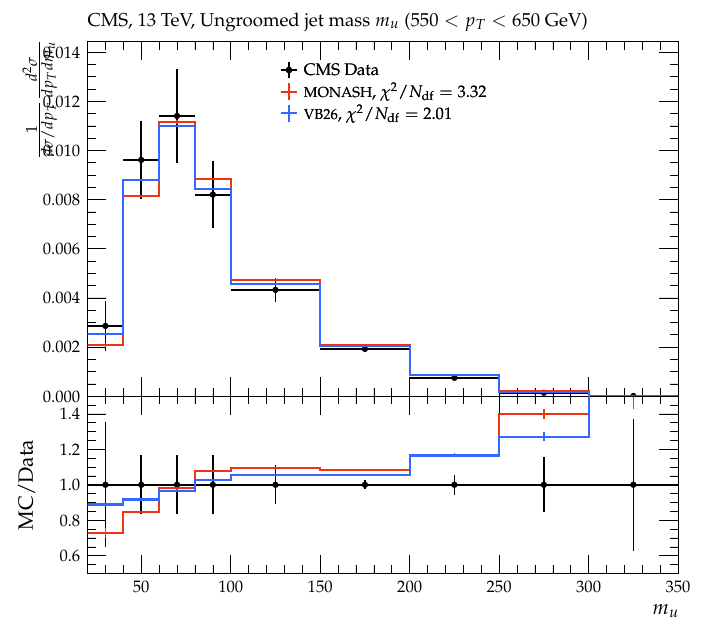}
\includegraphics[width=0.24\textwidth, page=1]{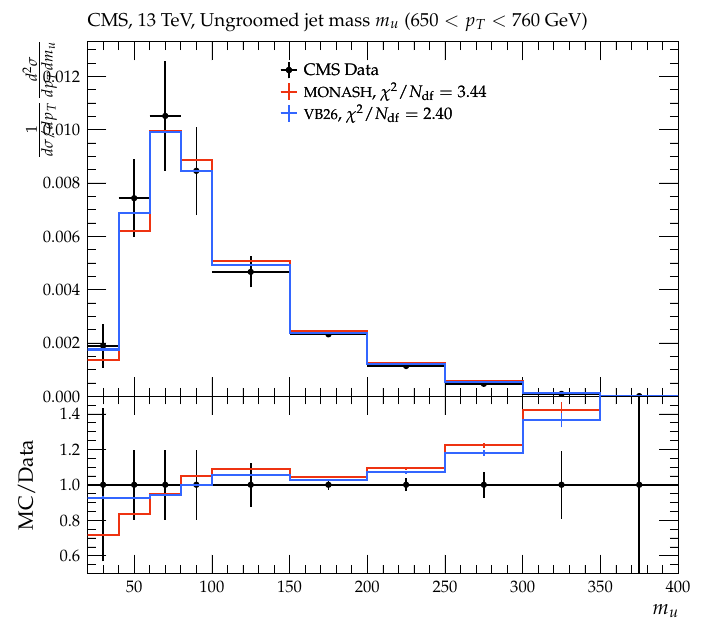}
\includegraphics[width=0.24\textwidth, page=1]{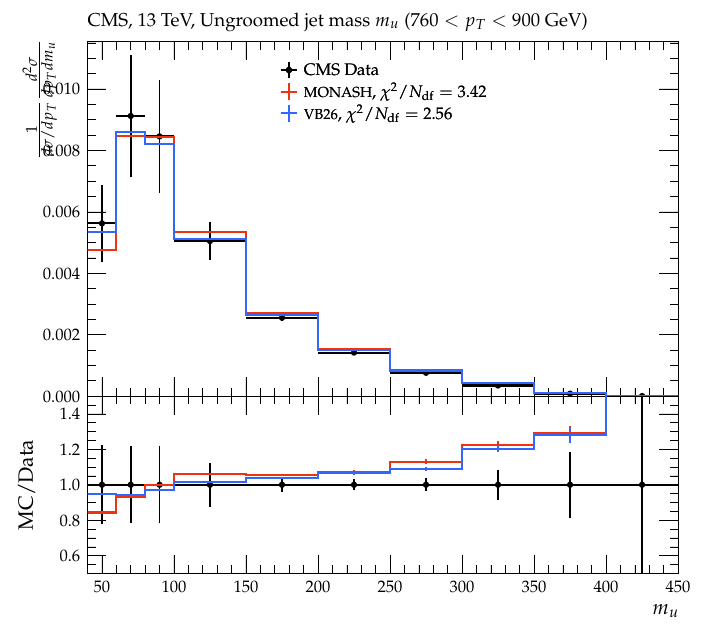}
\includegraphics[width=0.24\textwidth, page=1]{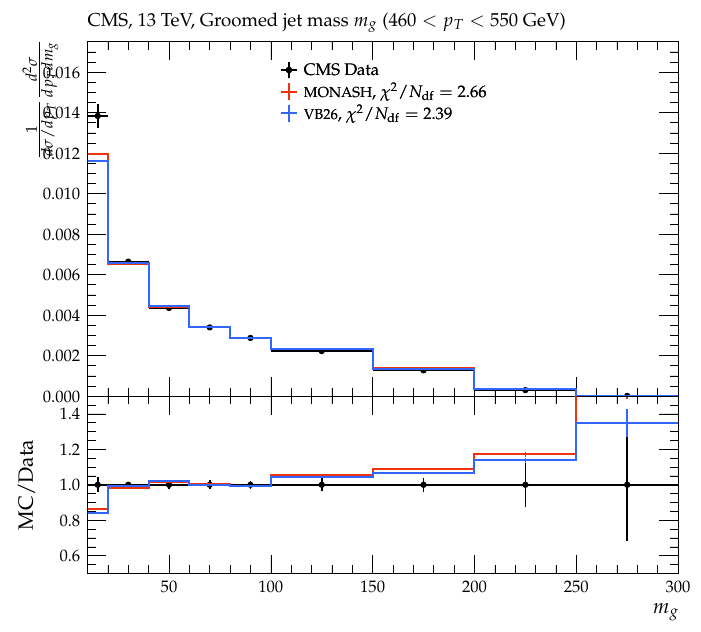}
\includegraphics[width=0.24\textwidth, page=1]{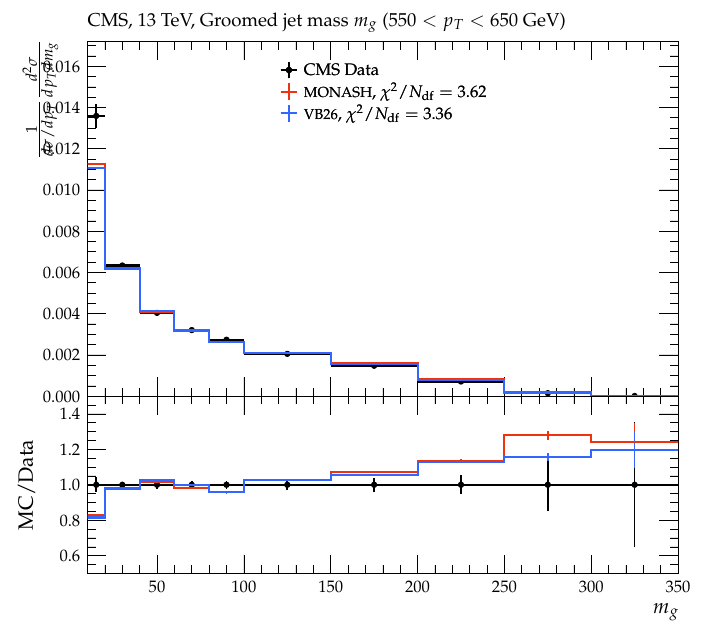}
\includegraphics[width=0.24\textwidth, page=1]{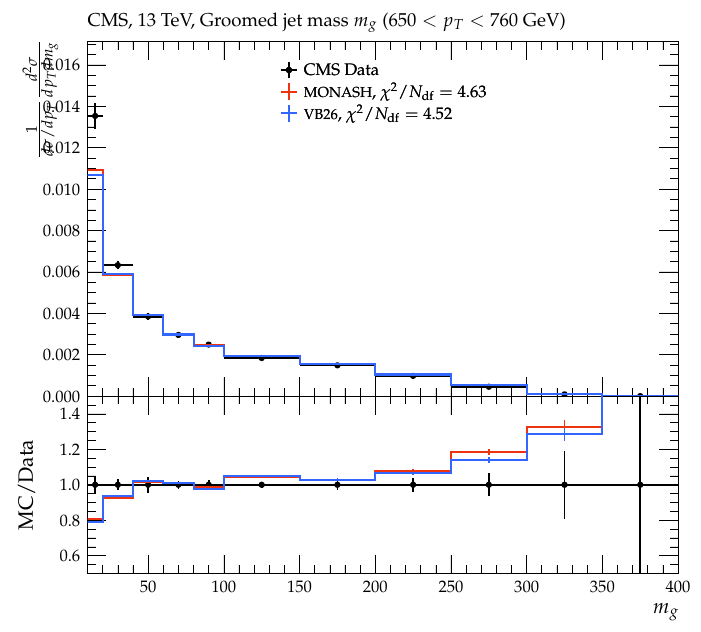}
\includegraphics[width=0.24\textwidth, page=1]{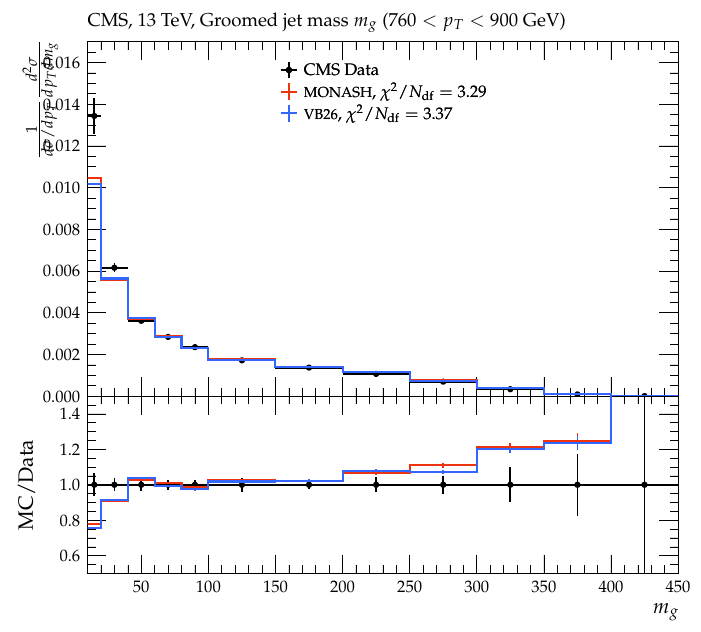}
\caption{Comparison of the experimental data with the predictions of the {\monash} and
        {\vb} are shown along with the {\CHI} values for the selected observables of the
        \texttt{CMS\_2018\_I1682495} analyses.}
\label{fig:results-CMS_2018_I1682495}
\end{figure*}

\begin{figure*}[!h]
\centering
\includegraphics[width=0.24\textwidth, page=1]{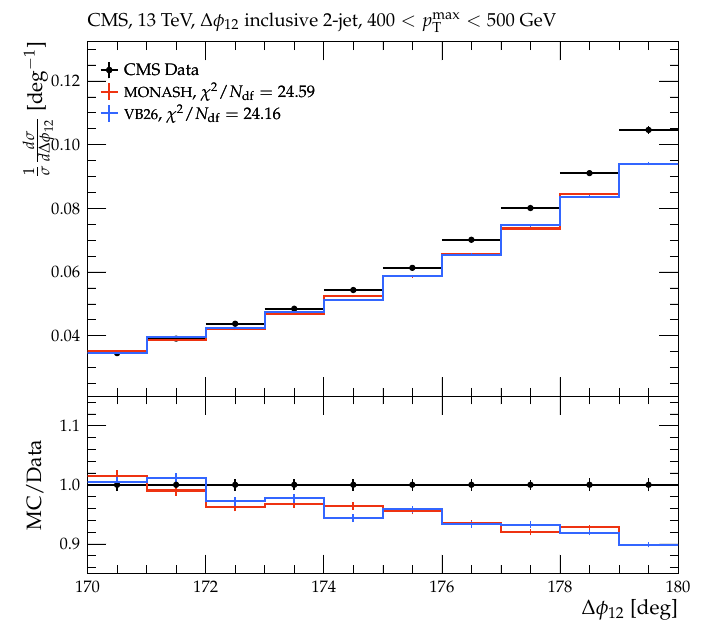}
\includegraphics[width=0.24\textwidth, page=1]{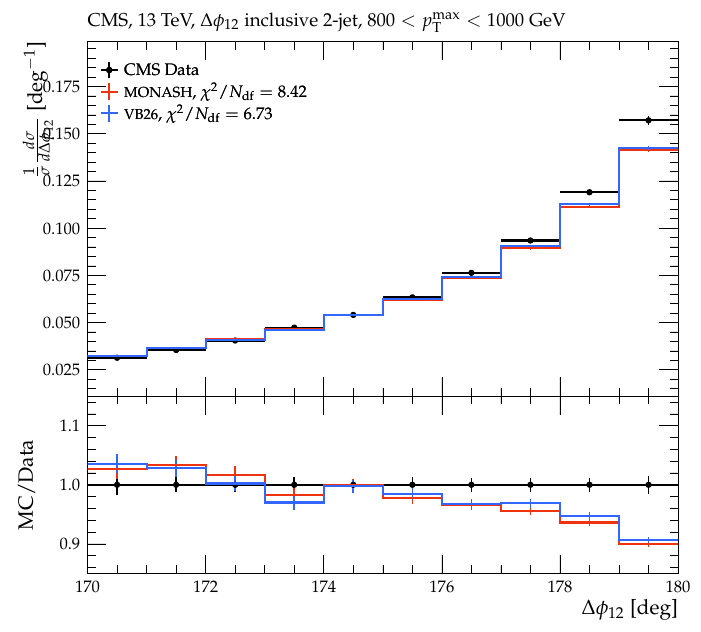}
\includegraphics[width=0.24\textwidth, page=1]{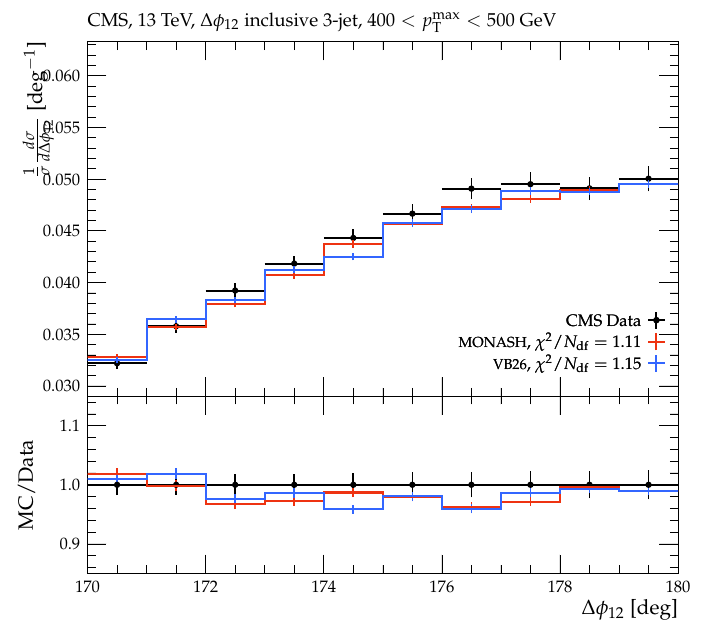}
\includegraphics[width=0.24\textwidth, page=1]{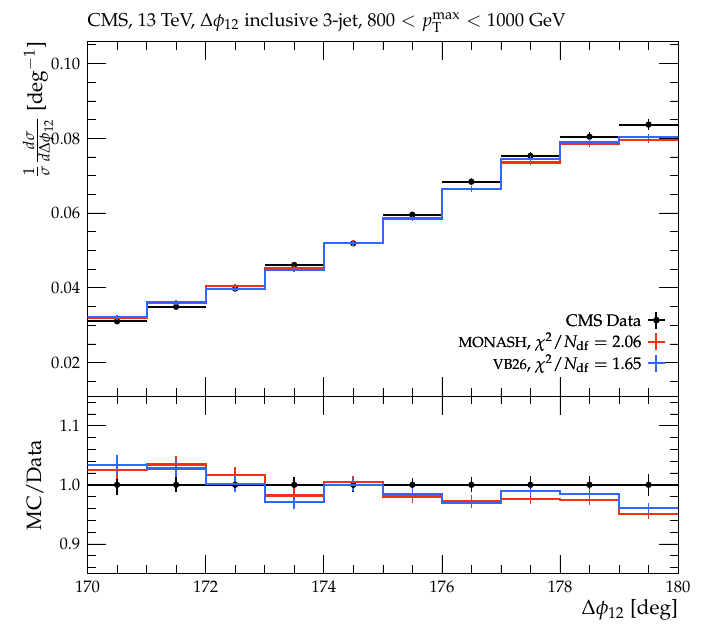}
\caption{Comparison of the experimental data with the predictions of the {\monash} and
        {\vb} are shown along with the {\CHI} values for the selected observables of the
        \texttt{CMS\_2019\_I1719955} analyses.}
\label{fig:results-CMS_2019_I1719955}
\end{figure*}

\begin{figure*}[!h]
\centering
\includegraphics[width=0.24\textwidth, page=1]{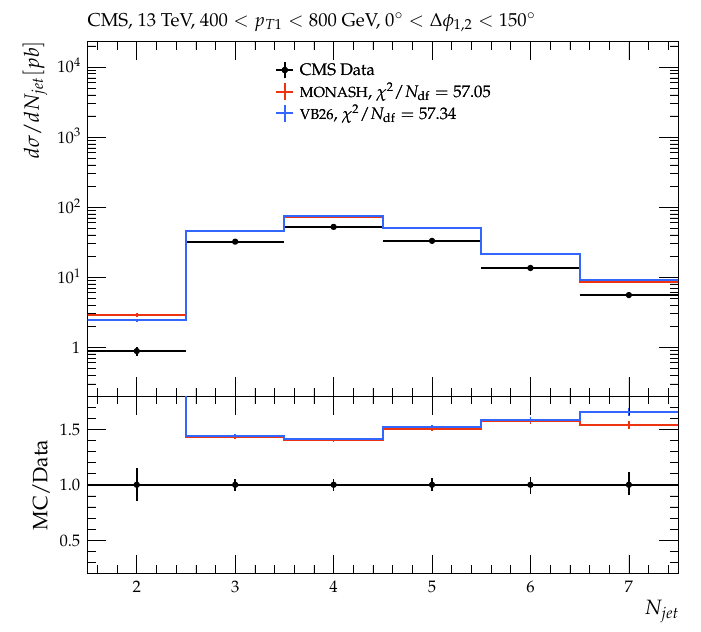}
\includegraphics[width=0.24\textwidth, page=1]{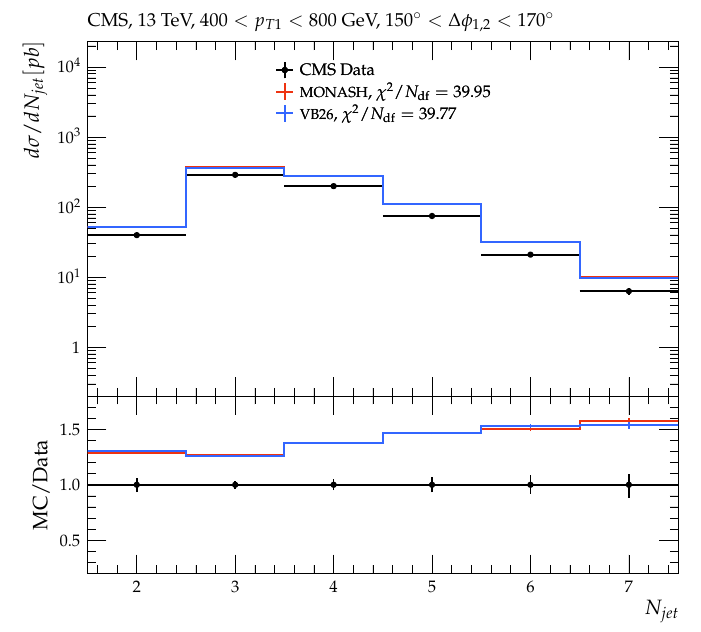}
\includegraphics[width=0.24\textwidth, page=1]{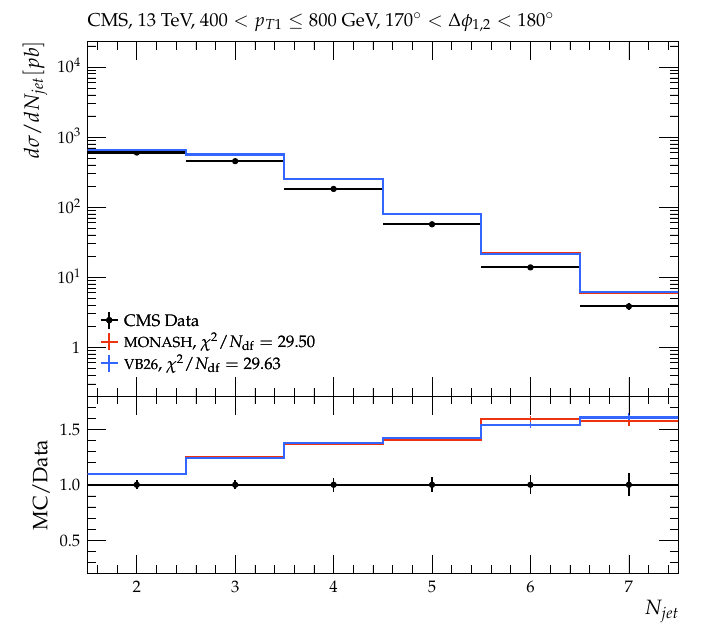}
\includegraphics[width=0.24\textwidth, page=1]{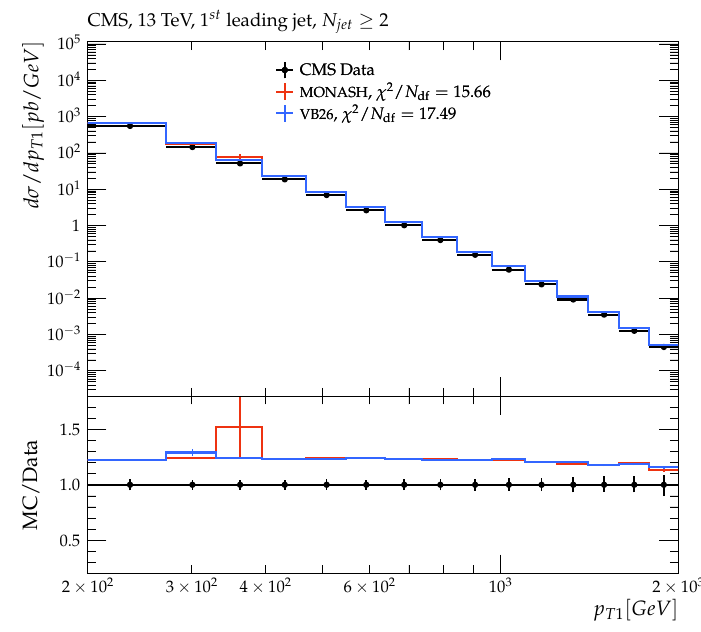}
\caption{Comparison of the experimental data with the predictions of the {\monash} and
        {\vb} are shown along with the {\CHI} values for the selected observables of the
        \texttt{CMS\_2022\_I2170533} analyses.}
\label{fig:results-CMS_2022_I2170533}
\end{figure*}

\begin{figure*}[!h]
\centering
\includegraphics[width=0.24\textwidth, page=1]{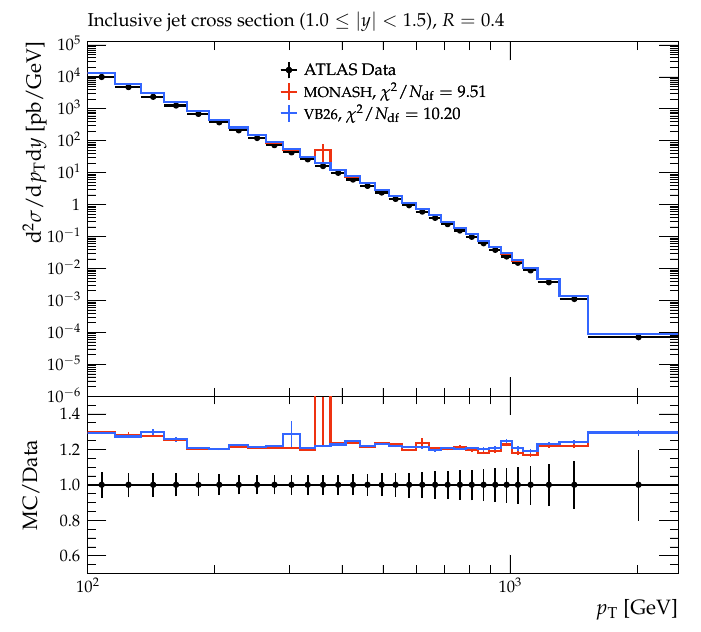}
\includegraphics[width=0.24\textwidth, page=1]{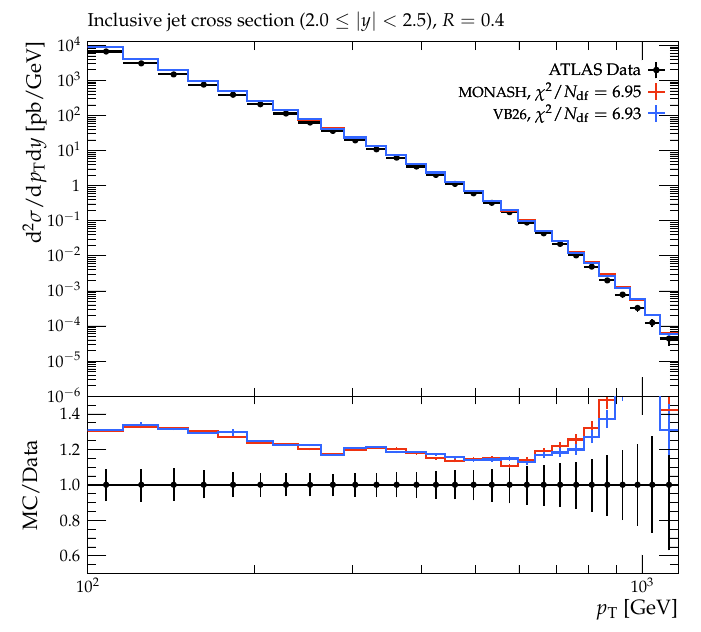}
\includegraphics[width=0.24\textwidth, page=1]{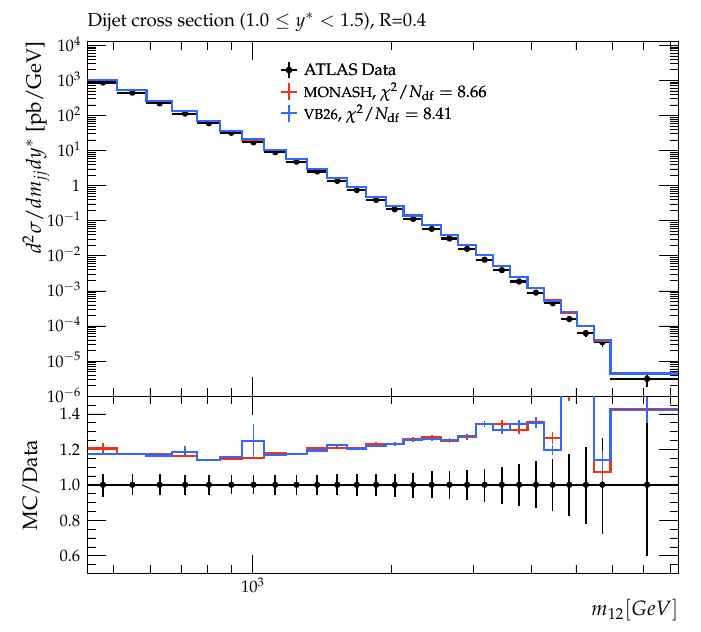}
\includegraphics[width=0.24\textwidth, page=1]{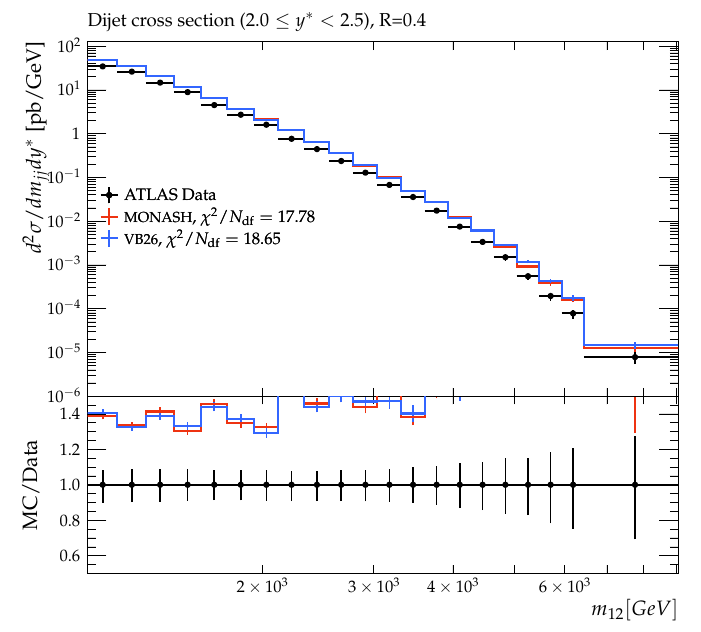}
\caption{Comparison of the experimental data with the predictions of the {\monash} and
        {\vb} are shown along with the {\CHI} values for the selected observables of the
        \texttt{ATLAS\_2018\_I1634970} analyses.}
\label{fig:results-ATLAS_2018_I1634970}
\end{figure*}

\begin{figure*}[!h]
\centering
\includegraphics[width=0.32\textwidth, page=1]{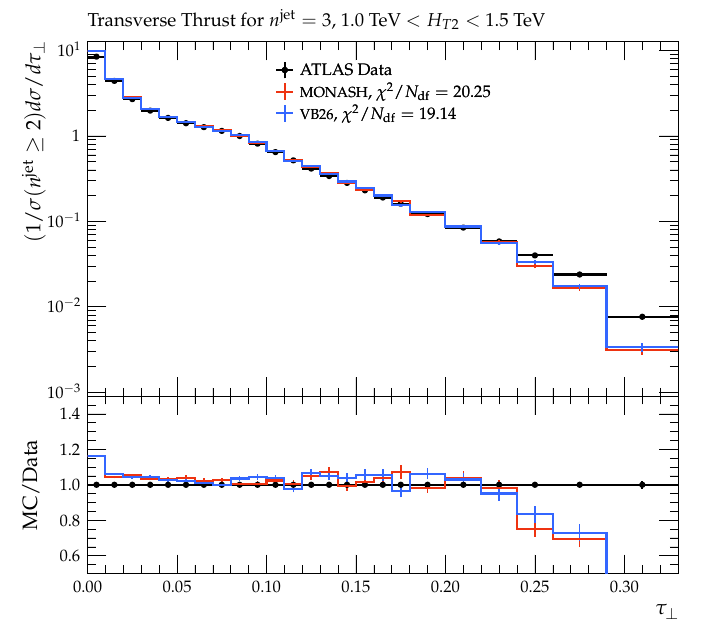}
\includegraphics[width=0.32\textwidth, page=1]{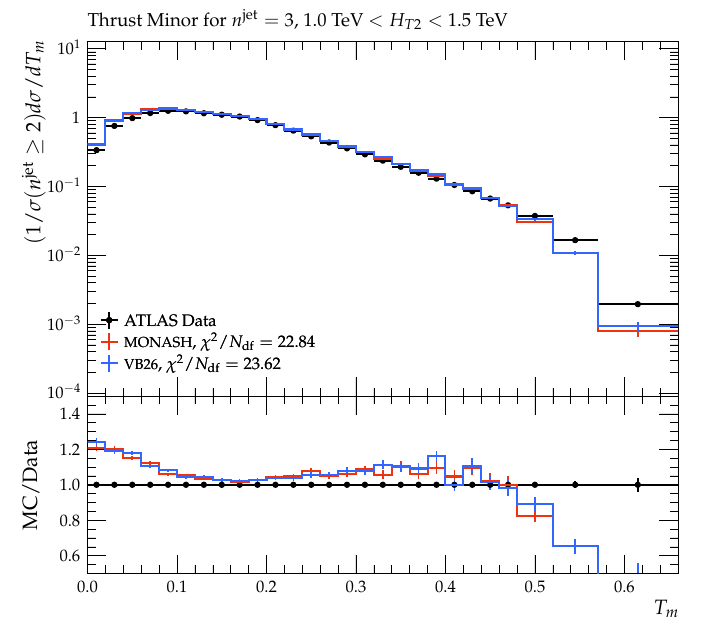}
\includegraphics[width=0.32\textwidth, page=1]{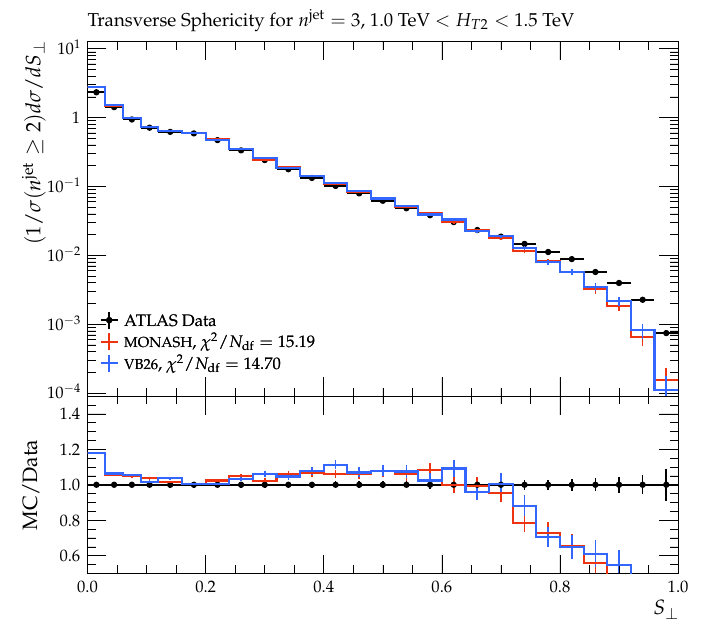}
\includegraphics[width=0.32\textwidth, page=1]{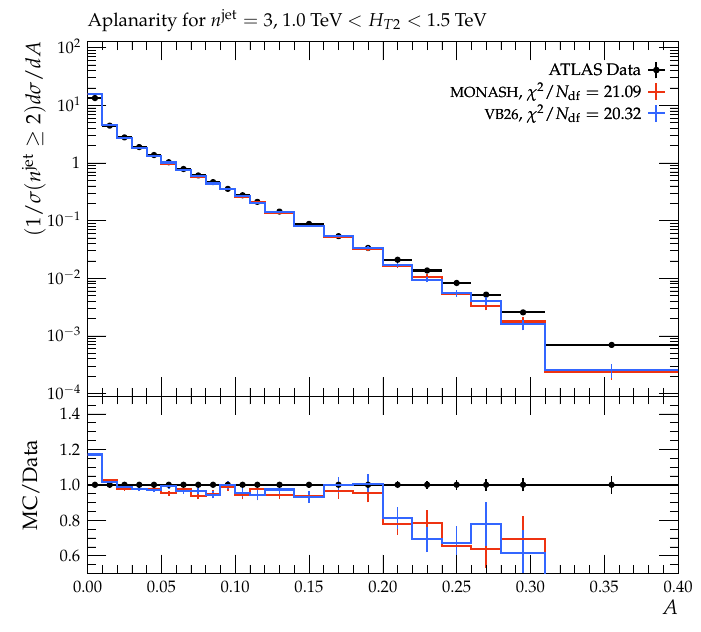}
\includegraphics[width=0.32\textwidth, page=1]{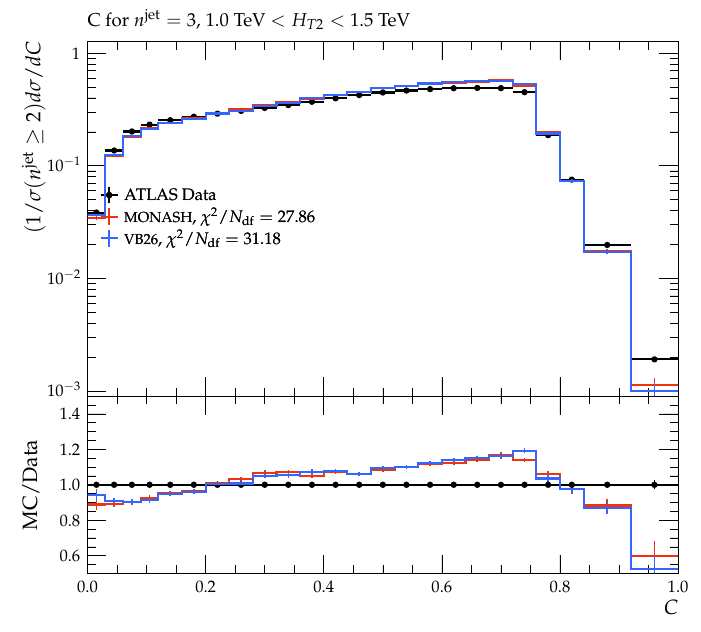}
\includegraphics[width=0.32\textwidth, page=1]{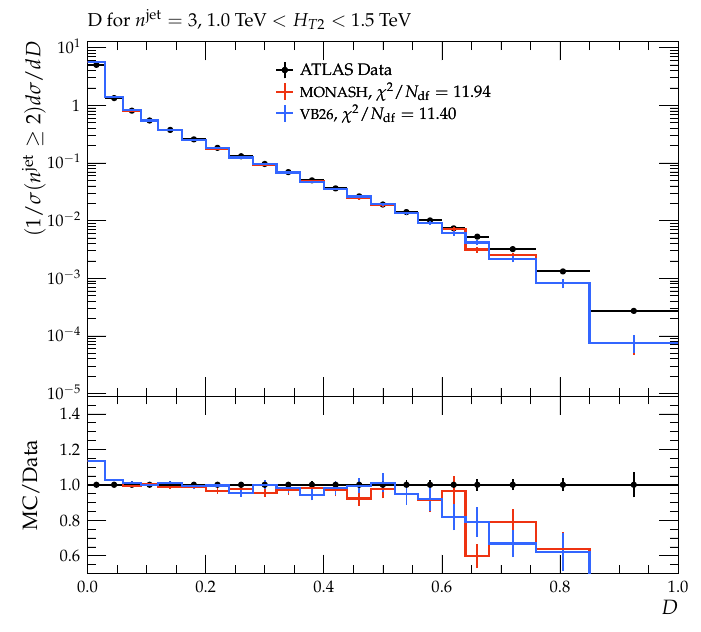}
\caption{Comparison of the experimental data with the predictions of the {\monash} and
        {\vb} are shown along with the {\CHI} values for the selected observables of the
        \texttt{ATLAS\_2020\_I1808726} analyses.}
\label{fig:results-ATLAS_2020_I1808726}
\end{figure*}

\begin{figure*}[!h]
\centering
\includegraphics[width=0.24\textwidth, page=1]{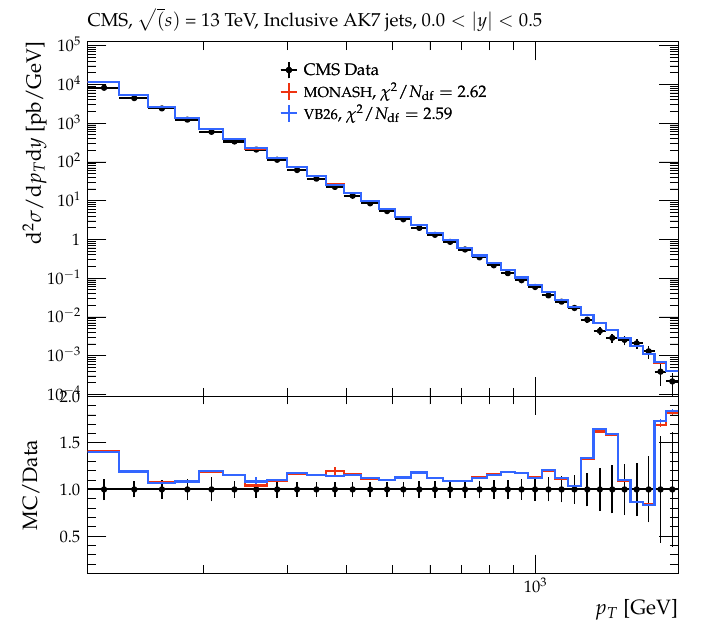}
\includegraphics[width=0.24\textwidth, page=1]{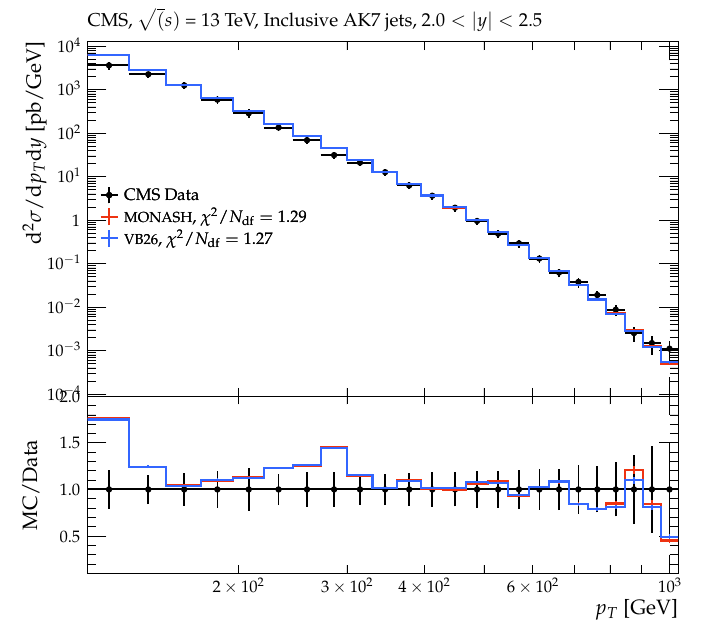}
\includegraphics[width=0.24\textwidth, page=1]{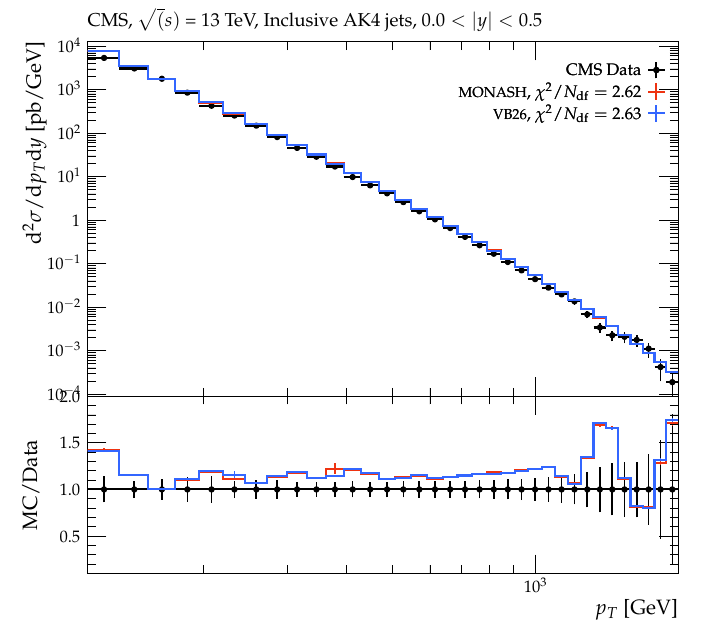}
\includegraphics[width=0.24\textwidth, page=1]{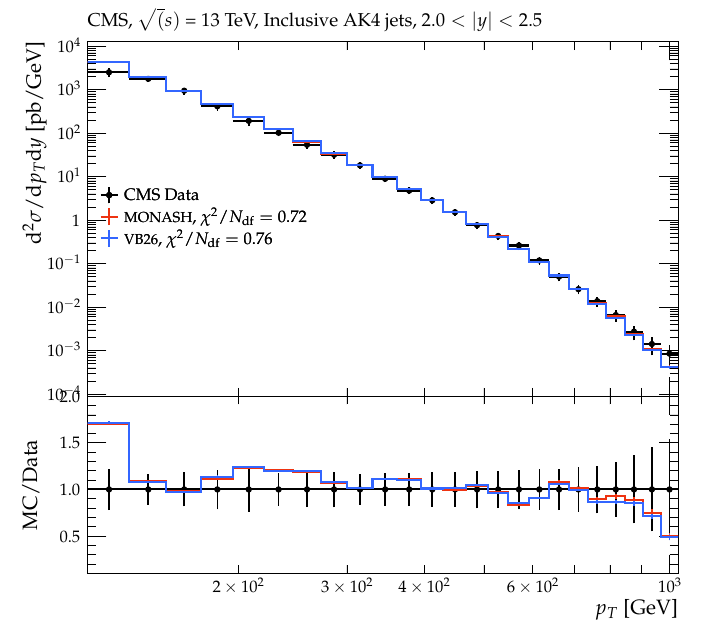}
\caption{Comparison of the experimental data with the predictions of the {\monash} and
        {\vb} are shown along with the {\CHI} values for the selected observables of the
        \texttt{CMS\_2016\_I1459051} analyses.}
\label{fig:results-CMS_2016_I1459051}
\end{figure*}

\begin{figure*}[!h]
\centering
\includegraphics[width=0.32\textwidth, page=1]{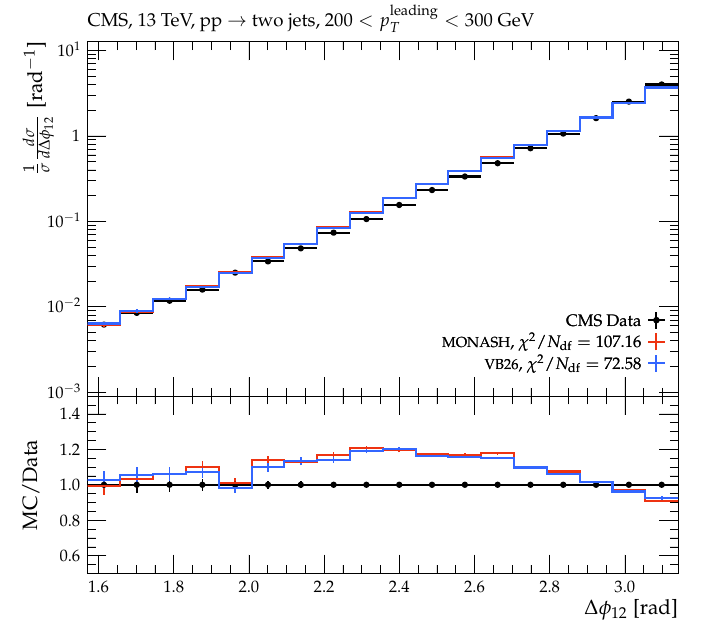}
\includegraphics[width=0.32\textwidth, page=1]{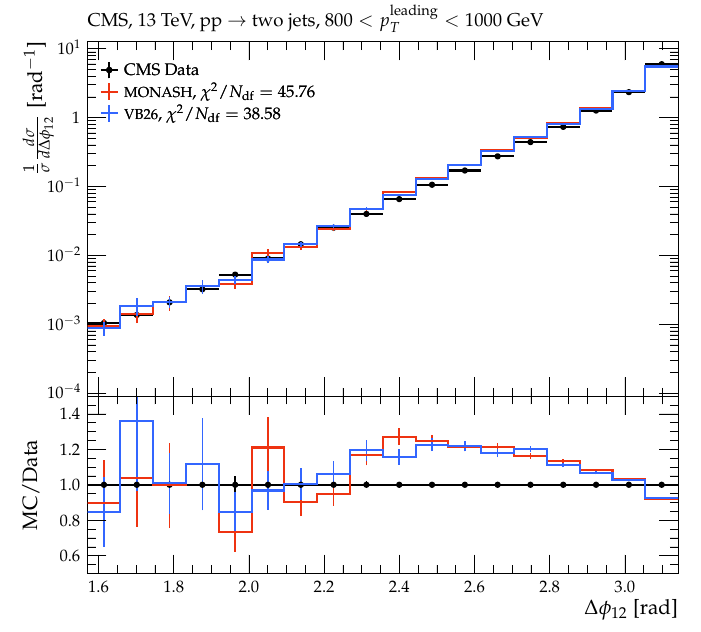}
\includegraphics[width=0.32\textwidth, page=1]{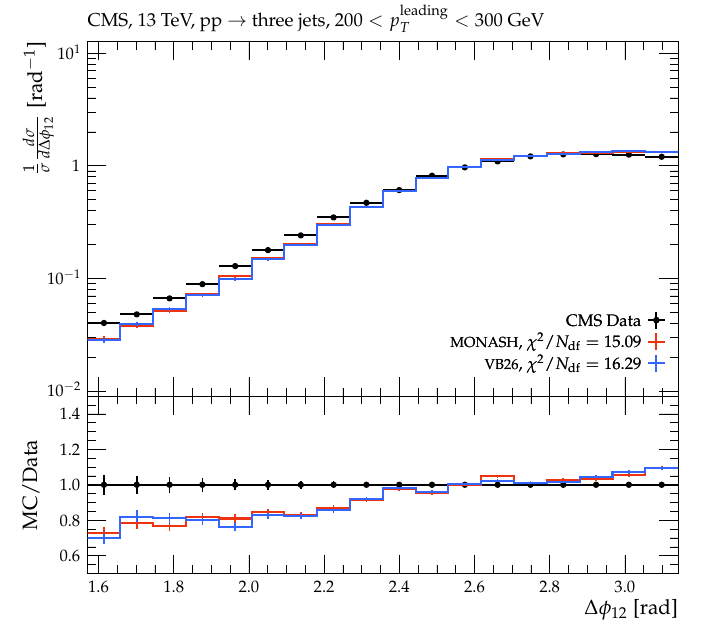}
\includegraphics[width=0.32\textwidth, page=1]{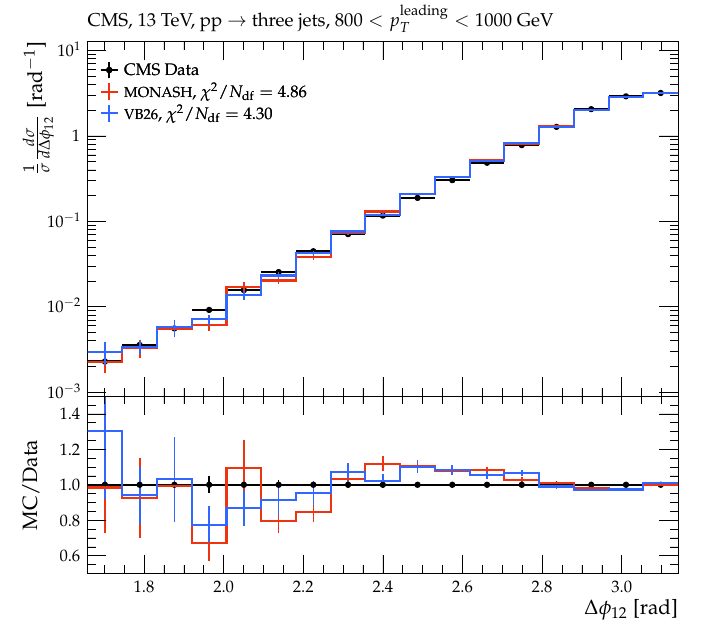}
\includegraphics[width=0.32\textwidth, page=1]{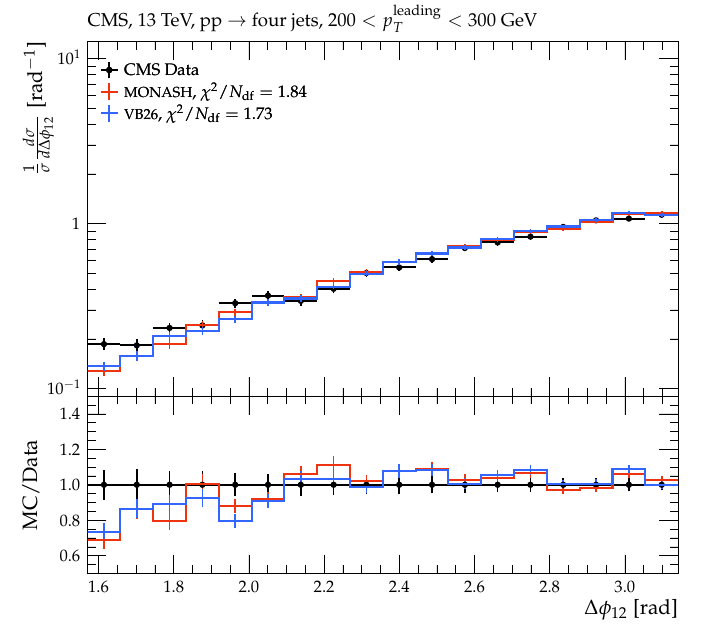}
\includegraphics[width=0.32\textwidth, page=1]{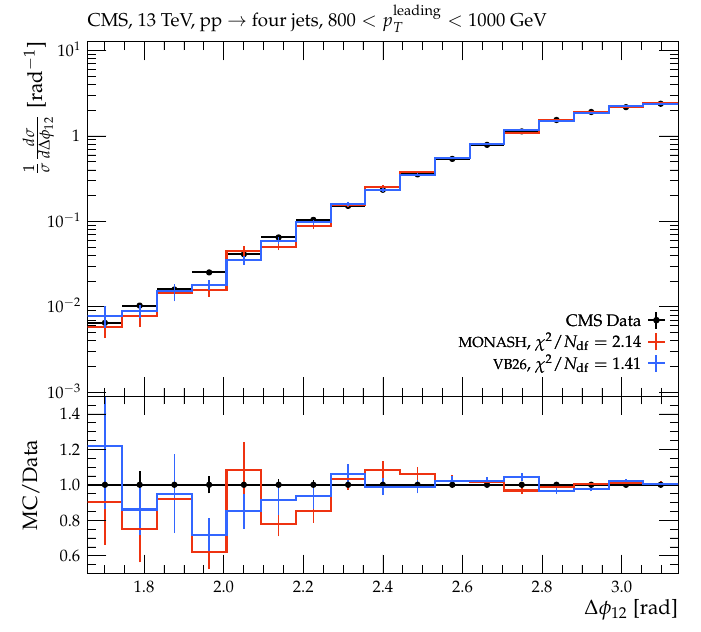}
\caption{Comparison of the experimental data with the predictions of the {\monash} and
        {\vb} are shown along with the {\CHI} values for the selected observables of the
        \texttt{CMS\_2018\_I1643640} analyses.}
\label{fig:results-CMS_2018_I1643640}
\end{figure*}

\begin{figure*}[!h]
\centering
\includegraphics[width=0.24\textwidth, page=1]{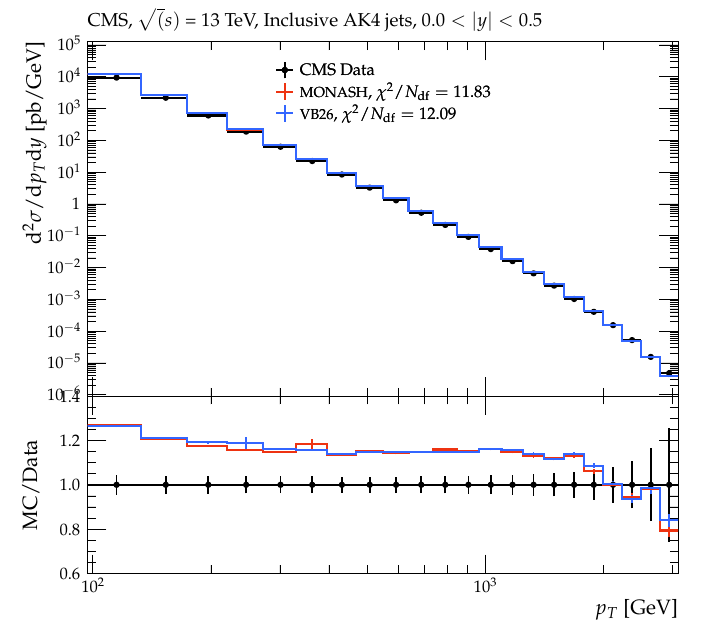}
\includegraphics[width=0.24\textwidth, page=1]{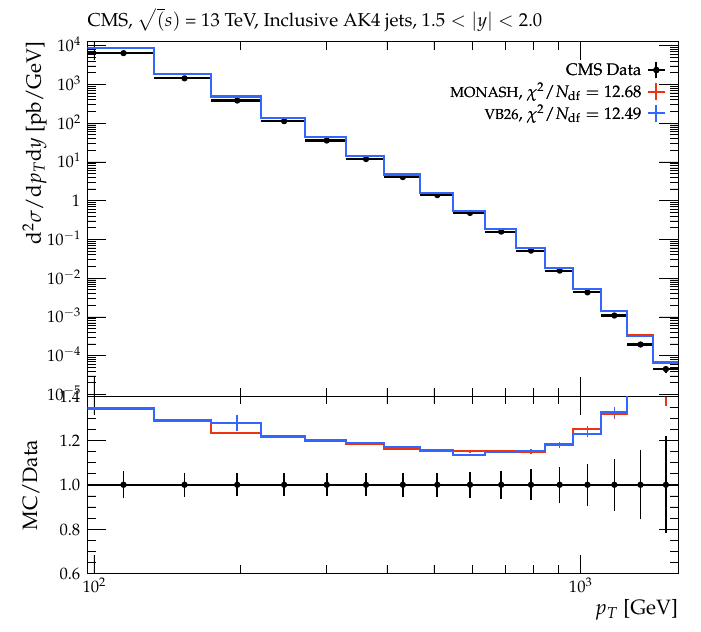}
\includegraphics[width=0.24\textwidth, page=1]{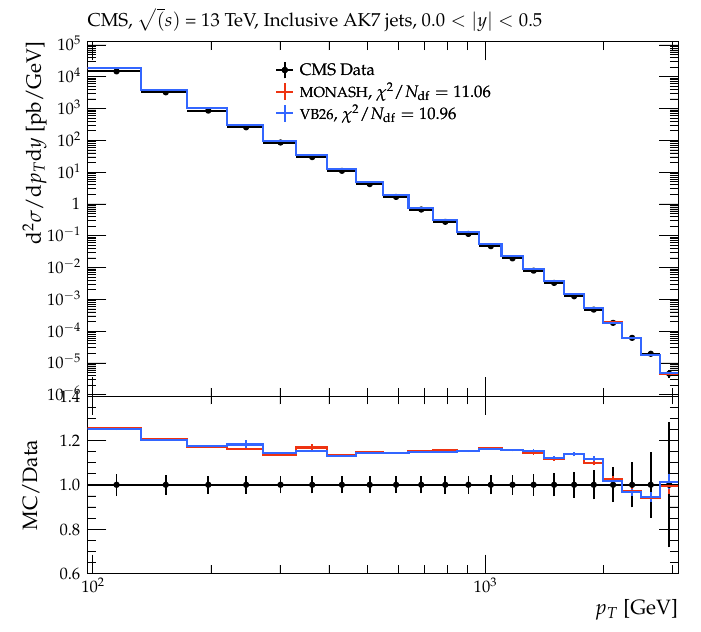}
\includegraphics[width=0.24\textwidth, page=1]{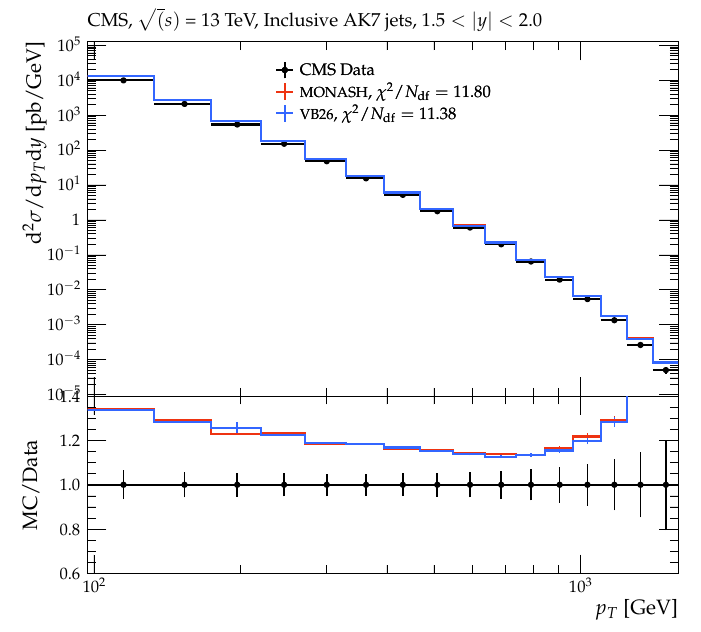}
\caption{Comparison of the experimental data with the predictions of the {\monash} and
        {\vb} are shown along with the {\CHI} values for the selected observables of the
        \texttt{CMS\_2021\_I1972986} analyses.}
\label{fig:results-CMS_2021_I1972986}
\end{figure*}

\begin{figure*}[!h]
\centering
\includegraphics[width=0.24\textwidth, page=1]{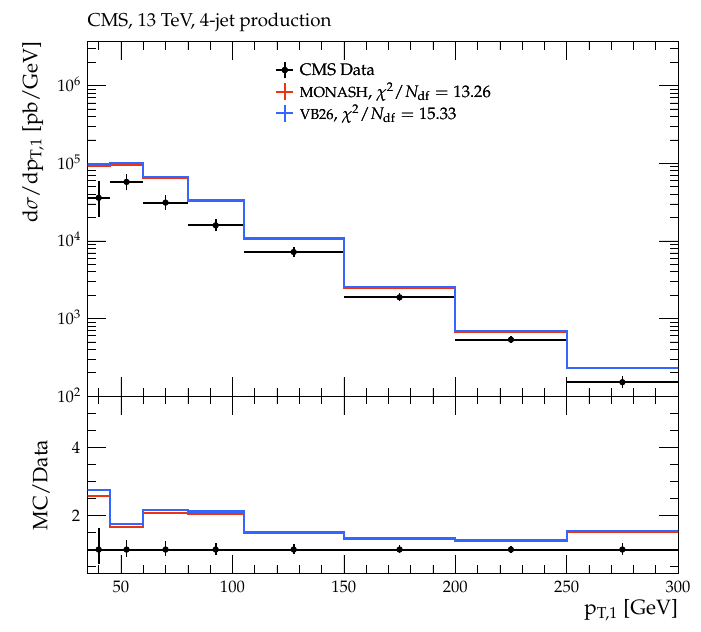}
\includegraphics[width=0.24\textwidth, page=1]{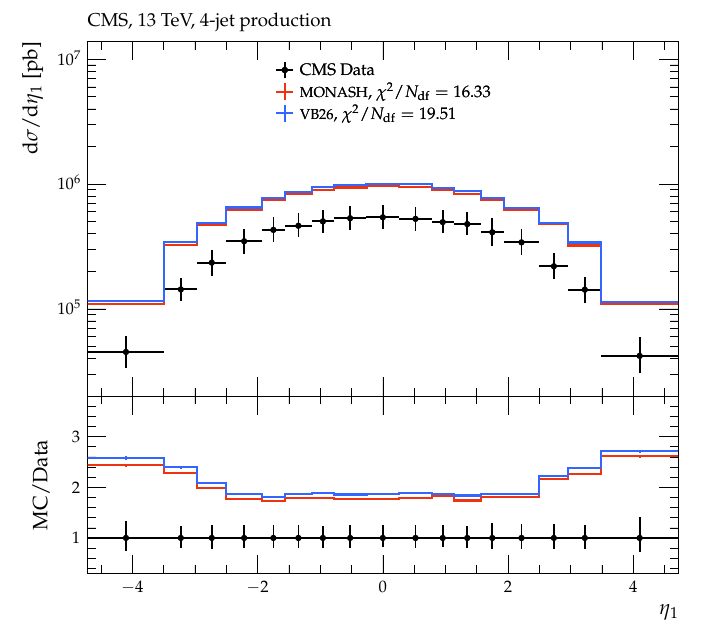}
\includegraphics[width=0.24\textwidth, page=1]{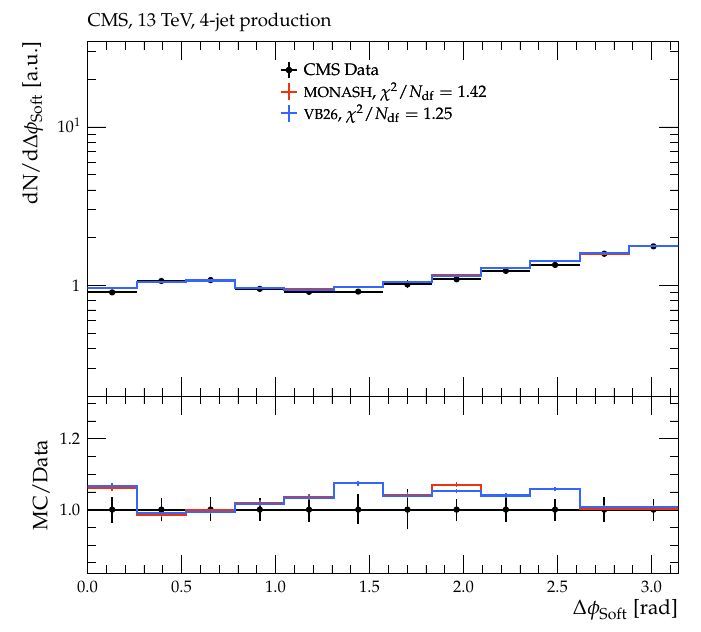}
\includegraphics[width=0.24\textwidth, page=1]{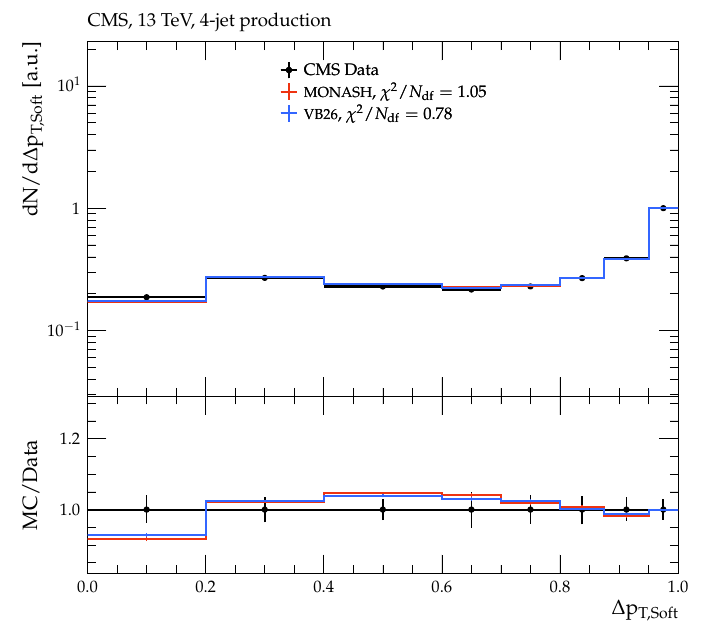}
\caption{Comparison of the experimental data with the predictions of the {\monash} and
        {\vb} are shown along with the {\CHI} values for the selected observables of the
        \texttt{CMS\_2021\_I1932460} analyses.}
\label{fig:results-CMS_2021_I1932460}
\end{figure*}

Additionally, the validation tests are performed for the variables which are not expected to be sensitive to the 
fragmentation functions using measurements done with pp collisions at 13 TeV by the ATLAS and CMS collaborations. These 
include inclusive and dijet cross-section~\cite{ATLAS:2017ble, CMS:2016jip}, differential jet cross section as a function 
of the jet mass~\cite{CMS:2018vzn}, double-differential inclusive jet cross sections~\cite{CMS:2021yzl}, jet multiplicity 
and jet transverse momentum in multijet events~\cite{CMS:2022drg}, azimuthal correlations in inclusive 2-jet, 3-jet, and 
4-jet events~\cite{CMS:2017cfb, CMS:2019joc}, double-parton scattering in inclusive production of four jets with low transverse 
momentum~\cite{CMS:2021lxi}, and event shape variables~\cite{ATLAS:2020vup}. 
The relevant studies are shown in Figures~\ref{fig:results-CMS_2018_I1682495} - \ref{fig:results-CMS_2021_I1932460}.

Overall, the {\vb} provides an improved description of many observables related to QCD events considered in this study. 
The most pronounced improvements are seen for observables with strong sensitivity to the Lund string fragmentation 
parameters. At the same time, the {\vb} provides a satisfactory description of observables that are not expected to be 
sensitive to the optimized parameters. 


\textbf{Minimum Bias Events:} 
So far hard scattering QCD events have been used for the optimization of the Lund Fragmentation Function and 
the validation process. Hence, it is important to check how the optimization affects the minimum bias (MB) events which 
probe the soft and non-perturbative aspects of the event generation, including MPI, beam remnants, and hadronization effects.

\begin{figure*}[!h]
\centering
\includegraphics[width=0.33\textwidth, page=1]{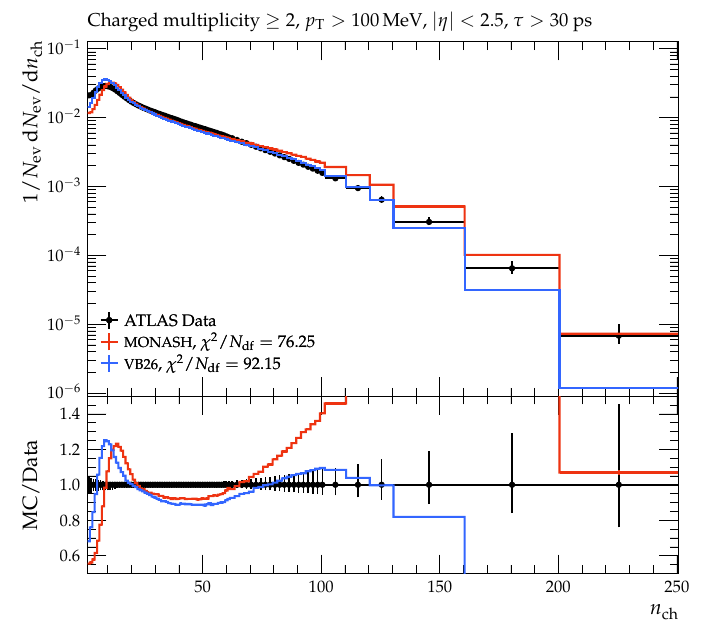}
\includegraphics[width=0.33\textwidth, page=1]{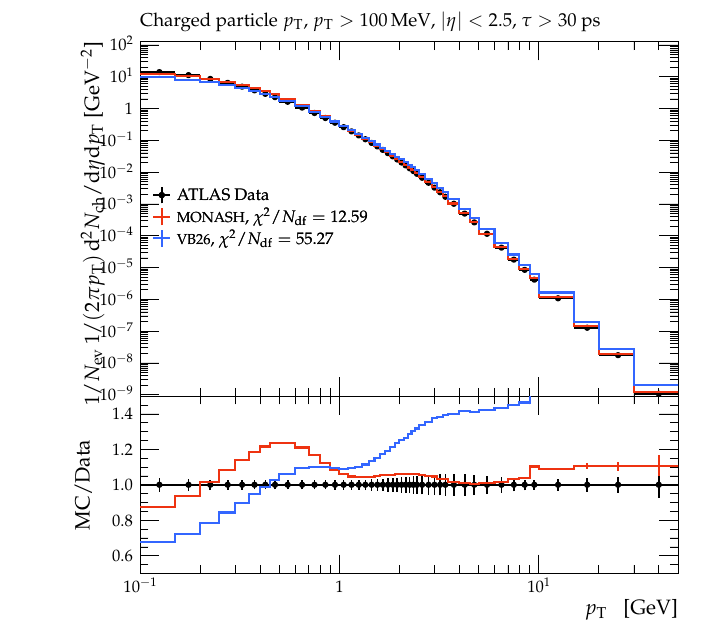}
\includegraphics[width=0.33\textwidth, page=1]{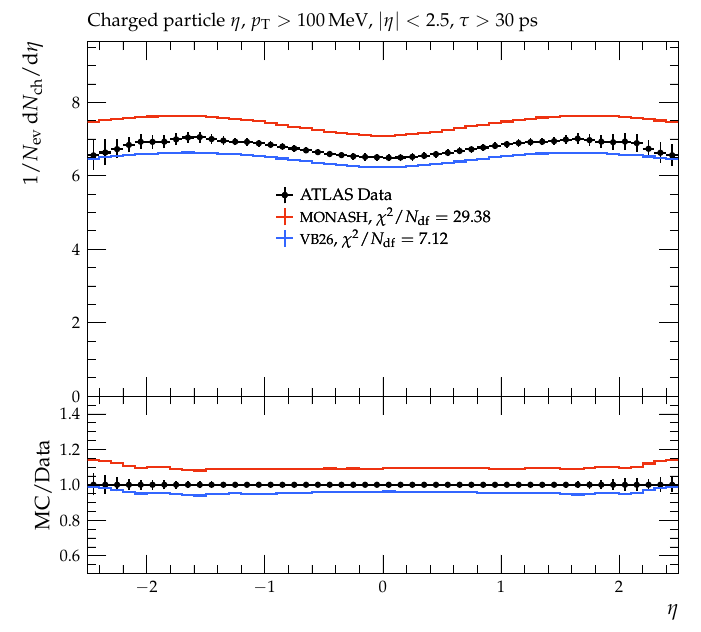}
\caption{Comparison of the experimental data with the predictions of the {\monash} and
        {\vb} in the Minimum Bias events are shown along with the {\CHI} values for the
        selected observables of the \texttt{ATLAS\_2016\_I1467230} analyses.}
\label{fig:results-SoftQCD-ATLAS_2016_I1467230}
\end{figure*}

\begin{figure*}[!h]
\centering
\includegraphics[width=0.33\textwidth, page=1]{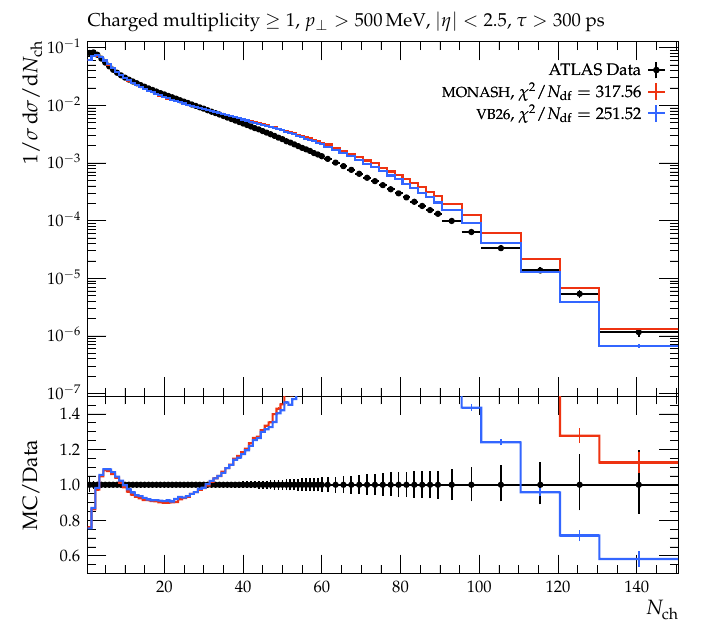}
\includegraphics[width=0.33\textwidth, page=1]{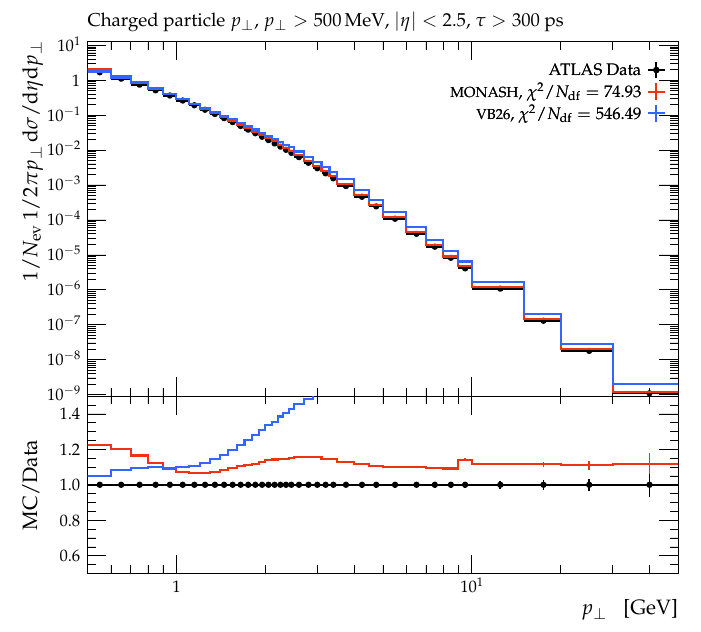}
\includegraphics[width=0.33\textwidth, page=1]{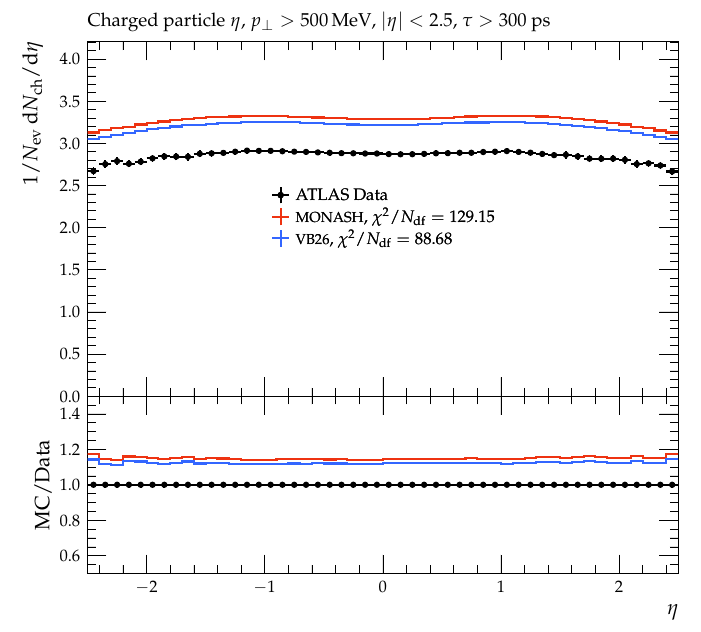}
\caption{Comparison of the experimental data with the predictions of the {\monash} and
        {\vb} in the Minimum Bias events are shown along with the {\CHI} values for the
        selected observables of the \texttt{ATLAS\_2016\_I1419652} analyses.}
\label{fig:results-SoftQCD-ATLAS_2016_I1419652}
\end{figure*}

ATLAS studies charge particle multiplicity ($n_{ch}$), transverse momentum ($p_{T}$) and pseudorapidity ($\eta$) in several $\eta$ ranges with low-$p_{T}$ tracks~\cite{ATLAS:2016zba} as shown in Figure~\ref{fig:results-SoftQCD-ATLAS_2016_I1467230}. Apart from the charged-particle $p_{\mathrm{T}}$ distribution, all other
observables are better described by {\vb} than by {\monash}. Similar observation has been obtained for the \texttt{ATLAS\_2016\_I1419652}~\cite{ATLAS:2016zkp} measurement as shown in Figure~\ref{fig:results-SoftQCD-ATLAS_2016_I1419652}.

\begin{figure*}[!h]
\centering
\includegraphics[width=0.24\textwidth, page=1]{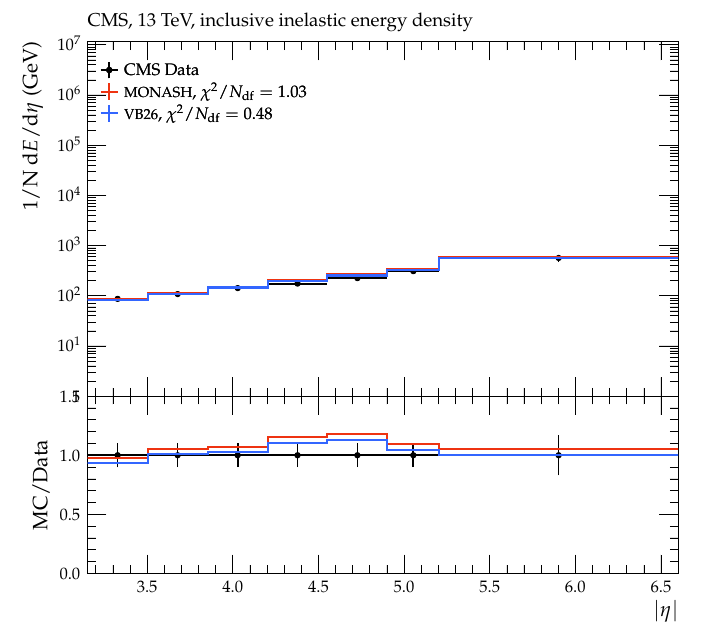}
\includegraphics[width=0.24\textwidth, page=1]{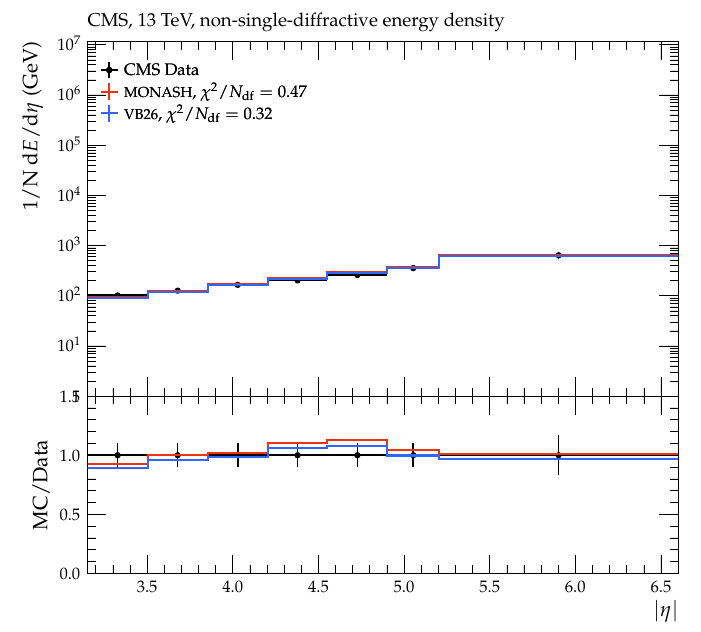}
\includegraphics[width=0.24\textwidth, page=1]{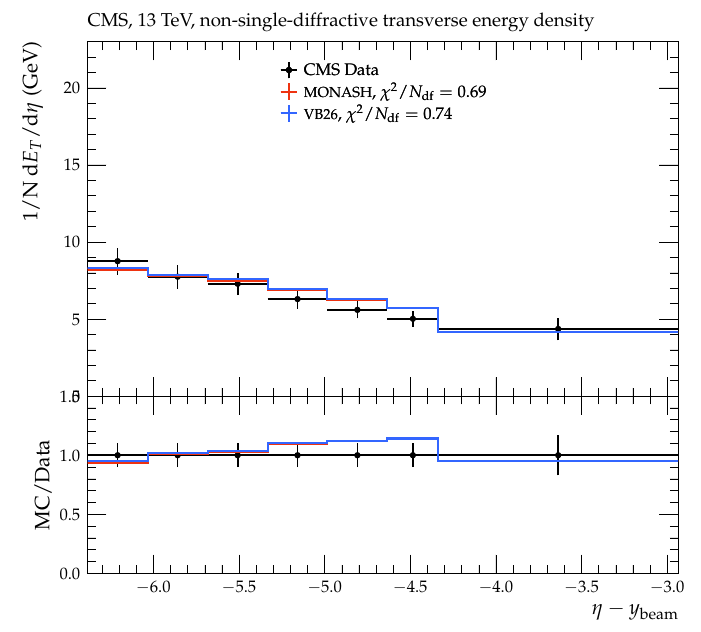}
\includegraphics[width=0.24\textwidth, page=1]{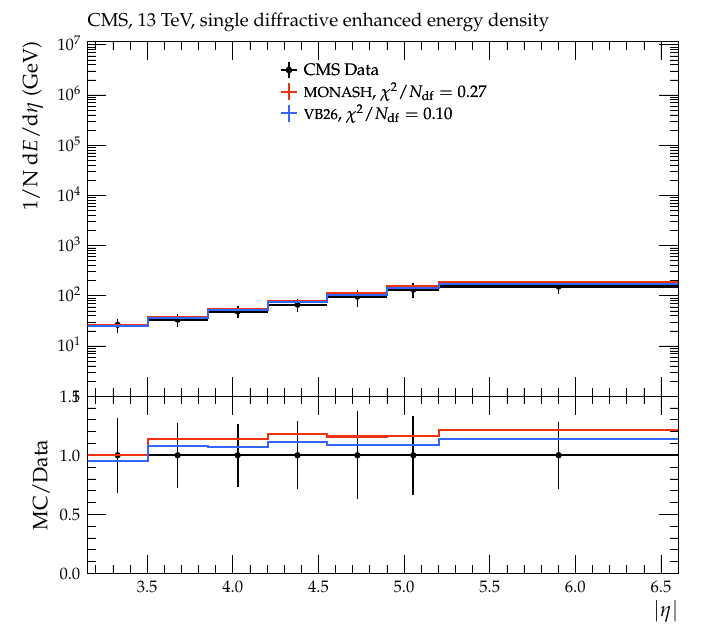}
\caption{Comparison of the experimental data with the predictions of the {\monash} and
        {\vb} in the Minimum Bias events are shown along with the {\CHI} values for the
        selected observables of the \texttt{CMS\_2018\_I1708620} analyses.}
\label{fig:results-SoftQCD-CMS_2018_I1708620}
\end{figure*}

\begin{figure*}[!h]
\centering
\includegraphics[width=0.24\textwidth, page=1]{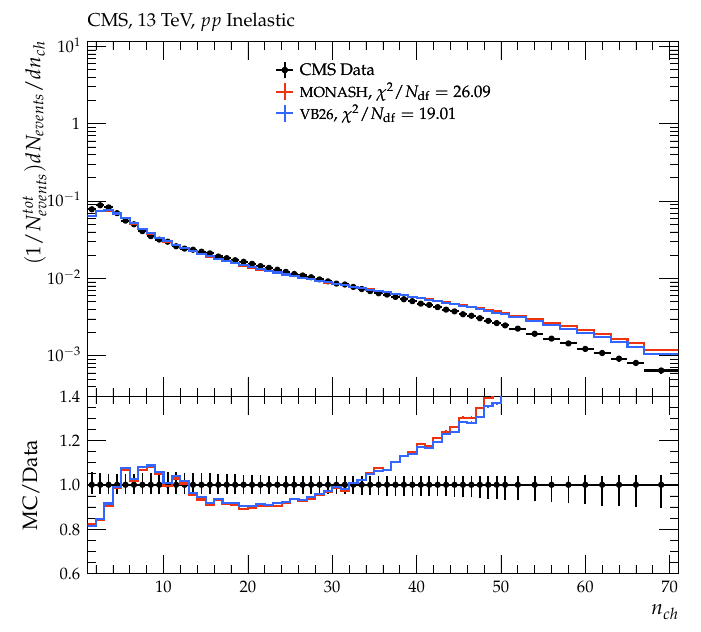}
\includegraphics[width=0.24\textwidth, page=1]{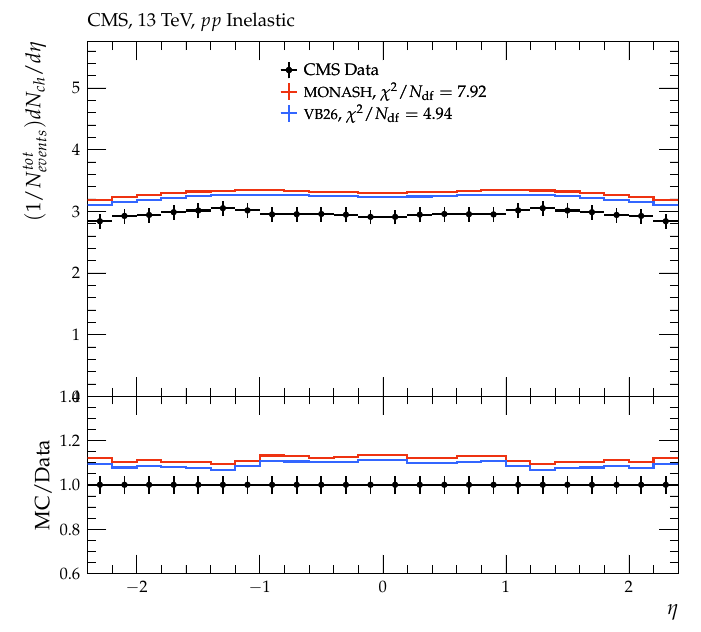}
\includegraphics[width=0.24\textwidth, page=1]{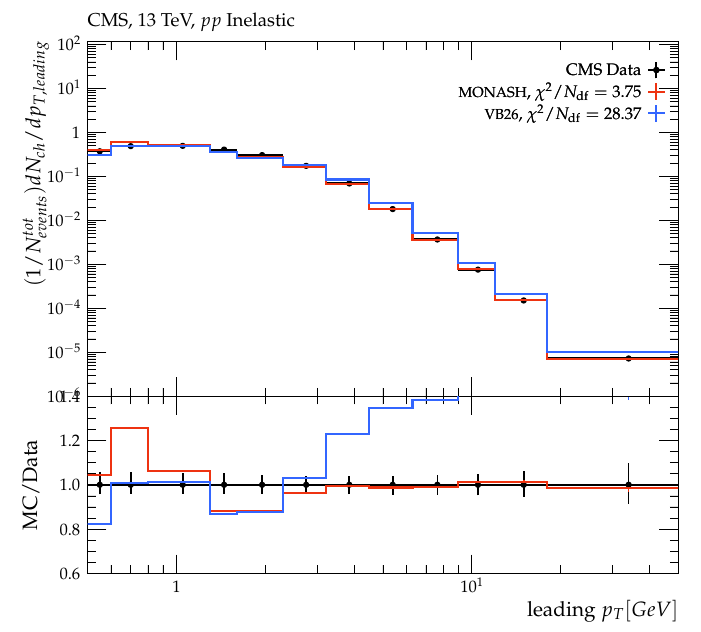}
\includegraphics[width=0.24\textwidth, page=1]{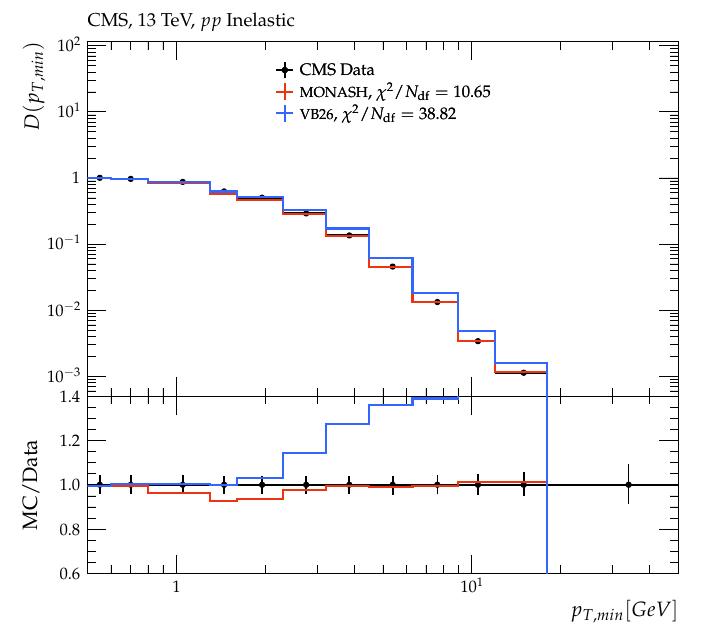}
\caption{Comparison of the experimental data with the predictions of the {\monash} and
        {\vb} in the Minimum Bias events are shown along with the {\CHI} values for the
        selected observables of the \texttt{CMS\_2018\_I1680318} analyses.}
\label{fig:results-SoftQCD-CMS_2018_I1680318}
\end{figure*}

\begin{figure*}[!h]
\centering
\includegraphics[width=0.24\textwidth, page=1]{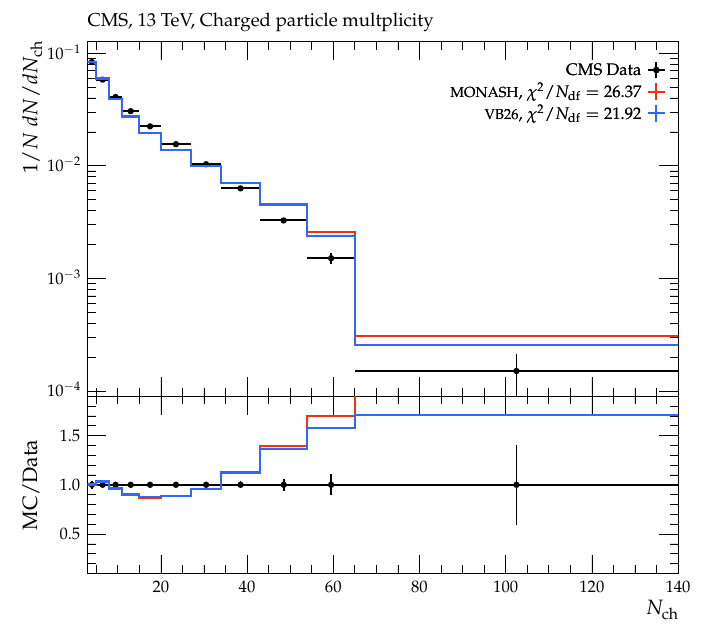}
\includegraphics[width=0.24\textwidth, page=1]{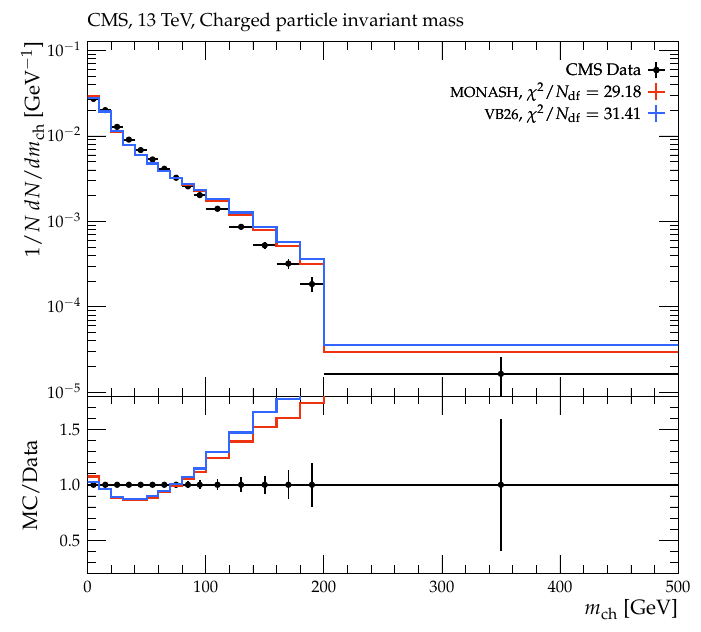}
\includegraphics[width=0.24\textwidth, page=1]{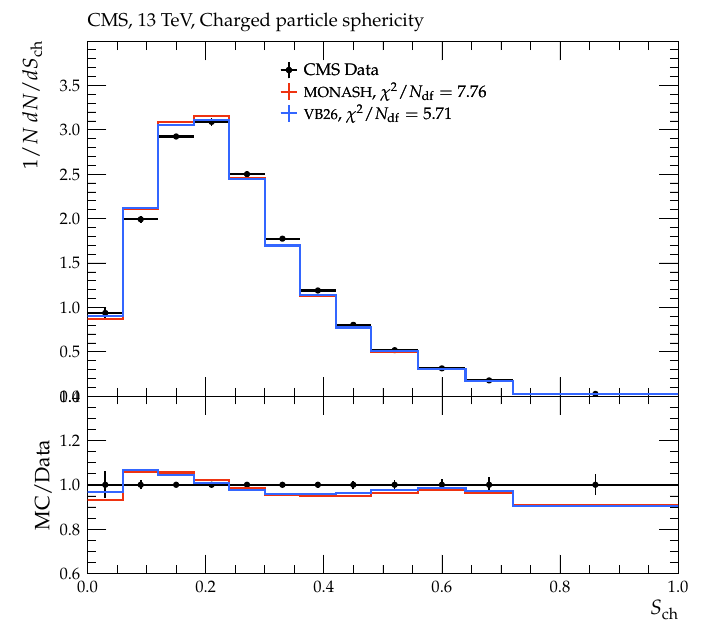}
\includegraphics[width=0.24\textwidth, page=1]{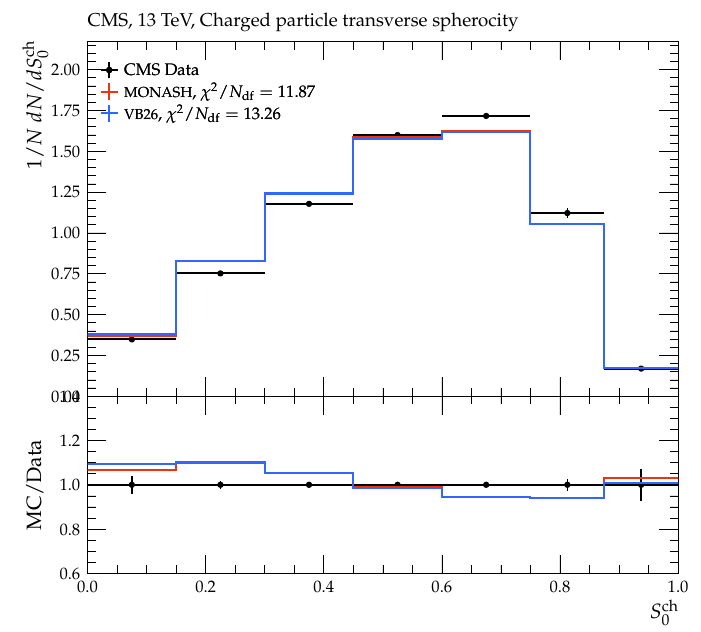}
\includegraphics[width=0.33\textwidth, page=1]{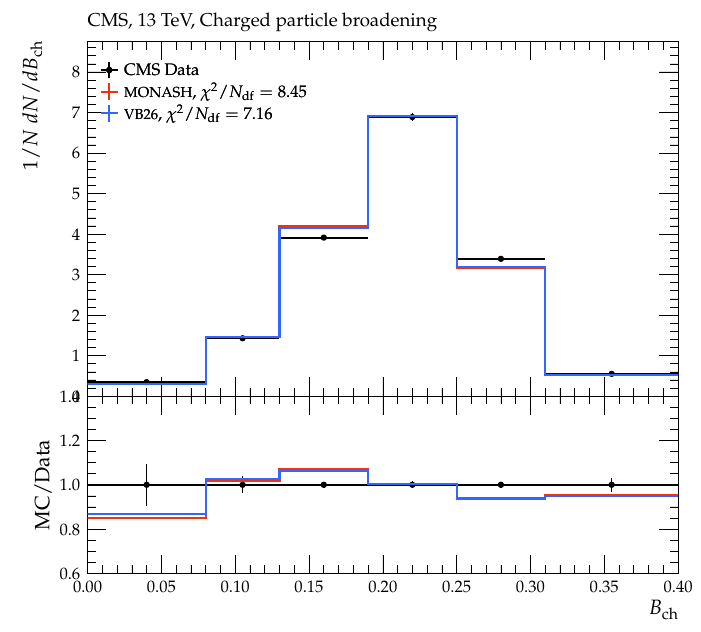}
\includegraphics[width=0.33\textwidth, page=1]{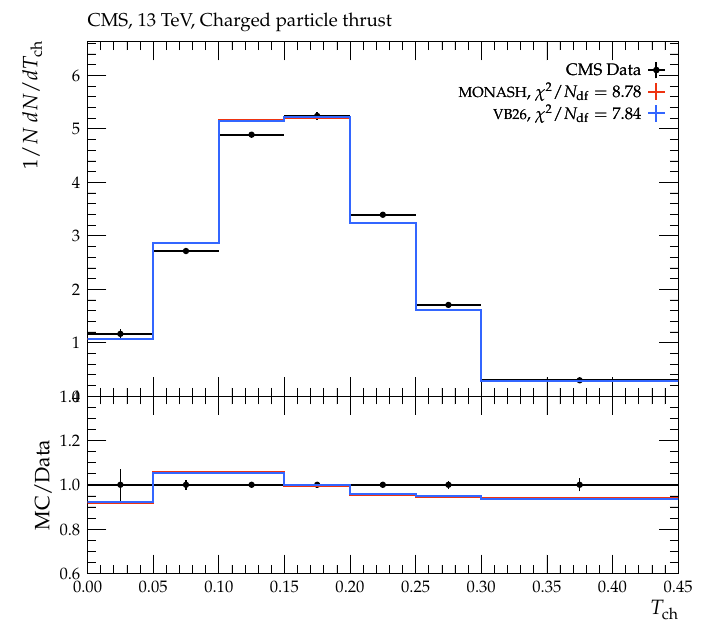}
\includegraphics[width=0.33\textwidth, page=1]{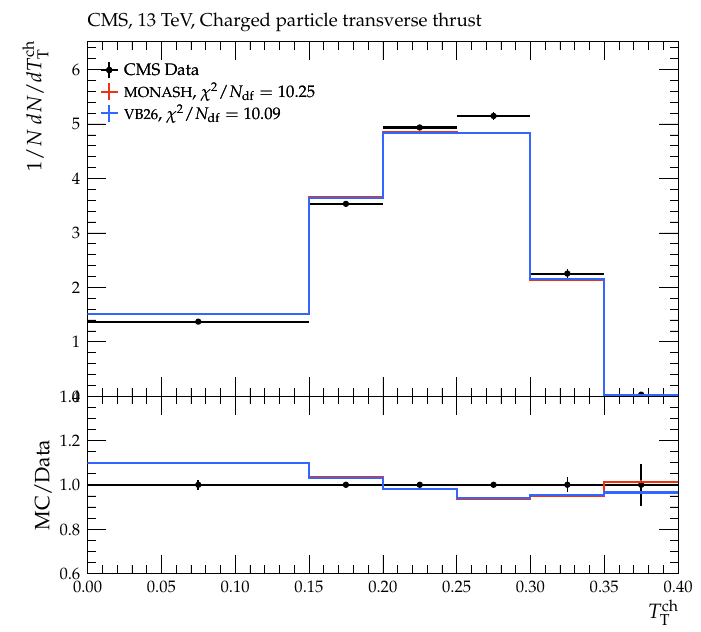}
\caption{Comparison of the experimental data with the predictions of the {\monash} and 
	{\vb} in the Minimum Bias events are shown along with the {\CHI} values for the 
	selected observables of the \texttt{CMS\_2025\_I2924533} analyses.}
\label{fig:results-SoftQCD-CMS_2025_I2924533}
\end{figure*}

CMS studied energy density ($dE/d\eta$) in the pseudorapidity regions $-6.6 < \eta < -5.2$ and $3.15 < \eta < 5.20$ 
~\cite{CMS:2018lqt}. Figure~\ref{fig:results-SoftQCD-CMS_2018_I1708620} shows that in general, {\vb} provides a better 
description of the data for most observables, with the exception of energy density as a function of $\eta - y_{\mathrm{beam}}$, 
for which {\monash} is slightly better. Charged-particle distributions~\cite{CMS:2018nhd} in different final states
have also been studied in terms of the charged-particle multiplicity
($n_{\mathrm{ch}}$), transverse momentum ($p_{\mathrm{T}}$), pseudorapidity
($\eta$), and $p_{\mathrm{T,min}}$, as shown in
Fig.~\ref{fig:results-SoftQCD-CMS_2018_I1680318}. For most of the observables {\vb} better describes the data than {\monash}. VB26 also describes better event shape variables~\cite{CMS:2025sws} measured using charged particles 
with $p_{T} > 0.5$ GeV and $|\eta| < 2.4$ charged particle multiplicity ($N_{ch}$), total invariant mass ($m_{ch}$), 
sphericity ($S^{\alpha\beta}$), thrust ($T$), transverse thrust, broadening ($B_{L}$, $B_{R}$), transverse spherocity 
($S_{0}$), and isotropy as seen in Figure~\ref{fig:results-SoftQCD-CMS_2025_I2924533}.

Overall, VB26 agrees better with the data than {\monash} except for few observables. Hence, {\vb} can be used not only to
simulate hard scattering QCD events, but also MB events.
\textbf{Energy dependence:} As an additional validation study, the dependence of the tuned
parameters on the center-of-mass energy was investigated. ATLAS studies transverse 
energy-energy correlation (TEEC) variables at $\sqrt{s}=7$, 8, and 13 
TeV~\cite{ATLAS:2015yaa, ATLAS:2017qir, ATLAS:2023tgo}. The fragmentation parameters have been optimised separately using these measurements. There is a possible energy dependence of the parameters. However, the lack of identical measurements at all three centre-of-mass energies makes the energy dependence of the parameters inconclusive.
\section{Tune uncertainties and construction of eigentunes}\label{sec:unc}

The uncertainties on the tuned values of the parameters are estimated using two different methods. The eigentunes 
(\verb!prof2-eigentunes!) are derived from the covariance matrix of the fitted parameters obtained from the $\chi^{2}$ 
minimization. Diagonalization of the covariance matrix yields a set of orthogonal eigenvectors that define independent 
directions in the parameter space. Variations along these eigenvector directions provide a systematic method for estimating 
the uncertainty associated with the tune.

For each eigenvector direction, parameter variations corresponding to a fixed increase in the goodness-of-fit function 
are constructed. The resulting parameter sets, referred to as eigentunes, span the uncertainty region around the central 
tune while preserving the correlations among the parameters. As seven parameters are involved in the tuning, a total of 14 
eigentunes are obtained, which are listed in Table~\ref{tab:eigentunes}.


Additionally, uncertainties are evaluated using a bootstrap-based method. Multiple tuning configurations are obtained using 
different subsets of the available MC samples, and the tuning procedure is repeated for each configuration. The 
distribution of the resulting fitted parameters provides an independent estimate of the stability and robustness of the 
tuning procedure. The mean values, standard deviations, and correlation coefficients obtained from these repeated fits are 
used as additional measures of the tune uncertainty. 

The uncertainties on each parameter obtained using the two different methods are listed in 
Table~\ref{tab:param-tuned-values}. In each case, the uncertainty obtained using the the eigentunes method is $\sim 1\%$, 
whereas that from the bootstrap method is much larger, often as large as $\sim 15\%$ and in the case of 
\verb|StringZ:aLund|, $\sim 40\%$.

\begin{table*}[!h]
\centering
\begin{tabular}{c|ccccccc}
\hline
        \textbf{Tune} & \texttt{sigma} & \texttt{aLund} & \texttt{bLund} & \texttt{aExtraSQuark} & \texttt{aExtraDiquark} & \texttt{rFactC} & \texttt{rFactB} \\
\hline
Central & 0.365721 & 0.292508 & 1.39198 & -0.382430 & 1.27078 & 1.33512 & 0.619974 \\
1+      & 0.365803 & 0.293204 & 1.39421 & -0.384047 & 1.27195 & 1.33646 & 0.620599 \\
1-      & 0.365637 & 0.291796 & 1.38970 & -0.380777 & 1.26958 & 1.33375 & 0.619335 \\
2+      & 0.365569 & 0.290385 & 1.38946 & -0.383366 & 1.26994 & 1.32815 & 0.621291 \\
2-      & 0.365874 & 0.294633 & 1.39450 & -0.381493 & 1.27162 & 1.34209 & 0.618656 \\
3+      & 0.365836 & 0.290274 & 1.38685 & -0.381614 & 1.27270 & 1.33777 & 0.621662 \\
3-      & 0.365606 & 0.294745 & 1.39712 & -0.383247 & 1.26886 & 1.33246 & 0.618284 \\
4+      & 0.365480 & 0.291757 & 1.39188 & -0.382874 & 1.27415 & 1.33434 & 0.616311 \\
4-      & 0.365967 & 0.293272 & 1.39208 & -0.381978 & 1.26735 & 1.33591 & 0.623701 \\
5+      & 0.365645 & 0.293417 & 1.39199 & -0.386733 & 1.27225 & 1.33536 & 0.621631 \\
5-      & 0.365799 & 0.291584 & 1.39197 & -0.378057 & 1.26928 & 1.33487 & 0.618289 \\
6+      & 0.365824 & 0.291845 & 1.39103 & -0.384013 & 1.26863 & 1.33584 & 0.618187 \\
6-      & 0.365617 & 0.293178 & 1.39293 & -0.380832 & 1.27295 & 1.33439 & 0.621778 \\
7+      & 0.366452 & 0.295041 & 1.39060 & -0.382178 & 1.27077 & 1.33475 & 0.619478 \\
7-      & 0.364992 & 0.289981 & 1.39335 & -0.382681 & 1.27079 & 1.33549 & 0.620469 \\
\hline
\end{tabular}
\caption{Central tune and the corresponding eigentune variations for the optimized
        fragmentation parameters obtained for the {\vb}.}
\label{tab:eigentunes}
\end{table*}
\section{Results}\label{sec:results}
The optimized values of the seven parameters obtained and validated in this study are presented in Table 
\ref{tab:param-tuned-values}. The estimated uncertainties on these parameters and their default values in the 
MONASH tune are also listed in it. It may be reiterated that the optimized values of these parameters with the other 
parameters at their MONASH default values constitute the VB26 tune of {\pythia}.

It may be noted that the optimized values of \verb!StringZ:aLund! (0.292508) and \verb!StringZ:bLund! (1.391979) differ significantly from their default values, 0.68 and 0.98 respectively, in the MONASH tune. On the other hand, the optimized value of \verb!StringPT:sigma! is almost same as their default values in MONASH. These variables directly relate to the 
energy-momentum sharing in the fragmentation process. 

This study also suggests a larger value of\\ \verb!StringFlav:aExtraDiquark! (1.270779) than its default value in MONASH. 
The optimized value of \verb!StringFlav:aExtraSQuark! (-0.382430) significantly differs from its MONASH default value 
of 0.0. In the heavy flavour sector, \verb!StringFlav:rFactC! is almost same as its default value in MONASH, whereas 
a smaller value of 0.619974 is preferred for \verb!StringFlav:rFactB!. 

This study indicates that the underlying model of QCD implemented in {\pythia}, which includes the Lund String 
Fragmentation Function, is a reasonable one and may be improved with availability of appropriate input from experiments.
The improved agreement with the experimental data, the successful validation against independent measurements, and the 
stability observed under variations of the tuning configuration demonstrate the robustness of the resulting parameter 
set. The optimization using hard scattering QCD events provides, in most cases, a better agreement for observables in 
MB events which indicates the robustness of the tuning. There is an indication that the optimum values of the parameters 
may have energy scale dependence. But due to lack of measurements of the same set of variables at different collision 
energies it is not possible to make any conclusion. Overall, the {\vb} provides an updated and reliable description 
of non-perturbative QCD effects within the {\pythia} framework and serves as a useful reference for future 
phenomenological studies and measurements.
\section{Summary}\label{sec:summary}
This work optimizes the Lund string fragmentation function embedded within {\pythia} event generator using results from 
the Run 2 of the Large Hadron Collider published by ATLAS and CMS made available through the {\rivet} analysis framework.
The tuning procedure uses in total seven parameters associated with the Lund string fragmentation model and flavour 
production, which play a central role in the non-perturbative transition from colored partons to observable hadrons.

A comprehensive sensitivity study was carried out to identify the observables that may provide the strongest constraints 
on the selected parameters. One-dimensional scans were done for each parameter to check the sensitivity of the observables 
and also to identify the range for the optimization and help parameter-space sampling. These studies also provided 
insight into the impact of the fragmentation and flavour-related parameters on the final-state observables.

The {\prof} framework was used to construct polynomial parametrizations of the generator response across the 
multi-dimensional parameter space. After validating the interpolation quality and selecting the most sensitive 
observables, a global $\chi^{2}$ minimization was performed to determine the optimal parameter values. The resulting 
{\vb} provides an improved description of the selected measurements compared to {\monash}, which leads to the reduction in 
the overall $\chi^{2}$ value.

The robustness of the {\vb} were investigated through several independent studies. In addition to the observables 
used during the optimization, the tuned parameter set was tested against measurements that were not included in 
the tuning procedure. Dedicated validation studies are performed using results from minimum bias events samples. The 
good agreement observed in these tests exhibit that the resulting {\vb} retains predictive power beyond the phase space 
and exhibits a small and stable energy dependence.

Further cross-checks were performed by employing alternative observable selection and
weighting strategies. Besides the nominal configuration, which utilizes only observables
satisfying the interpolation-quality and sensitivity requirements, tuning configurations
using all available observables and using only observables exhibiting monotonic behaviour
were also investigated. All three approaches yielded comparable tuned parameter values and
similar descriptions of the experimental data, demonstrating that the tuning results are
not strongly dependent on the specific observable-selection strategy.

Tune uncertainties were estimated using the eigentune methodology derived from the
covariance matrix of the fitted parameters. The resulting eigentune variations provide a
systematic estimate of the uncertainty associated with the tuning procedure and allow the
propagation of tuning uncertainties to physics observables. The correlation matrix further
revealed the correlation among the fragmentation parameters and confirmed that the selected
measurements provide meaningful constraints on the parameter space.

Overall, the {\vb} provides a consistently better description of the experimental data than the
{\monash}. The improvements are observed for charged-particle multiplicities, momentum
spectra, event-shape observables, and jet-related measurements. The {\vb} provides an
updated set of fragmentation parameters for {\pythia} and can serve as a useful reference
for future phenomenological studies and experimental analyses particularly for the 
non-perturbative QCD effects.
\begin{acknowledgements}
The authors acknowledges the financial support provided by the Department of Science and 
Technology (DST), Government of India, under Grant No. \textit{SR/MF/PS-01/2021-VB(G)} and 
by the University Grants Commission (UGC), Government of India, under Grant No. 
\textit{NTA Ref. No.: 191620137738} for financial support provided to Mr. Soumyadip Barman,
for carrying out research activities. The authors are grateful to Visva-Bharati University 
for providing the research environment and institutional support necessary for carrying out 
this work. The author would also like to thank Mr. Soumendra Rout and Mr. Sonaton Soren for 
their assistance with simulation studies, validation exercises, and related computational 
tasks during the course of this work.
\end{acknowledgements}
\clearpage

\end{document}